\documentclass[aps,prd,reprint,onecolumn,11pt,superscriptaddress,nofootinbib,longbibliography]{revtex4-2}
\usepackage{amsmath,amssymb,amsthm,mathtools,bm,mathrsfs}
\usepackage{xcolor}
\definecolor{JSnote}{RGB}{142,33,103}

\usepackage[colorlinks=true,linkcolor=blue,citecolor=blue,urlcolor=blue]{hyperref}
\allowdisplaybreaks[1]
\newtheorem{theorem}{Theorem}
\newtheorem{lemma}[theorem]{Lemma}
\newtheorem{proposition}[theorem]{Proposition}
\newcommand{\dd}{\mathrm d}
\newcommand{\Lie}{\mathcal L}
\newcommand{\Ric}{\operatorname{Ric}}
\newcommand{\tr}{\operatorname{tr}}
\newcommand{\id}{I}
\newcommand{\adj}{\operatorname{adj}}
\newcommand{\Fmap}{\mathsf F}

\newcommand{\cI}{\mathcal I}
\newcommand{\cJ}{\mathcal J}
\newcommand{\cS}{\mathcal S}

\newcommand{\cT}{\mathcal T}
\newcommand{\cA}{\mathcal A}

\providecommand{\thorn}{\mathord{\text{\th}}}
\providecommand{\eth}{\mathord{\text{\dh}}}
\usepackage[T1]{fontenc}
\newcommand{\cD}{\mathscr D}
\newcommand{\cK}{\mathcal K}
\newcommand{\cE}{\mathcal E}
\newcommand{\cG}{\mathcal G}
\begin{document}
\title{First-order hidden symmetry and reconstruction of Kerr--Newman perturbations}
\author{\'Oscar J. C. Dias}
\affiliation{STAG Research Centre and Mathematical Sciences, University of Southampton, Southampton SO17 1BJ, United Kingdom}
\author{Jorge E. Santos}
\affiliation{Department of Applied Mathematics and Theoretical Physics, University of Cambridge, Wilberforce Road, Cambridge CB3 0WA, United Kingdom}
\date{\today}
\begin{abstract}
We construct a first-order differential symmetry of the linearized Einstein--Maxwell equations on Kerr--Newman. It acts on the metric and electromagnetic potential, preserves gauge equivalence and requires no mode decomposition. With a suitable charge normalization, it reduces on Kerr to the identity on gravitational perturbations and minus the identity on electromagnetic perturbations. The principal tensor and the two-form of the stationary Killing field give a geometric derivation of Hintz's matrix integrating factor for the radiative equations. Within the Carter family the transport equation for this matrix follows from the background Einstein--Maxwell equation contracted with the stationary Killing field. We relate the first-order field symmetry to the angular separation constant and give a local differential reconstruction at nonzero charge and frequency. Using a gauge defined by the curvature and retaining both electromagnetic dualities, we extend the local mode basis through zero charge. In the Kerr limit the two branches give eight gravitational and eight electromagnetic product amplitudes before boundary conditions are imposed. We also obtain a differential identity relating the symmetry on the original fields to its action on the regular curvature variables modulo the field equations.
\end{abstract}
\maketitle

\section{Introduction}
The Kerr--Newman solution \cite{Newman1965} is the charged rotating black hole of four-dimensional Einstein--Maxwell theory. Its perturbations couple the metric to the electromagnetic field~\cite{Chandrasekhar1983,Dias:2015wqa,Dias:2022oqm}. On Kerr, the extreme curvature components obey the separable Teukolsky equations \cite{Teukolsky:1972my,Teukolsky}; at finite charge $Q$, the gravitational and electromagnetic components instead form a coupled system. Giorgi derived coupled equations for these perturbations and studied the role of the Carter tensor in their physical-space analysis~\cite{GiorgiEM,GiorgiCarter}.
Hintz showed that the first-order radiative equations admit a matrix integrating factor and separate~\cite{Hintz}. Motohashi obtained variables and separated equations with a regular zero-charge limit \cite{Motohashi}. Yoshida~\cite{YoshidaKNdS} extended the separation to Kerr--Newman--de Sitter, and Zhao~\cite{ZhaoKNAdS} treated both signs of the cosmological constant. Gray and Ovcharenko identified the symmetry of the chiral radiative system and extended the separation to aligned Petrov type-D electrovacua \cite{GrayOvcharenko}. Furugori and Yoshida~\cite{FurugoriYoshida} gave a separation criterion for chiral systems and applied it to the Pleba\'nski--Demia\'nski family.

Two features of this separation call for an explanation. The integrating factor mixes the gravitational and electromagnetic variables in a position-dependent way~\cite{Hintz}. The first-order separation constant also has a pole as $Q\to0$, precisely where the field equations split into two independent systems. Gray and Ovcharenko~\cite{GrayOvcharenko} raised the question of the geometric origin of the first-order radiative symmetry.

We address both points using the principal closed conformal Killing--Yano two-form $h$. One third of its divergence gives the stationary Killing field $T$. The two-form $\dd T^\flat$ supplies the Coulomb entries of the integrating matrix, while derivatives of the eigenvalues of $h$ supply the other two entries. We show how the Einstein--Maxwell equation enforces the required transport. The calculation uses the ordinary Levi--Civita connection.

Our principal result is a first-order differential operator $\mathbb K$ on $(H,b)=(\delta g,\delta A)$. The normalized symmetry $\widehat{\mathbb K}=2Q\mathbb K/(3M)$ has the regular limit
\[
 \widehat{\mathbb K}_0(H,b)=(H,-b).
\]
Thus the limiting sign of a normalized eigenvalue has a direct physical meaning, even though each charged mode contains both fields. The square of $\mathbb K$, after fixed shifts by Killing derivatives, has the Carter symbol on physical null polarizations. We derive the separated equations in the conventions of Hintz~\cite{Hintz} and Motohashi~\cite{Motohashi} and compare the action of the symmetry before and after extraction.

Xu, Sang and Dai~\cite{XuSangDai} use the aligned Maxwell field to construct a first-order Killing spinor and show that a nonstationary charged perturbation with vanishing spin data is pure gauge. Guo, Wang and Liu~\cite[Sec.~9]{Guo:2026uwr} use the same Maxwell normalization of the conformal Killing--Yano form and its linearized defect in their proof of injectivity at nonzero frequency. Their analysis also addresses boundary conditions. Here we need an inverse on the full local solution space of the spin equations. Given arbitrary solutions of both spin systems, can we recover a metric and a potential with exactly those data? At nonzero charge we use the linearized conformal Killing--Yano defect to reconstruct the metric, then invert the linearized Maxwell stress and fix its remaining duality freedom by Maxwell's equations. This reconstruction requires both complete spin systems. One of the two Maxwell dualities becomes invisible to the original four radiative scalars at zero charge. To control the limit we retain both dualities and use the principal Weyl eigenlines to define a geometric gauge that survives on Kerr.

Our result is a local separation theorem. For fixed frequency $\omega\ne0$, azimuthal number $m$ and second-order symmetry eigenvalue, the physical solution space has sixteen local amplitudes before any angular or radial boundary condition is imposed. The sixteen amplitudes count radial--angular Cauchy data. We do not prove a global gauge statement, a quasinormal-mode expansion, or a stationary completion theorem. The role of nonradiating perturbations is familiar from Kerr reconstruction \cite{Wald1973,Wald1978}; here nonzero frequency supplies the Killing-direction homotopy that makes the local reconstruction unique.

We summarize our main results as follows.
\begin{itemize}\setlength{\itemsep}{0pt}\setlength{\parskip}{0pt}\setlength{\topsep}{2pt}
\item Geometric origin of separability. We explain Hintz's separation and integrating factor in terms of the principal Killing--Yano geometry that encodes the hidden symmetries of Kerr--Newman.
\item Smooth neutral limit. The normalized symmetry and a local mode basis at fixed finite second-order separation parameter extend smoothly through $Q=0$, recovering the gravitational and electromagnetic Kerr sectors.
\item Physical interpretation of the separation constant. The separation constant is an eigenvalue of the first-order hidden symmetry acting directly on $(H,b)=(\delta g,\delta A)$. Its normalized eigenvalue distinguishes gravitational from electromagnetic perturbations in the Kerr limit.
\item Reconstruction and completeness. We establish a local correspondence between separated solutions and physical Einstein--Maxwell perturbations modulo gauge, at nonzero frequency.
\end{itemize}

In Sec.~\ref{sec:operator} we fix the Kerr--Newman background, its Killing--Yano geometry and our conventions for gauge transformations and the linearized equations for $(H,b)=(\delta g,\delta A)$. In Sec.~\ref{sec:reconstruction} we introduce the charge-regular radiative invariants and the complete first-order spin systems, and show that for nonzero charge and frequency ($Q\omega\neq0$) every solution of these systems reconstructs a unique physical perturbation modulo gauge. In Sec.~\ref{sec:sep} we derive the matrix integrating factor from the principal tensor and the Killing two-form,
explain why the coupled radiative system separates, and recover the separated equations of Hintz~\cite{Hintz} and Motohashi~\cite{Motohashi}. In Sec.~\ref{lift} we construct the first-order symmetry $\mathbb K$ acting directly on $(\delta g,\delta A)$, prove its field and gauge identities, and show that its shifted square has the Carter symbol on physical null polarizations. In Sec.~\ref{sec:compare} we relate $\mathbb K$ to the symmetry of the radiative system, identify the separation constants with its eigenvalues, and obtain an off-shell identity on the curvature invariants that is regular at $Q=0$. In Sec.~\ref{sec:gauge} we introduce a geometric gauge, built from the principal Weyl eigenforms, that survives the $Q\to0$ limit, and prove a sixteen-dimensional bound on the neutral local mode space. In Sec.~\ref{sec:uniform} we prove the main local separation theorem, constructing sixteen linear combinations of separated products that form a basis holomorphic in $Q$ through zero charge. We discuss our results and their limitations in Sec.~\ref{sec:discussion}. Appendix~\ref{app:spin} lists the complete first-order spin equations, and Appendix~\ref{app:GHP} collects the GHP conventions used in the neutral Maxwell constraint.

\section{Geometry and field equations}
\label{sec:operator}

We use the Einstein--Maxwell action proportional to $\int \mathrm{d}^4x\sqrt{-g}(R-F_{ab}F^{ab})$, and let $M,a,Q$ be the mass, rotation and charge parameters of the Kerr--Newman black hole, respectively.
For $a\ne0$, use Carter coordinates
$p=a\cos\theta$, $\tau_{\rm C}=t-a\phi$ and $\sigma_{\rm C}=\phi/a$.  Define
\begin{gather}
\Sigma=r^2+p^2,\qquad \Delta=r^2-2Mr+a^2+Q^2,\qquad \Delta_p=d_p=a^2-p^2,\nonumber \\
\vartheta_r=\dd\tau_{\rm C}+p^2\dd\sigma_{\rm C},\qquad \vartheta_p=\dd\tau_{\rm C}-r^2\dd\sigma_{\rm C},
\qquad s_r=\sqrt{\Delta/\Sigma},\qquad s_p=\sqrt{\Delta_p/\Sigma}.
\end{gather}
We use signature $(-,+,+,+)$. We assume $M>0$, $a>0$, $a^2+Q^2<M^2$, and work on an exterior patch $r>r_+=M+\sqrt{M^2-a^2-Q^2}$ (with $r_+$ being the event horizon) and $-a<p<a$. Negative rotation is obtained by reversing the azimuth.
In the exterior patch, the orthonormal coframe and the background Maxwell potential
are

\begin{equation}\label{eq:coframe}
(e^0,e^1,e^2,e^3)
 =\left(s_r\vartheta_r,\frac{\dd r}{s_r},\frac{\dd p}{s_p},s_p\vartheta_p\right),
\qquad A=-\frac{Q\,r}{\Sigma}\vartheta_r .
\end{equation}
The Kerr--Newman solution has hidden symmetries (see the review~\cite{Frolov:2017kze}). Let $u$ be the tangent to a timelike geodesic with momentum $P$. The Killing--Yano tensor of Kerr--Newman is an antisymmetric tensor $\mathfrak f_{ab}=-\mathfrak f_{ba}$ satisfying $ \nabla_{(a}\mathfrak f_{b)c}=0$. Antisymmetry gives $\mathfrak f_{ab}P^aP^b=0$, so the covector $\mathfrak f_{ab}P^b$ is orthogonal to $u^a$. The Killing--Yano equation together with the geodesic equation implies that it is parallel-transported along the geodesic, $u^c\nabla_c (\mathfrak f_{ab}P^b)=0$.
With $\epsilon_{0123}=1$ the Hodge star squares to $-1$ on two-forms. We follow the differential-form conventions of Appendix~A of Ref.~\cite{Dias:2019wof}. We take $\mathfrak f={*h}$, so that $h=-{*}\mathfrak f$. The principal closed conformal Killing--Yano (CKY) form is
\begin{equation}\label{eq:CKYh}
h=r e^0\wedge e^1+p e^2\wedge e^3,
\end{equation}
and obeys $\dd h=0$ and $\nabla_a h_{bc}=g_{ab}T_c-g_{ac}T_b$, with $T=\partial_{\tau_{\rm C}}$.
We further use the Carter tensor
$K_{ab}=\mathfrak f_a{}^c\mathfrak f_{cb}=h_a{}^c h_{cb}+(p^2-r^2)g_{ab}$. For a geodesic with momentum $P^a$,
$ \mathcal C=K_{ab}P^a P^b=-\mathfrak f_{ab}P^b\,\mathfrak f^a{}_cP^c$ is conserved  (since a parallel-transported vector has constant norm).
We write $F=QF_1$, where $F_1=\dd(-r\vartheta_r/\Sigma)$.

A perturbation of Kerr--Newman is a pair $(H,b)$, with $H=\delta g$ and $b=\delta A$. Since the coupled Einstein--Maxwell equations are invariant under spacetime diffeomorphisms and $U(1)$ electromagnetic gauge transformations, perturbations generated by infinitesimal symmetry transformations represent physically trivial (``pure-gauge'') degrees of freedom. For a covector $v$ (with associated vector $v^\sharp$) and a scalar field $\chi$, the infinitesimal gauge generator $G(v, \chi)$ is defined as
\begin{equation}
G(v,\chi)=(G_gv,\Fmap v+\dd\chi),\qquad
(G_gv)_{ab}=2\nabla_{(a}v_{b)},\qquad
\Fmap v=\iota_{v^\sharp}F.
\label{eq:G}
\end{equation}
Here $G_gv=\Lie_{v^\sharp}g$. By Cartan's formula,
\[
 \Lie_{v^\sharp}A+\dd\widetilde\chi
 =\iota_{v^\sharp}F+\dd(\widetilde\chi+\iota_{v^\sharp}A).
\]
We absorb $\iota_{v^\sharp}A$ into $\chi$. At nonzero charge even a pure diffeomorphism can therefore induce a potential perturbation with nonzero field strength.

Set $T_{ab}=F_{ac}F_b{}^c-\tfrac14g_{ab}F_{cd}F^{cd}$. Suppressing the overall normalization and boundary terms, the first variation is
\[
 \delta S=\int\dd^4x\sqrt{-g}\left[-(G^{ab}-2T^{ab})\delta g_{ab}
             +4(\nabla_b F^{ba})\delta A_a\right],
\]
where $G^{ab}$ is the Einstein tensor. We define $L$ by applying trace reversal $JH=H-\tfrac12g\tr H$ to the linearization of $\Ric_{ab}-2T_{ab}$ and taking $-4\,\delta(\nabla^aF_{ab})$ as the Maxwell row. On the background this gives
\[
 \delta^2 S(\psi_1,\psi_2)=-\langle\psi_1,L\psi_2\rangle,\qquad
 \langle\psi_1,\psi_2\rangle=\int\dd^4x\sqrt{-g}
 (H_1^{ab}H_{2ab}+b_1^a b_{2a}),
 \qquad \psi_i=(H_i,b_i).
\]
We extend this pairing bilinearly to complex perturbations. Symmetry of the second variation for compactly supported perturbations gives $L^\dagger=L$. Gauge covariance on a solution gives $LG=0$, hence also $G^\dagger L=0$.

Kerr--Newman admits two commuting Killing vector fields (generating time translations and axial rotations). Both the background equations and the gauge generator $G$ are invariant under these Killing flows, allowing perturbations to be Fourier decomposed along them as $e^{-i\omega t+im\phi}$. This introduces the mode frequency $\omega$ and azimuthal quantum number $m$.

We set $q = Q^2$ and $D = M^2 - q$. The \emph{subextremality} assumption $a^2+Q^2<M^2$ ensures nondegenerate horizons and implies $D>0$.

\section{Radiative equations and reconstruction}
\label{sec:reconstruction}

We first introduce the charge-regular curvature observables $\mathcal G_\pm,\mathcal E_\pm$ and the complete spin data of Appendix~\ref{app:spin}. We then construct a local inverse to the spin extraction modulo gauge for $Q\omega\ne0$ and bound the poles of this inverse as $Q\to0$.

We use complex Fourier modes $e^{-i\omega t+im\phi}$ with frequency $\omega\ne0$ and work with the Kinnersley null tetrad~\cite{Kinnersley1969,Teukolsky:1972my,Teukolsky}. In coordinates $(\tau_{\rm C},r,p,\sigma_{\rm C})$ the Kinnersley vectors are
\begin{align}
 \ell&=(r^2/\Delta,1,0,1/\Delta),&
 n&=(r^2,-\Delta,0,1)/(2\Sigma),\nonumber\\
 m&=(-ip^2/v,0,-v,i/v)/(\sqrt2\rho),&
 \bar m&=(ip^2/v,0,-v,-i/v)/(\sqrt2\bar\rho),\qquad v=\sqrt{d_p}.
\end{align}
The Kinnersley tetrad is normalized by $g(\ell,n)=-1$ and $g(m,\bar m)=1$. In this tetrad the Kerr--Newman metric reads $g_{ab}=-2\ell_{(a}n_{b)}+2m_{(a}\bar{m}_{b)}$. Put $\rho=r+ip$, $\bar\rho=r-ip$. In the Newman--Penrose formalism~\cite{NewmanPenrose1962}, the Maxwell and Weyl scalar signs are fixed by
\[
 \Phi_0=F(\ell,m),\quad \Phi_1=\tfrac12[F(\ell,n)-F(m,\bar m)],\quad
 \Phi_2=F(\bar m,n),\qquad \Psi_2=C(\ell,m,\bar m,n),
\]
where $C(\ell,m,\bar m,n)$ stands for $C_{abcd}\ell^a m^b\bar{m}^c n^d$ and similarly for the other quantities.

Write $\mathcal Q^{(0)}$ and $\delta\mathcal Q$ for a background quantity and its first variation. Following the gauge-invariant combinations of Refs.~\cite{Dias:2015wqa,Dias:2022oqm}, we choose the following normalization, regular at $Q=0$. At nonzero charge the $\mathcal E_\pm$ mix Maxwell and Weyl components.
\begin{align}
 \mathcal G_+&=\delta\Psi_0,&
 \mathcal E_+&=\frac{\bar\rho}{3M}
 [Q\delta\Psi_1-3\bar\rho^2\Psi_2^{(0)}\delta\Phi_0],\nonumber\\
 \mathcal G_-&=\bar\rho^4\delta\Psi_4,&
 \mathcal E_-&=\frac{\bar\rho^3}{3M}
 [Q\delta\Psi_3-3\bar\rho^2\Psi_2^{(0)}\delta\Phi_2],\label{eq:invariants}\\
 \Psi_2^{(0)}&=\frac{Q^2-M\rho}{\rho\bar\rho^3} & \Phi_1^{(0)} &=\frac{Q}{2\bar{\rho}^2}.  \nonumber
\end{align}
The Kinnersley tetrad
must be varied together with the metric. The null-rotation terms cancel because $2\Phi_1^{(0)}=Q/\bar\rho^2$. Diffeomorphism invariance follows from the vanishing of the corresponding background radiative quantities. Electromagnetic gauge invariance follows from their dependence on $\dd b$.

At $Q\ne0$ one can use the null-rotation freedom about $\ell$ and $n$ to choose the phantom tetrad gauge, $\delta\Phi_0=\delta\Phi_2=0$~\cite{Chandrasekhar1983} and define the complete linearized spin data
\begin{align}
 \psi_2&=\delta\Psi_0,& \psi_1&=\sqrt2\bar\rho\,\delta\Psi_1,&
 k&=\frac{\delta\kappa_{\rm NP}}{\sqrt2\bar\rho^2},&
 s&=\frac{\rho\,\delta\sigma_{\rm NP}}{\bar\rho^2},\nonumber\\
 \psi_{-2}&=\bar\rho^4\delta\Psi_4,& \psi_{-1}&=\frac{\bar\rho^3}{\sqrt2}\delta\Psi_3,&
 n_1&=\frac{\Sigma\delta\nu_{\rm NP}}{\sqrt2},&
 \ell_1&=\frac{\bar\rho\delta\lambda_{\rm NP}}2.\label{eq:NPvars}
\end{align}
The symbol $n_1$ denotes a scalar connection perturbation, not the tetrad null vector $n$.
Kerr--Newman is of Petrov type D, and its electromagnetic field is aligned with the two principal null directions. By the (generalized) Goldberg--Sachs theorem~\cite{GoldbergSachs1962,RobinsonSchild1963} both directions are geodesic and shear-free, so in the Kinnersley tetrad $ \kappa_{\rm NP}=\sigma_{\rm NP}=\nu_{\rm NP}=\lambda_{\rm NP}=0$. The variations of these coefficients measure departures from geodesic, shear-free motion along $\ell$ ($\delta\kappa,\delta\sigma$) and along $n$ ($\delta\nu,\delta\lambda$). Since the background coefficients vanish, their variations are invariant under linearized diffeomorphisms (by the Stewart--Walker lemma~\cite{StewartWalker1974}) in a transported tetrad. At $Q\ne0$ the phantom conditions fix the infinitesimal null rotations. The resulting components carry their usual weights under background spin and boost transformations. Together with the four curvature scalars they obey the eight first-order gravito-electromagnetic equations \eqref{eq:GEeom1}--\eqref{eq:GEeom2} in Appendix~\ref{app:spin} for $\{ \psi_{\pm 2},\psi_{\pm 1}, k,s,n_1,\ell_1 \}$. These equations follow from the linearized Bianchi and Ricci identities.
Denote the pair of operators in \eqref{eq:GEeom1}--\eqref{eq:GEeom2} by $\mathscr D$ and the complete extraction \eqref{eq:NPvars} by $\mathscr E$. With the factors of $\sqrt{2},\rho,\bar\rho$ in \eqref{eq:NPvars}, derivatives enter only through Chandrasekhar's radial and angular operators $D_n$, $L_n$, and no equation is divided by a coupling function. The nonseparable remainder is purely algebraic and is treated using the integrating factor of Sec.~\ref{sec:sep}.
Both the coefficients of the equations and the invariants \eqref{eq:invariants} are regular at $Q=0$. The phantom gauge itself requires $Q\ne0$. We bound the possible poles of its spin data in Sec.~\ref{sec:reconstructionC}.

\subsection{The principal-form current}\label{sec:reconstructionA}

We first reconstruct the metric up to a diffeomorphism. For any two-form $Y$ with divergence $\xi$, we can express $\Lie_\xi g$ in terms of the divergence of the CKY defect $\cT[Y]$ and a Ricci term. The latter vanishes on Einstein--Maxwell solutions for a suitable self-dual form aligned with the Maxwell field. Linearizing this identity at nonzero frequency gives a representative $H^{\rm rec}$ in terms of the perturbed Newman--Penrose connection coefficients.

Consider an arbitrary two-form $Y$. $\nabla_cY_{ab}$ splits into irreducible pieces under the Lorentz group, namely a totally antisymmetric part ($\propto\dd Y$), a trace part (proportional to the divergence of $Y$) and a trace-free, mixed-symmetry remainder $\cT$ with vanishing totally antisymmetric part, $\cT_{[cab]} [Y]=0$. Thus
\begin{equation}
\nabla_cY_{ab}=\nabla_{[c}Y_{ab]} +\tfrac13(g_{ca}\xi_b-g_{cb}\xi_a)  +\cT_{cab}[Y], \quad \hbox{with}\quad \xi_b=\nabla^aY_{ab}. \label{eq:defect}
\end{equation}
The CKY equation is $\cT[Y]=0$. For a closed form it reduces to $\nabla_cY_{ab}=\tfrac13(g_{ca}\xi_b-g_{cb}\xi_a)$, where $\xi$ denotes the full divergence. Thus $\xi=3T$ for $h$. Its dual $*h$ is a divergence-free Killing--Yano form, so $h-i{*h}$ is also CKY with divergence $3T$. When $Y$ is constructed covariantly from the fields and $\cT[Y]$ vanishes on the background, $\delta\cT$ is invariant under infinitesimal diffeomorphisms.

Taking the divergence of~\eqref{eq:defect} on one of the two-form indices, symmetrizing, and using the Ricci identity for the commutator of covariant derivatives, $[\nabla_c, \nabla_d] Y_{ab} = -R^e{}_{acd} Y_{eb} - R^e{}_{bcd} Y_{ae}$, one gets
\begin{equation}
 \Lie_\xi g_{ab}=3\nabla^c\cT_{(a|c|b)}[Y]
+3\Ric_{(a}{}^cY_{b)c}.
\label{eq:current}
\end{equation}
The alternating three-form in \eqref{eq:defect} drops out after symmetrization. The trace subtraction contributes $-\nabla_{(a}\xi_{b)}/3$, while the first derivative term contributes $\nabla_{(a}\xi_{b)}$ and a curvature commutator. The Riemann part antisymmetric in $a,b$ drops out, leaving the Ricci term in \eqref{eq:current}.
Two terms can obstruct the Killing equation $\Lie_\xi g=0$ for the divergence $\xi$ of $Y$. They are the defect $\cT[Y]$ and the misalignment of $Y$ with the Ricci tensor (which measures whether $Y$ and the Maxwell stress share the same principal planes). If both vanish, $\xi$ is Killing. This is how the CKY principal tensor generates the isometry $T$.

The aligned Maxwell field gives a natural choice of $Y$ for which the Ricci term in \eqref{eq:current} vanishes on every Einstein--Maxwell solution.
The trace-free Ricci tensor is proportional to $\mathscr F_{ac}\bar{\mathscr F}_b{}^c$ and if $Y\propto\mathscr F$ one has $[\mathscr F\bar{\mathscr F},Y]=0$, since two-forms of opposite duality commute as endomorphisms. This is an algebraic alignment identity (not an additional Killing-spinor assumption).
Concretely, for a non-null Maxwell field we choose the local branch
$Y\propto(\mathscr F_{ab}\mathscr F^{ab})^{-3/4}\mathscr F$,
$\mathscr F=F-i*F$, normalized on the Kerr--Newman background by
\begin{equation}
 Y_0^{ab}=\bar\rho(\ell\wedge n-m\wedge\bar m)^{ab},\qquad
 \nabla_aY_0^{ab}=3T^b,\quad T=\partial_t.\label{eq:MaxY}
\end{equation}
Lowering the indices in \eqref{eq:MaxY} gives $Y_0=h-i{*h}$, with $*Y_0=iY_0$. Here $\partial_t=\partial_{\tau_{\rm C}}$ at fixed $\sigma_{\rm C}=\phi/a$.
Next, perturb the system, $(g,Y,\xi)\to(g+H,\,Y_0+\delta Y,\,3T+\delta\xi)$. Linearization of \eqref{eq:current} with $Y$ of \eqref{eq:MaxY} then gives
\begin{equation}
 -3i\omega H+\Lie_{\delta\xi}g=3\nabla^c\delta\cT_{(a|c|b)},
 \label{eq:metriccurrent}
\end{equation}
after using $\delta(\Lie_\xi g)=\Lie_{3T}H+\Lie_{\delta\xi}g$, $\Lie_{3T}g=0$ and $\Lie_TH=-i\omega H$ on a mode $e^{-i\omega t}$.
This identity states that the metric is sourced by the defect. In particular, if $\delta\cT=0$, \eqref{eq:metriccurrent} gives
$H=\Lie_Xg$ with $X=\frac{\delta\xi}{3i\omega}\:(\omega\neq0)$,
so the metric perturbation is pure gauge. We address the Maxwell part below. The restriction $\omega\ne0$ is essential. Variations of $M,a,Q$ within the Kerr--Newman family preserve the CKY equation and can carry physical stationary data.

In the phantom gauge the perturbed Maxwell field is still aligned with the perturbed tetrad ($\delta\Phi_0=\delta\Phi_2=0$). The Maxwell equations then reduce to four conditions on the logarithmic derivatives of $\Phi_1$, which in GHP form~\cite{Geroch:1973am} read
\[
 \thorn\log\Phi_1=2\rho_{\rm NP},\qquad \thorn'\log\Phi_1=2\rho'_{\rm NP},\qquad
 \eth\log\Phi_1=2\tau_{\rm NP},\qquad \eth'\log\Phi_1=2\tau'_{\rm NP}
\]
and have the same structure as the Weyl equations in Lemma~\ref{lem:neutral}. They determine the four derivatives of the normalization in \eqref{eq:MaxY}.
Thus on Maxwell solutions the terms in the CKY defect involving the derivative of the scalar normalization cancel. The surviving terms measure the first-order failure of the two principal directions to remain geodesic and shear-free.
Indeed, substituting~\eqref{eq:MaxY} into \eqref{eq:defect} leaves, in the dual null coframe $\vartheta^A$,
\begin{equation}
 \delta\cT=-2\bar\rho\Big[
 (\delta\kappa_{\rm NP}\vartheta^1+\delta\sigma_{\rm NP}\vartheta^3)
       \otimes(\vartheta^1\wedge\vartheta^3)
 +(\delta\nu_{\rm NP}\vartheta^2+\delta\lambda_{\rm NP}\vartheta^4)
\otimes(\vartheta^2\wedge\vartheta^4)\Big],
\label{eq:defect4}
\end{equation}
i.e., the frame components of $\delta\cT$ are exactly the connection perturbations $\delta\kappa,\delta\sigma,\delta\nu,\delta\lambda$.
Physically, the defect measures how much the gravitational--electromagnetic wave shears and bends the two principal null congruences of the hole.

Dropping the gauge part of~\eqref{eq:metriccurrent} gives the metric representative
\begin{equation}
 H^{\rm rec}_{ab}=\frac{i}{\omega}\nabla^c\delta\cT_{(a|c|b)},
 \label{eq:Hrec}
\end{equation}
i.e., a representative of the gauge class built from the first derivatives of the four connection perturbations (and thus from the spin data alone).
For physical input, $H-H^{\rm rec}=\Lie_Xg$ with $X=\delta\xi/(3i\omega)$.
In comparison with the Chrzanowski--Cohen--Kegeles approach~\cite{Chrzanowski1975,KegelesCohen1979} on Kerr, the present construction gives the metric directly by differentiation, without a Hertz potential, a radiation gauge or a Teukolsky--Starobinsky inversion. The factor $1/\omega$ excludes stationary modes. The construction also requires the \emph{complete} spin systems, since $\delta\Psi_0$ or $\delta\Psi_4$ alone does not supply the connection data used here.

Thus at $\omega\ne0$ the defect $\delta\cT$ determines the metric up to gauge through \eqref{eq:Hrec}.

\subsection{Electromagnetic completion}\label{sec:reconstructionB}

At nonzero charge the Einstein equation determines the field strength perturbation $f=\dd b$ algebraically from the curvature of $H^{\rm rec}$ up to a local duality rotation. Maxwell's equations fix that rotation at nonzero frequency. We then recover a potential by the Killing homotopy. This is a linearized version of the Rainich (Misner--Wheeler) reconstruction of a non-null Maxwell field from the geometry~\cite{Rainich1925,MisnerWheeler1957}.

Concretely, let $s_{ab}$ be the variation of the trace-reversed Einstein equation $\Ric_{ab}-2T_{ab}$, i.e.\ of $\Ric_{ab}-2F_{ac}F_b{}^c+\tfrac12g_{ab}F^2$, on $(\delta g,\delta A)=(H^{\rm rec},0)$. This is the curvature produced by the metric alone. The variation due to a Maxwell perturbation $f$ at fixed metric is $-\mathsf A_F(f)$, where
$\mathsf A_F(f)_{ab}=2(f_{ac}F_b{}^c+F_{ac}f_b{}^c)-g_{ab}F^{cd}f_{cd}$
is the stress variation, so the linearized Einstein equation reads $\mathsf A_F(f)_{ab}=s_{ab}[H^{\rm rec}]$. No derivative of $f$ appears: the electromagnetic perturbation enters the gravitational equation only through its stress, which is quadratic in the total field and hence linear in $f$ with coefficient $F$. To invert $\mathsf A_F$, we work in the principal orthonormal frame, where the background field is block diagonal:
\begin{equation}
\begin{gathered}
 F=e\,e^{01}+b_0\,e^{23},\qquad *F=b_0\,e^{01}-e\,e^{23},\\
 e=-\frac{Q(r^2-p^2)}{\Sigma^2},\qquad
 b_0=\frac{2Qrp}{\Sigma^2},\qquad d_0=e^2+b_0^2=\frac{Q^2}{\Sigma^2}.
\end{gathered}
\end{equation}
Here $e$ and $b_0$ are the radial electric and magnetic components of the background field along the principal planes, and $d_0$ is its invariant strength.

The map $\mathsf A_F$ has kernel $\langle *F\rangle$ and rank five. The kernel reflects the invariance of the Maxwell stress under duality rotations $F\to\cos\alpha\,F+\sin\alpha\,{*F}$: an infinitesimal rotation $\delta F=\alpha\,{*F}$ carries no stress, $\mathsf A_F(*F)=0$. This has two consequences. First, the Einstein equation can be solved for $f$ only if $s$ lies in the five-dimensional image of $\mathsf A_F$. These are five linear conditions on $s$, the linearized algebraic Rainich conditions~\cite{Rainich1925,MisnerWheeler1957} stating that the curvature has the form of a perturbed Maxwell stress; they are \eqref{eq:stressconstraints} below. Second, $f$ is determined only up to adding a multiple of ${*F}$. We fix the representative by imposing $b_0f^0_{01}-ef^0_{23}=0$, i.e.\ with no duality component. An explicit inverse on the image is then
\begin{align}
 f^0_{01}&=\frac{es_{00}}{2d_0},&f^0_{23}&=\frac{b_0s_{00}}{2d_0},\nonumber\\
 f^0_{02}&=-\frac{b_0s_{03}+es_{12}}{2d_0},&
 f^0_{03}&=\frac{b_0s_{02}-es_{13}}{2d_0},\nonumber\\
 f^0_{12}&=-\frac{es_{02}+b_0s_{13}}{2d_0},&
 f^0_{13}&=-\frac{es_{03}-b_0s_{12}}{2d_0}.\label{eq:fzero}
\end{align}
These formulas define $f^0$ for arbitrary input. The conditions \eqref{eq:stressconstraints} ensure that it solves the Einstein equation. Since $e/d_0=-(r^2-p^2)/Q$ and $b_0/d_0=2rp/Q$, the algebraic inversion costs one power of $1/Q$. Its general solution is $f=f^0+c\,{*F}$, where $c$ is the linearized duality angle.

This duality angle is fixed by the Maxwell equations. A constant $c$ is invisible to the Maxwell equations, since ${*F}$ is itself a background solution, but a position-dependent one is not. We insert $f=f^0+c\,{*F}$ into the two linearized Maxwell equations, $\dd f=0$ and $\dd(*f+\delta{*_{H^{\rm rec}}}F)=0$, where $\delta{*_H}F$ is the change of the Hodge dual of $F$ caused by the metric perturbation. Using $\dd F=\dd{*F}=0$ and ${**}=-1$ on two-forms, both equations become $\mathsf W(\dd c)=Z$, with
\begin{align}
 \mathsf W(v)&=(v\wedge F,v\wedge *F),\nonumber\\
 Z&=\big(\dd(*f^0+\delta*_{H^{\rm rec}}F),-\dd f^0\big),&
 \delta*_HF&=*\big[\tfrac12(\tr H)F-H^\sharp\!\cdot F\big].\label{eq:WZ}
\end{align}
Here $Z$ collects the violation of the two Maxwell equations (the field equation and the Bianchi identity) by the representative $f^0$ together with the metric perturbation, and $\mathsf W$ is the response of the Maxwell equations to a position-dependent duality rotation.

We can now solve for the duality angle and integrate. $\mathsf W$ maps covectors (four components) to pairs of three-forms (eight components). Since $F$ is non-null, no nonzero covector wedges to zero with both $F$ and ${*F}$. Quantitatively, with ordinary positive component inner products in this orthonormal frame, $\mathsf W^{\mathsf T}\mathsf W=d_0I_4$, so $\mathsf W/\sqrt{d_0}$ is an isometry onto its image and $d_0^{-1}\mathsf W^{\mathsf T}$ is a left inverse of $\mathsf W$. This gives the gradient of the duality angle, and then the angle itself, the field strength and the potential:
\begin{equation}
 v=d_0^{-1}\mathsf W^{\mathsf T}Z,\qquad
 c=\frac{i}{\omega}\iota_Tv,\qquad
 f^{\rm rec}=f^0+c*F,\qquad
 b^{\rm rec}=\frac{i}{\omega}\iota_Tf^{\rm rec}.\label{eq:brec}
\end{equation}
The first relation is the least-squares solution of $\mathsf W(v)=Z$. It is an actual solution only if $Z$ lies in the image of $\mathsf W$, and it is a gradient, $v=\dd c$, only if $\dd v=0$; these are the completion constraints \eqref{eq:completionconstraints} below. Given a closed form, the Killing homotopy produces its primitive explicitly. Since $\Lie_T=\dd\iota_T+\iota_T\dd$ (Cartan's formula) acts as $-i\omega$ on a mode, any closed form $\alpha$ satisfies $\alpha=\dd\big(\tfrac{i}{\omega}\iota_T\alpha\big)$. Applied to $v$ this gives $c$, $\dd v=0\ \Rightarrow\ v=\dd\Big(\frac{i}{\omega}\iota_Tv\Big)=\dd c$, and applied to the closed field strength $f^{\rm rec}$ it gives the potential $b^{\rm rec}$, $ \dd f^{\rm rec}=0\ \Rightarrow\ f^{\rm rec}=\dd\Big(\frac{i}{\omega}\iota_Tf^{\rm rec}\Big)=\dd b^{\rm rec}$, which is automatically in temporal gauge, $\iota_Tb^{\rm rec}=0$. This is the second place, after \eqref{eq:Hrec}, where $\omega\neq0$ is used. The inverse of $\mathsf W$ is used only on its image; the formulas themselves remain an explicit finite-order prescription on arbitrary input.

It remains to check consistency, since the system is overdetermined. Of the ten components of the linearized Einstein equation, only five were used to determine $f^0$; of the eight components of the Maxwell equations, only four were used to determine $v$. The remaining equations, together with the integrability $\dd v=0$, are constraints that must hold if the spin data come from a physical perturbation. The following lemma shows that they hold automatically on solutions of the complete spin systems, and that the reconstructed fields return the input spin data.

\begin{lemma}[Reconstruction identities]
\label{lem:chargedrec}
For $Q\omega\ne0$ and solutions of both systems \eqref{eq:GEeom1}--\eqref{eq:GEeom2} in Appendix~\ref{app:spin}, the fields defined by \eqref{eq:defect4}--\eqref{eq:brec} satisfy
\begin{subequations}
\begin{align}
\hspace{-0.4cm} s_{01}=s_{23}&=0,
& s_{00}+s_{11}&=s_{22}-s_{00}=s_{33}-s_{00}=0,\label{eq:stressconstraints}\\
\hspace{-0.4cm}  Z&=\mathsf W(v),&\dd
 v&=0,\label{eq:completionconstraints}\\
\hspace{-0.4cm}  (\mathcal G_+,\mathcal E_+;\mathcal G_-,\mathcal E_-)^{\rm rec}
 &=\left(\psi_2,\frac{Q\psi_1}{3\sqrt2M};
         \psi_{-2},\frac{\sqrt2Q\psi_{-1}}{3M}\right).\label{eq:curvinverse}
\end{align}
\end{subequations}
\end{lemma}
\begin{proof}

Suppose first that the spin data come from a physical solution.
Equation~\eqref{eq:metriccurrent} fixes the metric modulo a diffeomorphism.
After subtracting this diffeomorphism, the actual field strength solves
the stress equation and hence differs from~\eqref{eq:fzero} by $c{*F}$.
Maxwell's equations give $Z=\mathsf W(\dd c)$, so
$\mathsf W^{\mathsf T}\mathsf W=d_0\id$ determines $\dd c$.
Since $\omega\ne0$, the two Killing homotopies in~\eqref{eq:brec}
recover $c$ and the potential modulo an exact form. Thus all three
identities hold on physical extractions, and reconstruction gives a
finite-order left inverse modulo gauge on these data.

We now show that the spin equations imply every local linear differential
relation satisfied by physical extractions. Fix the Killing labels and
collect the eight spin components in a column $t$. Solving the spin
equations for $\partial_r t$ gives $\partial_r t=P\partial_p t+Vt$,
as in Sec.~\ref{sec:compare}. Use this system to eliminate all radial
derivatives from a proposed relation. If a nonzero row remains, choose
a radial slice and a point where one of its highest-order coefficients
is nonzero. The row and its successive polar derivatives determine one
Taylor coefficient at each order above a fixed threshold. The eight
extracted components would then have at most $7(N+1)+O(1)$ independent
Taylor coefficients through polar order $N$ on the slice.

In Gaussian normal gauge for the metric and radial gauge for the
potential, the six tangential metric and three tangential potential
components, together with their normal derivatives, give eighteen
functions of $p$. The five constraints determine five of these up to
finitely many initial constants. Indeed, as detailed in Sec.~\ref{sec:compareA},
the scalar constraint fixes one second polar derivative of the induced
metric, the momentum constraints fix three first polar derivatives of
the extrinsic curvature and Gauss' law fixes one first polar derivative
of the normal Maxwell flux. The remaining thirteen functions may be
prescribed analytically. The analytic constraint and evolution equations
therefore realize at least $13(N+1)-O(1)$ independent slice coefficients
through order $N$.

By the left inverse just established, the spin data determine these
slice data up to five gauge functions. Only the restrictions of the
four diffeomorphism parameters and the electromagnetic gauge parameter
to the slice are free. The normal gauge conditions determine their
normal derivatives recursively from these restrictions and the
reconstructed fields. Reconstruction, restoration of the gauge and
elimination of radial derivatives require polar derivatives only through
$N+C$ for some fixed $C$. The proposed relation would thus bound the
number of independent slice coefficients by $(7+5)(N+1)+O(1)$,
a contradiction for large $N$.

Apply this argument to the five combinations in~\eqref{eq:stressconstraints},
$Z-\mathsf W(v)$, $\dd v$ and the four differences in~\eqref{eq:curvinverse}.
Every reduced row vanishes identically. We used analytic solutions only
to test the coefficients, so the identities hold for smooth spin
solutions as well.

One can also check the identities directly in the principal null frame without solving for a perturbed tetrad. First insert \eqref{eq:defect4} in \eqref{eq:Hrec} and use the last two equations of each spin system to replace the connection curls. The first two equations replace the remaining derivatives of the curvature scalars. The five complementary components of the linearized Einstein equation give \eqref{eq:stressconstraints}; the other five components are precisely inverted by \eqref{eq:fzero}. The combinations of exterior derivatives in \eqref{eq:WZ} leave \eqref{eq:completionconstraints}.

Here all differentiations are coefficient differentiations or actions of the displayed first-order operators. To fix their ordering, the radial and angular principal derivatives commute, and multiplication by $\bar\rho^{\,-j}$ obeys
\begin{equation}
 [\partial_r,\bar\rho^{\,-j}]=-j\bar\rho^{\,-j-1},\qquad
 [\partial_\theta,\bar\rho^{\,-j}]=-i\,j a\sin\theta\,\bar\rho^{\,-j-1}.
 \label{eq:commutators}
\end{equation}
More explicitly, use the angular derivative expansion and Leibniz rules
\eqref{recur} below. Start with the four connection rows in
\eqref{eq:defect4}. If their divergence has coefficients $H_0,H_1$,
then the highest coefficients of its two derivatives are $H_1P,H_1$
in the $r,p$ directions. Subsequent leading coefficients are found by
the same right multiplications. Before cancellations, the order bounds are
\[
\begin{array}{c|ccccccccccccc}
 & H^{\rm rec} & & &s,\ f^0 & & & Z,\ v & & & \dd v & & & f^{\rm rec}\\ \hline
 \text{upper bound}&1&&&3&&&4&&&5&&&4
\end{array}
\]
The five stress rows annihilate each coefficient through order three.
For the next test take $\big(I_8-\mathsf W\mathsf W^{\mathsf T}/d_0\big)Z$
through order four, then antisymmetrize the derivatives of
$\mathsf W^{\mathsf T}Z/d_0$ through order five. Both expressions
vanish coefficient by coefficient. Cartan's formula now permits the
use of $f^{\rm rec}$ directly in the Maxwell projections. Applying the two curvature projections to \eqref{eq:Hrec}, followed by these replacements, gives the two Weyl entries of \eqref{eq:curvinverse}. Combining the corresponding middle Weyl and extreme Maxwell projections as in \eqref{eq:invariants} gives its two electromagnetic entries. In this combination the tetrad-rotation terms cancel before a field equation is used. This gives the four scalar inverse relations with their displayed normalization.
\end{proof}

The preceding identities allow us to state the charged reconstruction result.

\begin{theorem}[Charged reconstruction]
\label{thm:charged}
For $Q\,\omega\ne0$, the complete extraction $\mathscr E$ induces a bijection between local physical solutions modulo gauge and the direct sum of the two complete spin-system solution spaces. Its inverse is \eqref{eq:Hrec}, \eqref{eq:brec}.
\end{theorem}
\begin{proof}
Equation~\eqref{eq:stressconstraints} places $s$ in the stress image. Hence \eqref{eq:fzero} solves the Einstein equation. By \eqref{eq:completionconstraints} and the Killing homotopy, $v=\dd c$, and \eqref{eq:WZ} gives both Maxwell equations for $f^{\rm rec}$. Cartan's identity gives $\dd b^{\rm rec}=f^{\rm rec}$. Equation~\eqref{eq:curvinverse} fixes the curvature extraction. In phantom gauge the first two Bianchi equations then fix the connection extraction on the open set where their couplings are nonzero. Continuity extends the equality across their zero sets. The reconstruction itself requires no division by these couplings.

Conversely, the first step in the proof of Lemma~\ref{lem:chargedrec} shows that reconstruction is a left inverse modulo gauge on physical solutions.
\end{proof}

The stress inversion needs $d_0=Q^2/\Sigma^2\ne0$. The Killing homotopies in \eqref{eq:Hrec} and \eqref{eq:brec} need $\omega\ne0$. A constant duality rotation is stationary and hence absent at this frequency. A closed potential $b$ of the given mode is exact, since $-i\omega b=\dd(\iota_T b)$, and contributes only a gauge transformation.

\subsection{The possible charge poles}\label{sec:reconstructionC}

In this subsection we count the inverse powers of $Q$ in the reconstruction formulas. The reconstruction has at worst a simple pole on spin data and at most a double pole on charge-regular curvature data, which is why Secs.~\ref{sec:gauge}--\ref{sec:uniform} will need a separate analysis of the $Q\to0$ limit.

The reconstruction of Secs.~\ref{sec:reconstructionA}--~\ref{sec:reconstructionB} uses the coupling between the two sectors twice. Both steps can introduce inverse powers of $Q$ as the coupling vanishes, even for perturbations with a regular Kerr limit. Here we need only a bound on the pole order, uniform in the separation constant. The removable-pole principle of Lemma~\ref{lem:poles} uses the leading Laurent coefficient, and uniformity allows us to substitute a holomorphic branch $\kappa_S(Q)$ later.

On a fixed exterior patch away from the horizon and axis the background coefficients are locally holomorphic in $Q$ near zero, with the square roots continued from their positive real values. The divisions by $d_0=Q^2/\Sigma^2$ and the phantom normalization introduce only finite-order poles. For holomorphic input the reconstructed fields therefore admit Laurent expansions with finite principal parts.

For regular spin data, the metric in \eqref{eq:Hrec} has no pole. Indeed $H^{\rm rec}$ is built from the connection perturbations in $\delta\cT$ and from the $Q$-independent normalization $Y_0=\bar\rho\,U_0$ of \eqref{eq:MaxY}, and no division by $Q$ occurs.

Recovering the Maxwell field from the curvature can introduce one pole. In \eqref{eq:fzero} an $O(1)$ curvature $s$ must be balanced by the Maxwell stress, which is $O(Qf)$; a weak background field can do this only with a large $f$. Since $F=O(Q)$ and $d_0=O(Q^2)$, the successive orders in the completion are
\[
 f^0=O(Q^{-1}),\qquad Z=O(Q^{-1}),\qquad v=O(Q^{-2}),\qquad c*F=O(Q^{-1}).
\]
The duality angle itself, $c\propto\iota_Tv$, is more singular, since the duality angle of a vanishing field is ill defined. Its effect on the field, $c\,{*F}$, has at most a simple pole because ${*F}=O(Q)$. Thus the reconstruction has at worst a simple charge pole on spin input. This pole reflects the decoupling of the two sectors: at $Q=0$ the Einstein equation no longer contains the Maxwell perturbation, so the metric can no longer determine it.

There is one more pole from the phantom gauge. The charge-regular data $\mathcal E_\pm$ of \eqref{eq:invariants} are mixed at finite charge and reduce to the extreme Maxwell data on Kerr. In phantom gauge, the same information has been moved into $\delta\Psi_1,\delta\Psi_3$ by a null rotation with parameter $-\bar\rho^2\delta\Phi_0/Q$, which diverges as $Q\to0$. The phantom tetrad must rotate by an ever larger amount to hide a finite electromagnetic wave behind an ever weaker Coulomb field. Consequently, converting charge-regular curvature data to phantom-gauge spin data costs at most one additional inverse charge, since
$\psi_1=3\sqrt2M\mathcal E_+/Q$ and
$\psi_{-1}=3M\mathcal E_-/(\sqrt2Q)$.
The connection entries are then obtained from the curvature by the first two Bianchi equations, which divide by the couplings $\mathfrak F_\pm$. These do not add a further pole, because the Bianchi couplings tend to $3M\neq0$; this holds on a sufficiently small fixed exterior patch, where $\mathfrak F_\pm$ do not vanish for small $Q$.

Combining the two steps, we find that reconstruction from charge-regular curvature solutions on a sufficiently small fixed exterior patch gives at most a simple pole in the metric and at most a double pole in the potential
\begin{equation*}
 H^{\rm rec}=O(Q^{-1}),\qquad b^{\rm rec}=O(Q^{-2}).
\end{equation*}
The pole bound is independent of the separation eigenvalue. In Sec.~\ref{sec:gauge} we use the principal Weyl eigenforms to fix a gauge that survives on Kerr. In Sec.~\ref{sec:uniform} we combine this bound with Lemma~\ref{lem:poles} to remove the poles by linear combinations.

\section{Separation from the principal tensor}\label{sec:sep}

We now use the principal tensor to explain why the coupled radiative system separates. We first write the spin equations \eqref{eq:GEeom1}--\eqref{eq:GEeom2} of Appendix~\ref{app:spin} in the chiral form of Gray and Ovcharenko~\cite{GrayOvcharenko}. We then derive Hintz's matrix integrating factor~\cite{Hintz} from the Killing two-form $\dd T^\flat$. Within the Carter family, its transport equation is equivalent to the background Einstein--Maxwell equation contracted with $T$. The transformed coupling separates, allowing us to construct a commuting first-order symmetry before mode decomposition and to recover the separated equations of Hintz~\cite{Hintz} and their charge-regular form due to Motohashi~\cite{Motohashi}.

Our construction uses commuting derivatives, one for each independent variable, and coefficients that split into a function of $r$ plus a function of $p$. We retain the $(t,\phi)$ derivatives as operators until we specialize to a Fourier mode. The principal tensor gives an invariant description of these familiar ingredients of the Teukolsky--Chandrasekhar formalism.

Let $h$ be the principal closed conformal Killing--Yano form with
$\nabla^a h_{ab}=3T_b$ and $T=\partial_{\tau_{\rm C}}$. Use the eigenvalues $r,p$ of its principal blocks,
with orientations fixed by $h=r e^{01}+p e^{23}$. These are scalar invariants of the geometry, so the following quantities, including the rescaled norms $s$ and $v$ of their gradients, are defined without reference to coordinates:
\[
 \rho=r+ip,\quad \Sigma=\rho\bar\rho,\quad
 s=\sqrt{\Sigma}\,|{\rm d}r|,\quad v=\sqrt{\Sigma}\,|{\rm d}p|,\quad
 D=M^2-Q^2,\quad q=Q^2.
\]
In the usual normalization they reproduce $s^2=\Delta=r^2-2Mr+a^2+q$ and
$v^2=a^2-p^2$, whose zeros are the horizon and the axis. Here $\rho$ combines the two eigenvalues into one complex invariant ($\bar\rho$ is the eigenvalue of $h-i{*h}$), and $D>0$ holds in the subextremal regime. We also write $K=h^2+(p^2-r^2)\id$ for the Carter tensor as an endomorphism; it acts as $p^2$ on the boost plane and as $-r^2$ on the rotation plane.

Commuting derivatives are fixed by the geometry. The four derivative directions used below are the normalized gradients of the two eigenvalues and the Lie derivatives along the two Killing fields generated by $h$: 
\begin{align}
g_{\rm base} =\frac{\Sigma}{s^2}\dd r^2+\frac{\Sigma}{v^2}\dd p^2,\qquad
 E_r&=\frac{\Sigma}{s}({\rm d}r)^\sharp=s\partial_r,&
 E_p&=\frac{\Sigma}{v}({\rm d}p)^\sharp=v\partial_p;\nonumber\\
  \Omega&=i\Lie_T,& N&=i\Lie_{KT}.
 \label{directions}
\end{align}
Here $T=\partial_{\tau_{\rm C}}$ is one third of the divergence of $h$, and $KT=\partial_{\sigma_{\rm C}}$ is the image of $T$ under the Carter tensor. The base part of the metric is conformally flat, $\Sigma(\dd x^2+\dd y^2)$ with $\dd x=\dd r/s$ and $\dd y=\dd p/v$. Hence $E_r=\partial_x$ and $E_p=\partial_y$ have norm $\sqrt{\Sigma}$ in $g_{\rm base}$ and unit norm in $\Sigma^{-1}g_{\rm base}$. All four operators commute on scalar components in the invariant principal frame. In particular $E_p=-\partial_\theta$. On a mode $e^{-i\omega t+im\phi}$ we have
$(\Omega,N)=(\omega,a^2\omega-am)$. Keeping $\Omega,N$ as operators will allow us to construct the symmetry in Sec.~\ref{sec:sepD} before Fourier transformation.

Define the frequency functions $k,j$, background invariant $C$ and complex derivatives $P_\pm$ as
\[
 k=r^2\Omega+N,\qquad j=(p^2\Omega-N)/v,\qquad
 C=-\bar\rho^3\Psi_2=M-q/\rho,\qquad
 P_\pm=E_r\pm iE_p .
\]
On a mode, $k=(r^2+a^2)\omega-am$ and $j=m/\sin\theta-a\omega\sin\theta$ obey $k+vj=\Sigma\omega$. Thus the frequency term splits into a radial and an angular part. The operators $P_\pm=\partial_x\pm i\partial_y$ give $P_+\bar\rho=s+v$ and $P_+\rho=s-v$, the scalars $d,f$ used below. The Coulomb components of the Weyl and Maxwell tensors give $C=-\bar\rho^3\Psi_2$ and $Q=2\bar\rho^2\Phi_1$.

\subsection{Chiral equations}\label{sec:sepA}

We combine the phantom-gauge spin data into two-component chiral fields $y_\pm^{(\sigma)}$ and write the eight first-order equations \eqref{eq:GEeom1}--\eqref{eq:GEeom2} in the Gray--Ovcharenko form~\cite{GrayOvcharenko}, with explicit coupling matrices $B$ and $V$.

The eight equations of Appendix~\ref{app:spin} split into two systems of four, one for each spin sign. On the conformally flat base $(r,p)$ of \eqref{directions}, each system takes a Dirac form with the Killing derivatives playing the role of mass terms. One chirality is differentiated only by $P_+=E_r+iE_p$, the other only by $P_-=E_r-iE_p$. The two coupling matrices contain all the nonseparable $(r,p)$ dependence.

For clarity, let $\sigma=\pm1$ denote the spin sign when used as a superscript
or multiplier. In each Bianchi equation, the radial derivative of one curvature scalar is paired with the angular derivative of the other, as in the Cauchy--Riemann equations. Just as $u+iv$ diagonalizes the Cauchy--Riemann system, suitable complex combinations diagonalize the principal part. We use the phantom-gauge components of \eqref{eq:NPvars}, with
$Q\ne0$, and introduce the chiral fields
\begin{align}\label{eq:chiralfields}
 y_\pm^{(+)}&=\Delta^{5/4}\sqrt{\sin\theta}
 \binom{\psi_2\pm i\psi_1/s}{-2Q(k_{\rm NP}\pm i s_{\rm NP}/s)},\nonumber\\
 y_\pm^{(-)}&=\Delta^{-3/4}\sqrt{\sin\theta}
 \binom{\psi_{-2}\mp i s\psi_{-1}}{2Q(n_1\mp i s\ell_1)} .
\end{align}
Here $k_{\rm NP},s_{\rm NP}$ stand for the rescaled connection variables
called $k,s$ in \eqref{eq:NPvars}. The upper components contain the curvature scalars and the lower ones the connection coefficients, so each two-component field pairs a Bianchi equation with its Ricci partner. The various factors in \eqref{eq:chiralfields} have the following roles.
\begin{itemize}\setlength{\itemsep}{0pt}\setlength{\parskip}{0pt}\setlength{\topsep}{2pt}
\item The relative factors $1/s$ (or $s$ for negative spin) compensate the asymmetric normalization of the Kinnersley tetrad ($\ell\sim1$, $n\sim\Delta/2\Sigma$), under which scalars of different boost weight carry different powers of $s=\sqrt\Delta$. Heuristically, they restore the boost-symmetric weighting of the Carter tetrad, in which components of different boost weight can be combined into Cauchy--Riemann pairs.
\item The overall prefactors $\Delta^{5/4}\sqrt{\sin\theta}$ and $\Delta^{-3/4}\sqrt{\sin\theta}$ act as measure factors. They make both spin systems take the same form, and their ratio $\Delta^2$ is the familiar $\Delta^s$ relating the $\pm s$ Teukolsky normalizations.
\item The factor $\mp2Q$ in the lower components keeps the coupling of curvature to connection finite as $Q\to0$ (see below).
\end{itemize}

With these variables the spin equations \eqref{eq:GEeom1}--\eqref{eq:GEeom2} in Appendix~\ref{app:spin}
take the Dirac form of Gray and Ovcharenko~\cite{GrayOvcharenko},
\begin{equation}
 (P_+-B)y_+=V y_-,\qquad (P_-+B)y_-=(\adj V)y_+ ,
 \label{orig}
\end{equation}
where $\adj V$ is the transpose of the cofactor matrix of $V$. The adjugate makes the analogy with the Dirac equation explicit. Applying $P_-$ to the first equation and using the second produces the scalar principal part $P_-P_+=E_r^2+E_p^2$ on the conformally rescaled base. The product $V\adj V=(\det V)\,I$ gives a scalar mass term, as in the passage from the Dirac to the Klein--Gordon equation. Terms involving $B$ and derivatives of the coefficients still require the analysis below.

With $d=s+v$, $f=s-v$, introduce the coupling matrices $B$ and $V$:
\begin{align}
 B&=\begin{pmatrix}0&-iQ\bar\rho/\rho^2\\ iQ\rho/\bar\rho^2&0\end{pmatrix},&
 R&=\frac{3(r-M)}{2s}+\frac{i\sigma k}{s},&
 t&=\frac{3p}{2v}+\sigma j,\nonumber\\
 V&=\begin{pmatrix}
 -R+it+3d/\bar\rho &-3iC/Q\\
 -3iQ\rho/\bar\rho^2&-R-it+3f/\bar\rho
 \end{pmatrix}.
 \label{coeff}
\end{align}
To see how \eqref{orig}--\eqref{coeff} arise, consider the positive-spin system. The first row of $P_+y_+$
combines $s\partial_r\psi_2$ with $i\partial_r\psi_1$, and
the angular derivatives cancel against $i E_p$. The two Bianchi couplings $\mathfrak F_\pm=3C\pm q\bar\rho/\rho^2$ enter through their sum and difference. The half-sum $ \tfrac12(\mathfrak F_++\mathfrak F_-)=3C$, proportional to the Coulomb scalar $C$, couples the two chiralities and gives the entry $V_{12}$. The half-difference $ \tfrac12(\mathfrak F_+-\mathfrak F_-)=\frac{q\bar\rho}{\rho^2}$ exists only because the background is charged, stays within one chirality, and gives $B_{12}$. Thus $B$ is the purely electromagnetic part of the coupling: it is Hermitian, traceless and $O(Q)$, and it vanishes as $Q\to0$. The other matrix $V$ still contains a pole in this normalization. The factor $\mp2Q$ in \eqref{eq:chiralfields} makes $V_{12}$ times the lower component finite as $Q\to0$. The derivative of the scalar prefactor
adds $5(r-M)/(2s)-ip/(2v)$, while the negative-spin prefactor contributes
$-3(r-M)/(2s)-ip/(2v)$. Combined with the spin-coefficient terms, both give the same diagonal terms with reversed
Killing derivatives, so the two spin systems are mirror images that differ only in the sign $\sigma$ of the Killing terms. Here $R$ contains Teukolsky's radial frequency function $k/s$ and $t$ its angular counterpart $j$.

The diagonal entries of $V$ have a separable part, $-R\pm it$, plus the nonseparable terms $3d/\bar\rho$ and $3f/\bar\rho$, and the off-diagonal entries (through $C$ and $\rho/\bar\rho^2$) are also nonseparable. System \eqref{orig} is thus not yet separable, for two reasons: the same-chirality coupling $B$, and the mixed $(r,p)$ dependence of $V$. In Sec.~\ref{sec:sepB} we will remove $B$ by a matrix integrating factor built from $\dd T^\flat$. In Sec.~\ref{sec:sepC} we will show that the same transformation renders $V$ separable.

\subsection{The Killing two-form supplies the integrating factor}\label{sec:sepB}

We now derive the matrix integrating factor $X$ (and $Y=\adj X^\dagger$) that removes the coupling $B$, i.e.\ $P_+X=BX$. Its off-diagonal (Coulomb) entries come from the Killing two-form $\dd T^\flat$ and its diagonal entries from the principal gradients $\dd r,\dd p$. For a general Carter metric the obstruction to this transport is $\dd\mathfrak m$, which vanishes exactly when the background Einstein--Maxwell equation contracted with $T$ holds, singling out the Kerr--Newman--NUT-type profiles \eqref{profiles}.

Of the two obstructions to separating \eqref{orig}, the easier to remove is the same-chirality coupling $B$, the purely electromagnetic part of the Bianchi couplings. For the ordinary differential equation $y'=By$ one would use an integrating factor, $y=Xz$ with $X'=BX$. Here the derivative is the complex derivative $P_+$, so we look for a $2\times2$ matrix $X$ with $(P_+-B)(Xz)=X\,P_+z$, i.e.\ $P_+X=BX$. Hintz~\cite{Hintz} obtained the matrix integrating factor
by solving the transport equations using scalar derivative identities. Here we derive the same matrix from the two-form of the primary Killing field. This identifies the obstruction to transport before imposing the background equations. Within the Carter family the transport condition amounts to the Einstein--Maxwell equation contracted with $T=\partial_{\tau_{\rm C}}$.

To distinguish geometric identities from consequences of the field equations, we temporarily let $s^2=L(r)$ and $v^2=P(p)$ be arbitrary positive functions
in the Carter metric
\[
 g=-\frac{L}{\Sigma}\vartheta_r^2+\frac{\Sigma}{L}{\rm d}r^2
 +\frac{\Sigma}{P}{\rm d}p^2+\frac{P}{\Sigma}\vartheta_p^2,\qquad
 \vartheta_r={\rm d}\tau_{\rm C}+p^2{\rm d}\sigma_{\rm C},\quad
 \vartheta_p={\rm d}\tau_{\rm C}-r^2{\rm d}\sigma_{\rm C}.
\]
We keep $F={\rm d}(-Qr\vartheta_r/\Sigma)$ and the matrix $B$ of
\eqref{coeff}. Only the background transport is considered for these
arbitrary functions; we do not assume the perturbation equations
\eqref{orig} hold off shell.

The off-diagonal (Coulomb) entries come from the Killing two-form $\dd T^\flat$. This is the Komar two-form: its divergence is the Ricci current, $\nabla_a(\dd T^\flat)^{ab}=-2\Ric^b{}_aT^a$, and its flux defines the Komar mass. The diagonal entries come from the gradients of the eigenvalues, $d=P_+\bar\rho$ and $f=P_+\rho$. Define the Killing two-form $U_T$ and a complex scalar $\bar C_T$ by
\begin{align}
 & U_T={\rm d}T^\flat
 =e\,\vartheta_r\wedge{\rm d}r+b\,{\rm d}p\wedge\vartheta_p,\qquad
 e=\frac{L'}{\Sigma}-\frac{2r(L-P)}{\Sigma^2},\qquad
 b=\frac{P'}{\Sigma}+\frac{2p(L-P)}{\Sigma^2};\\
& \bar C_T =\tfrac12\rho^2(e+ib),\qquad
 \mathfrak m=\bar C_T+\frac{q}{\bar\rho}
 =\frac{\rho(L'+iP')/2-(L-P)+q}{\bar\rho}.\label{mass}
\end{align}
Here $e,b$ are the principal components of $\mathrm dT^\flat$, distinct
from those of $F$. For Kerr--Newman, $\mathfrak m=M$ and
$C_T=M-q/\rho=-\bar\rho^3\Psi_2$. In the static limit this scalar reduces to the Reissner--Nordstr\"om Komar mass $M-Q^2/r$ of a sphere of radius $r$. In the rotating case $\bar C_T$ is a pointwise component of the Killing two-form. The combination relevant to transport is $\bar C_T+q/\bar\rho$, in which the position dependence cancels.

To state this covariantly, write $\mathcal H=h+i{*h}$ with $*e^{01}=-e^{23}$, and
$\langle U,V\rangle=\tfrac12 U_{ab}V^{ab}$ with no complex conjugation.
The source of $\dd\mathfrak m$ will be the trace-reversed background residual
\[
 \mathcal E^a{}_b={\rm Ric}^a{}_b-2F^{ac}F_{bc}
             +\tfrac12\delta^a_b F^{cd}F_{cd},
\]
which vanishes on Einstein--Maxwell solutions. The following proposition makes the separation between kinematics and dynamics precise. The diagonal slots of the transport equation for $X_T$ hold identically, for any $L,P$. The off-diagonal slots hold if and only if $\mathfrak m$ is constant, i.e.\ if and only if $\mathcal E(T)=0$.

\begin{proposition}[Background transport identity]
The scalar in \eqref{mass} and its derivative satisfy
\begin{equation}
 \boxed{\displaystyle
 \mathfrak m=-\frac{\rho}{2}\langle {\rm d}T^\flat,\mathcal H\rangle
              +\frac{q}{\bar\rho},\qquad
 {\rm d}\mathfrak m=-\rho\,\iota_{\mathcal E(T)}\mathcal H .}
 \label{tensor}
\end{equation}
Put $d=P_+\bar\rho=s+v$, $f=P_+\rho=s-v$. The matrix built from
the two principal gradients and $U_T$ obeys
\begin{equation}
 X_T=\begin{pmatrix}Qd/\rho&-iC_T\\i\bar C_T&Qf/\bar\rho\end{pmatrix},
 \qquad (P_+-B)X_T=
 \begin{pmatrix}0&-iP_+\overline{\mathfrak m}\\
 iP_+\mathfrak m&0\end{pmatrix}.
 \label{obstruction}
\end{equation}
The right side vanishes precisely when the background Einstein--Maxwell
equation contracted with $T$ holds. In this Carter family it is equivalent to
\begin{equation}
 L=c r^2-2M r+k_0+q,\qquad P=-c p^2+2n p+k_0
 \label{profiles}
\end{equation}
for real constants, with $\mathfrak m=M+i n$.
\end{proposition}

\begin{proof}
The expression for $\mathfrak m$ follows from
$\mathcal H=\rho(\vartheta_r\wedge{\rm d}r-i{\rm d}p\wedge\vartheta_p)$.
The diagonal entries of \eqref{obstruction} follow without using any
field equation. Indeed $P_+d=(L'+iP')/2$, $P_+f=(L'-iP')/2$ and
$df=L-P$, so \eqref{mass} gives
\begin{equation}
 P_+(d/\rho)=\bar\rho\,\bar C_T/\rho^2,\qquad
 P_+(f/\bar\rho)=\rho C_T/\bar\rho^2 .
\end{equation}
The other two entries are the derivatives of
$\bar C_T=\mathfrak m-q/\bar\rho$ and $C_T=\overline{\mathfrak m}-q/\rho$.
Both derivatives of $\mathfrak m$ vanish if the right side of
\eqref{obstruction} vanishes, since conjugation gives $P_-\mathfrak m=0$
as well.

To identify the source, write $J_T^b=\nabla_a U_T^{ab}=-2{\rm Ric}^b{}_a T^a$.
Raising the two indices and using $\sqrt{|\det g|}=\Sigma$ gives
\[
 \Sigma J_T^{\tau_{\rm C}}=\partial_r(r^2e)+\partial_p(p^2 b),\qquad
 \Sigma J_T^{\sigma_{\rm C}}=\partial_r e-\partial_p b,\qquad J_T^r=J_T^p=0.
\]
Thus $\vartheta_r(J_T)=e_r+2(re+pb)/\Sigma$ and
$\vartheta_p(J_T)=b_p+2(re+pb)/\Sigma$. Closure of $U_T$ gives
$e_p=-b_r=2(rb-pe)/\Sigma$. Differentiating \eqref{mass} now yields
\begin{align}
 \partial_r\mathfrak m&=\tfrac12\rho^2
  \left(\vartheta_r(J_T)-2q/\Sigma^2\right),&
 \partial_p\mathfrak m&=\tfrac i2\rho^2
  \left(\vartheta_p(J_T)+2q/\Sigma^2\right).
 \label{source}
\end{align}
In the principal frame the trace-reversed Maxwell source
$2F^{ac}F_{bc}-\tfrac12\delta^a_b F^{cd}F_{cd}$ has eigenvalues
$-q/\Sigma^2$ and $q/\Sigma^2$ on the radial and angular planes.
Since $\vartheta_r(T)=\vartheta_p(T)=1$, the two brackets are exactly
the two components of the contracted residual multiplied by $-2$.
For $V=\mathcal E(T)$, tangent to the Killing orbits,
$\iota_V\mathcal H=\rho[\vartheta_r(V)\,{\rm d}r+i\vartheta_p(V)\,{\rm d}p]$.
This gives \eqref{tensor} including the sign of the Maxwell correction.

Finally, for constant $\mathfrak m=M+in$ the imaginary part of
\eqref{mass} gives $p(L'/2+M)+r(P'/2-n)=0$.
Independence of $r,p$ gives $L'/2+M=cr$ and $P'/2-n=-cp$,
including $p=0$ by continuity. The real part fixes the difference
of the integration constants to $q$. The converse follows by
substitution.
\end{proof}

Equation~\eqref{tensor} is a local conservation law. Within the Carter family, $\dd\mathfrak m=0$ precisely when the Einstein--Maxwell equation contracted with $T$ holds. For the profiles above $\mathfrak m=M+in$, with real part the mass parameter and imaginary part the NUT parameter. This is the gravitational counterpart of the constancy of $Q=2\bar\rho^2\Phi_1$ in the aligned Maxwell solution.

Return now to Kerr--Newman with $c=1$, $n=0$, $k_0=a^2$. Equation
\eqref{obstruction} explains the choice of scalar seeds for the
transport equations. Starting one column with $i\bar C_T$ and the other
with $-iC_T$ forces the remaining entries by the two off-diagonal
couplings in $B$ at $Q\ne0$. The diagonal identities above ensure
consistency. Since $\mathfrak m=M$, the obstruction in \eqref{obstruction} vanishes and $X_T$ specializes to $X$. The two chiral frames are related by the adjugate of the conjugate transpose, denoted here by $\adj(X^\dagger)$.
\begin{equation}
 X=\begin{pmatrix}Qd/\rho&-iC\\i\bar C&Q f/\bar\rho\end{pmatrix},
 \qquad Y=\adj(X^\dagger)=
 \begin{pmatrix}Q f/\rho&iC\\-i\bar C&Qd/\bar\rho\end{pmatrix}.
 \label{frame}
\end{equation}
In fact $P_+X=BX$ and $P_-Y=-BY$ since $B^\dagger=B$ and
$\operatorname{tr}B=0$. The partner $Y$ is needed for the negative chirality in \eqref{orig}. Conjugating $P_+X=BX$ with $B^\dagger=B$ gives $P_-X^\dagger=X^\dagger B$, and $\operatorname{tr}B=0$ means that $\det X$ is transported trivially, $P_+\det X=(\operatorname{tr}B)\det X=0$. Hence $\adj(X^\dagger)=\det(X^\dagger)(X^\dagger)^{-1}$ solves the partner equation. Their common determinant is
$q df/\Sigma-|C|^2=-D$. This nonzero constant ($Q^2<M^2$) guarantees that $X$ and $Y$ are invertible throughout the exterior, so that $y_+=Xz_+$, $y_-=Yz_-$ are legitimate changes of variables. At $Q=0$, where $B=0$, $X$ reduces to the constant matrix $M\big(\begin{smallmatrix}0&-i\\ i&0\end{smallmatrix}\big)$, so the integrating factor is trivial on Kerr, as it should be. This is a pair of transports along different
complex directions ($P_+$ for $X$, $P_-$ for $Y$). In two real dimensions each is a $\bar\partial$-type problem, which always has local solutions, so it does not require a flat connection in both directions.
The choice of Coulomb seeds fixes a convenient frame without claiming uniqueness: $X$ is unique only up to right multiplication by a matrix annihilated by $P_+$.

\subsection{Why the potential separates}\label{sec:sepC}

The same change of variables $y_+=Xz_+$, $y_-=Yz_-$ that removes $B$ also separates the radial and angular dependence of $V$. We show this for both the static part \eqref{static} and the Killing-derivative part \eqref{kill} of $W=X^{-1}VY$.

The key is that the integrating factor is built from the background invariants $C$ and $Q$, the same objects that carry the nonseparable dependence of $V$, and the transformation cancels precisely these factors.

Set $y_+=X z_+$, $y_-=Y z_-$. Using $P_+X=BX$ and $P_-Y=-BY$, \eqref{orig} becomes $P_+z_+=Wz_-$, $P_-z_-=(\adj W)z_+$: $B$ has disappeared, and the Dirac form with the adjugate is preserved. The transformed upper potential $W=X^{-1}VY$ suffices,
since $Y^{-1}(\adj V)X=\adj W$. This follows from $\adj(AB)=\adj B\,\adj A$ and $\det X=\det Y\,(=-D)$. We compute $W$ in two steps. Because $X$ and $Y$ contain only background data while $V$ is linear in the Killing derivatives, $W$ splits cleanly into a static part (with $\Omega=N=0$) and a part linear in $\Omega,N$, and each can be treated separately.

The static part is triangular. First set the Killing derivatives to zero and let
$l_\pm=(r-M)/(2s)\pm ip/(2v)$. Then
\begin{equation}
 W_{\rm stat}=3\begin{pmatrix}l_+&0\\-iM/Q&l_-\end{pmatrix}.
 \label{static}
\end{equation}
Conjugation by $X,Y$ thus cancels all the nonseparable pieces of $V_{\rm stat}$ ($3d/\bar\rho$, $3f/\bar\rho$, $C/Q$ and $Q\rho/\bar\rho^2$), and two background facts are responsible. To check this, the upper right entry of $(V_{\rm stat}Y-XW_{\rm stat})/3$
cancels directly. The lower left is $if(M-\bar C-q/\bar\rho)/\bar\rho=if(M-\mathfrak m)/\bar\rho$. It vanishes because the total complex mass is conserved, $\mathfrak m=M$, i.e.\ by the transport identity \eqref{tensor} of Sec.~\ref{sec:sepB}, used here a second time. The diagonals are $Q/(\rho\bar\rho)$ and $Q/\bar\rho^2$, respectively,
times the same vanishing numerator
\[
 -(\rho-M)\bar\rho+df+\rho C=0 ,
\]
which vanishes by the Kerr--Newman identity $df=L-P=\Sigma-2Mr+q$. What survives is separable. The diagonal entries $3l_\pm$ are the familiar spin-weight terms, radial plus angular, with $(r-M)/s=\Delta'/(2\sqrt\Delta)$ and $p/v=\cot\theta$. The off-diagonal entry is a constant. In particular the triangular constant is fixed by the background mass, $-3iM/Q=-2i\eta$ with $\eta=3M/(2Q)$. This is the origin of the $1/Q$ in the first-order separation constant of Secs.~\ref{sec:sepD}--~\ref{sec:sepE}: the leftover Bianchi coupling $3M$, divided by the charge used to normalize the connection components in \eqref{eq:chiralfields}.

The Killing part separates because $k+vj=\Sigma\Omega$. The frequency terms of $V$ carry the factors $k/s$ and $j$, which are separable, but conjugation by $X$ produces products of $\rho,\bar\rho$ with $\Omega$, which are not obviously so. For the Killing terms put $Z=\operatorname{diag}(1,-1)$.
Using $k+vj=\Sigma\Omega$ gives
\begin{subequations}
\begin{align}
 V_{\rm Kill}Y-X\,i\sigma(k/s+jZ)
 &=-2i\sigma Q\Omega\,\operatorname{diag}(\bar\rho,\rho),\\
 X\operatorname{diag}(\rho,\bar\rho)Y
 &=-D\operatorname{diag}(\bar\rho,\rho).
\end{align}
\end{subequations}
In matrix expressions scalars multiply the identity. The first identity isolates the part of the frequency terms that is not already of Teukolsky form. The second converts the quadratic, nonseparable factor $\Sigma=\rho\bar\rho$ into the \emph{linear} quantities $\rho,\bar\rho$, and linear functions of $\rho=r+ip$ are automatically sums of a radial and an angular term. Hence
\begin{equation}
 W_{\rm Kill}=i\sigma\left(\frac{k}{s}+jZ\right)+
 \frac{2i\sigma Q\Omega}{D}
 \begin{pmatrix}Q f&i(M\rho-q)\\-i(M\bar\rho-q)&Q d\end{pmatrix}.
 \label{kill}
\end{equation}
The first term is Teukolsky's frequency structure. The second is the coupling of a time-dependent perturbation to the static Coulomb field: it is proportional to $Q\Omega$ and vanishes on Kerr.

Every entry of \eqref{static} and \eqref{kill} is now a sum of radial
and angular terms, i.e.\ the potential separates. The relative signs of the two frequency shifts follow
from $f=s-v$ and $d=s+v$. The radial part $s$ of the charge term enters both chiral components with the same sign, while the angular part $v$ enters with opposite signs, i.e.\ with the matrix $Z$ that already multiplies $j$. The charge therefore acts as a frequency shift, $k\to k+2\Omega q\Delta/D$ radially and $j\to j-2\Omega qv/D$ angularly, which reappears as $K_Q$ and $t_Q$ in Sec.~\ref{sec:sepD}. Entrywise additivity is necessary but not by itself sufficient to separate a \emph{matrix} first-order system. In Sec.~\ref{sec:sepD} we will organize $W$ into radial scalars and an angular matrix that commute with each other, which turns this additivity into a genuine product separation and yields the first-order symmetry.

\subsection{The first-order symmetry before Fourier transformation}\label{sec:sepD}

In this subsection, we split the transformed operator as $\cD_H=E_r-\mathcal B-\cA$, with $\cA$ purely angular, and build the first-order operator $\cK_y=UG_{\rm ch}\cA U^{-1}$, which commutes with the chiral operator without any Fourier decomposition. Its eigenvalue $\lambda$ is the first-order separation constant, and on an eigenspace the radial system reduces to Hintz's equations~\cite{Hintz}.

The remaining matrix structure can be treated as for the Dirac equation on Kerr~\cite{Chandrasekhar1976} and Kerr--Newman~\cite{Page1976}. There the radial and angular Dirac operators anticommute, and inserting the chirality matrix $\gamma^5$ produces the Carter--McLenaghan operator~\cite{CarterMcLenaghan1979}, i.e. a first-order operator that commutes with the full Dirac operator and whose eigenvalue is Chandrasekhar's separation constant. Below, the matrix $G_{\rm ch}$ plays the role of $\gamma^5$.

We can sort $W$ by matrix type. Every complex $2\times2$ matrix decomposes into multiples of $\id$ and of the rotation $J$ (with $J^2=-\id$), plus a symmetric traceless part. Sec.~\ref{sec:sepC} showed that this decomposition also separates the variables: radial data appear only in the $\{\id,J\}$ part, and angular data only in the symmetric traceless part. Write $J=\left(\begin{smallmatrix}0&-1\\1&0\end{smallmatrix}\right)$ and set
\begin{align}
 \eta&=\frac{3M}{2Q},&
 R_0&=R+\frac{2i\sigma q s}{D}\Omega,&
 R_1&=i\eta-\frac{2\sigma Q(Mr-q)}D\Omega,\nonumber\\
 t_Q&=t-\frac{2\sigma qv}D\Omega,&
 u_Q&=-\eta-\frac{2\sigma QMp}D\Omega,&
 \Theta&=\begin{pmatrix}t_Q&u_Q\\u_Q&-t_Q\end{pmatrix}.
\end{align}
Here $R_0$ is the Teukolsky-like radial term with the charge-shifted frequency, $R_1$ is the triangular constant $i\eta$ of \eqref{static} plus a radial frequency term, and the angular symmetric traceless matrix $\Theta$ has the shifted angular function $t_Q$ on its diagonal and the constant $-\eta$ plus an angular frequency term off it. Equations \eqref{static} and \eqref{kill} can be rewritten as $W=R_0\id-R_1 J+i\Theta$, and correspondingly $\adj W=(\operatorname{tr}W)\id-W=R_0\id+R_1J-i\Theta$.

With $P_\pm=E_r\pm iE_p$, the transformed system $P_+z_+=Wz_-$, $P_-z_-=(\adj W)z_+$ can be written as $E_rz=(\mathcal B+\cA)z$ for $z=(z_+,z_-)$, collecting the radial scalars into $\mathcal B$ and the angular derivative together with $\Theta$ into $\cA$. Define
\begin{align}
 \cI&=\begin{pmatrix}0&\id\\\id&0\end{pmatrix},&
 \cJ&=\begin{pmatrix}0&-J\\J&0\end{pmatrix},&
 \cS&=\cI\cJ,\qquad G_{\rm ch}=-i\cS,\nonumber\\
 \cA&=\begin{pmatrix}-i E_p\id&i\Theta\\-i\Theta&i E_p\id\end{pmatrix},&
 \mathcal B&=R_0\cI+R_1\cJ,&
 \cD_H&=E_r-\mathcal B-\cA .
\end{align}
Let $\cD_y$ denote the left side minus the right side of \eqref{orig}
and $U=\operatorname{diag}(X,Y)$ encode the matrix integrating factors~\eqref{frame} of both chiralities. Then $\cD_y U=U\cD_H$, which is the statement of Secs.~\ref{sec:sepB} and \ref{sec:sepC} in operator form.

$\cA$ alone is not a symmetry, but $G_{\rm ch}\cA$ is. Indeed, the angular operator $\cA$ commutes with $E_r$, but it anticommutes with the constant matrices $\cI,\cJ$ in $\mathcal B$, because $J$ anticommutes with every symmetric traceless matrix. Hence $\cA$ does not commute with $\cD_H$, just as the angular Dirac operator anticommutes with the radial one.
We therefore introduce the matrix $G_{\rm ch}$ that commutes with $\cA$ but anticommutes with $\cI$ and $\cJ$:
\begin{equation*}
 G_{\rm ch}=-i\cI\cJ,\qquad
 G_{\rm ch}^2=\id,\quad [G_{\rm ch},\cA]=0, \quad \{G_{\rm ch},\cI\}=\{G_{\rm ch},\cJ\}=0.
\end{equation*}
Then the product $G_{\rm ch}\cA$ commutes with $\cI$ and $\cJ$ (two sign flips cancel), hence with $\mathcal B$, with $E_r$ and with $\cA$, i.e.\ with the whole operator $\cD_H$. $G_{\rm ch}$ is a chirality-type grading ($G_{\rm ch}^2=1$, with eigenvalues $\pm1$), the analogue of $\gamma^5$.

The following proposition gives a first-order symmetry of the original chiral system, before any Fourier transformation:

\begin{proposition}
On the unseparated chiral components in the invariant principal frame,
the first-order operator
\begin{equation}
 \cK_y=U G_{\rm ch}\cA U^{-1}
 \quad\text{satisfies}\quad
 [\cD_y,\cK_y]=0,\qquad \cK_y^2=U\cA^2 U^{-1}.
 \label{first}
\end{equation}
\end{proposition}
\begin{proof}
The matrix $J$ anticommutes with every symmetric traceless two-by-two
matrix. Hence $\cA$ anticommutes with $\cI,\cJ$, commutes with $G_{\rm ch}$, and
$G_{\rm ch}^2=\id$. The commuting directions in \eqref{directions} give
$[E_r,\cA]=0$ and $[R_j,\cA]=0$. Since $G_{\rm ch}$ also anticommutes with
$\cI,\cJ$, the product $G_{\rm ch}\cA$ commutes with $\mathcal B$.
Conjugating gives both identities, with the derivatives acting on $U^{-1}$
as well as the components.
\end{proof}

The operator $\cK_y$ is \emph{first order}, since $\cA$ contains a single angular derivative. It acts on the unseparated fields, with $\Omega$ and $N$ appearing as operators inside $\Theta$, so no Fourier decomposition is needed; this is why the Killing derivatives were kept as operators from the start of this section. Its square, $\cK_y^2=U\cA^2U^{-1}$, is the conjugate by $U$ of the second-order angular operator $\cA^2$, the analogue of Carter's constant. This mirrors the geometry of Sec.~\ref{sec:operator}, where the Killing--Yano tensor is a ``square root'' of the Carter tensor, $K_{ab}=f_a{}^cf_{cb}$. The first-order separation constant therefore carries a sign that its square does not.

Note that the same symmetry has radial and angular forms. Indeed, in this frame the radial representative of Gray--Ovcharenko~\cite{GrayOvcharenko} is $G_{\rm ch}(E_r-\mathcal B)=G_{\rm ch}\cD_H+G_{\rm ch}\cA$.
The angular representative therefore agrees on solutions. This is the field-theory version of the fact that Carter's constant can be written either through the radial or through the angular motion of a geodesic.

We now separate on a symmetry eigenspace. On a Killing
mode, $\cA$ and $G_{\rm ch}$ commute. We can therefore solve the eigenvalue equation for $\cA$ in each eigenspace of the involution $G_{\rm ch}$, without assuming diagonalizability of the angular problem. Since $\cI$ anticommutes with both, $\cA u=\lambda u$ and $G_{\rm ch} u=u$ imply $\cA\cI u=-\lambda\cI u$ and
$G_{\rm ch}\cI u=-\cI u$. Both vectors have $G_{\rm ch}\cA$ eigenvalue $\lambda$. For each such $u$, the span of $u,\cI u$ is preserved by $\cA$ and by $\mathcal B$, since $\cJ u=i\cI u$ and $\cJ\cI u=-iu$. This gives a two-component radial system for each angular solution.
Substituting $z=z_1(u+\cI u)-iz_2(u-\cI u)$ gives 
\begin{equation}\label{eq:radial-z}
 \boxed{(E_r-R_0)z_1=(R_1-i\lambda)z_2},\qquad
 \boxed{(E_r+R_0)z_2=(R_1+i\lambda)z_1}.
\end{equation}
These are the Hintz equations~\cite{Hintz} in our frame. The angular dependence is carried by $u(p)$, which solves the angular eigenproblem $\cA u=\lambda u$, and $\lambda$ is the first-order separation constant.
The proof uses the canonical principal directions and the Kerr--Newman Coulomb identities. It gives a local construction in a preferred frame.

For the mode formulas of the next subsection, which make the charge dependence explicit, we write $\eta_Q=\eta$, $K_0=k$, $K_Q=k+2\omega q\Delta/D$, $d_Q=2\omega Q(Mr-q)/D$ and $b_Q=2\sigma\omega Mp/D$. Here $K_Q$ is the charge-shifted radial frequency function of Sec.~\ref{sec:sepC}. Thus $R_1=i\eta_Q-\sigma d_Q$ and $u_Q=-\eta_Q-Qb_Q$. The constant $\eta_Q=3M/(2Q)$, inherited from the triangular constant of \eqref{static}, is the source of the $1/Q$ pole of $\lambda$ that Sec.~\ref{sec:sepE} removes.

\subsection{Charge-regular radial and angular variables}\label{sec:sepE}

We remove the $1/Q$ pole of $\lambda$ by reparametrizing it through $\mu=\lambda^2-\eta_Q^2$, $\Lambda_Q$ and the branch sign $\epsilon$, and rewrite the angular and radial equations in variables whose coefficients have finite $Q\to0$ limits. This reproduces Motohashi's charge-regular equations~\cite{Motohashi} and identifies, in the Kerr limit, the spin weight $s_{\rm K}$ and Teukolsky separation constant of each branch.

The pole in $\lambda$ comes from the triangular constant $\eta_Q=3M/(2Q)$ in Sec.~\ref{sec:sepD}. Rescaling the eigenvalue and the components leaves a discrete label, the branch sign $\epsilon$, which distinguishes gravitational from electromagnetic perturbations in the Kerr limit.

For fixed finite $\mu$ and small $Q$, one has $\lambda=\epsilon[3M/(2Q)+Q\mu/(3M)+O(Q^3)]$. The leading coefficient is universal up to the branch sign. We therefore put
\begin{equation}
 \mu=\lambda^2-\eta_Q^2,\qquad
 \Lambda_Q=\sqrt{1+\frac{4Q^2\mu}{9M^2}},\qquad
 \lambda=\epsilon \eta_Q\Lambda_Q,\qquad \epsilon=\pm1,\qquad
 \tau=\sigma\epsilon,                            \label{eq:spectral}
\end{equation}
using the branch $\Lambda_Q\to1$ near zero charge. Away from this continuation
chart one may instead keep $\lambda$ as the parameter. Here $\mu$ is a finite, Carter-like separation constant. The sign $\epsilon$ is the limit of the normalized eigenvalue, $\lambda/\eta_Q=\epsilon\Lambda_Q\to\epsilon$, i.e.\ of the eigenvalue of the normalized field symmetry $\widehat{\mathbb K}$ of Sec.~\ref{lift}, whose $Q\to0$ limit is $(H,b)\mapsto(H,-b)$. Thus $\epsilon=+1$ labels the gravitational branch and $\epsilon=-1$ the electromagnetic one. Both branches have the same $\mu$, since $\mu$ depends only on $\lambda^2$. The first-order symmetry distinguishes the two branches even when its square cannot. The combination $\tau=\sigma\epsilon$ records how the spin sign and the branch combine, and it fixes which component of each pair below is the large one.

We first rescale the small angular component. On an eigenvector of the symmetry with $G_{\rm ch}u=u$, i.e.\ in
$\ker(\cS-i)$, we write $u=(if_1,f_1,-if_2,f_2)^T$ and
$(f_1,f_2)^T=2^{-1/2}(p_0+n_0,p_0-n_0)^T$. On each branch one of $n_0,p_0$ is $O(1)$ and the other is $O(Q)$ relative to it, because the eigenvalue equation balances an $O(1)$ angular derivative against the $O(1/Q)$ off-diagonal entry $u_Q\approx-\eta_Q$ of $\Theta$. To work with two $O(1)$ functions we divide the small one by $1/(2\eta_Q)\propto Q$, i.e.\ we write it as $i\zeta/(2\eta_Q)$; this turns both into $O(1)$ functions $\chi,\zeta$.
Define $(n_0,p_0)=(\chi,i\zeta/(2\eta_Q))$ for $\epsilon=+$ and
$(-i\zeta/(2\eta_Q),\chi)$ for $\epsilon=-$. The angular eigenproblem becomes
\begin{align}
 (\partial_\theta+\epsilon t_Q)\chi&=\beta_Q\zeta,&
 (\partial_\theta-\epsilon t_Q)\zeta&=\gamma_Q\chi,\label{eq:regular-ang}\\
 \beta_Q&=\frac{1+\Lambda_Q}{2}+\frac{Q^2b_Q}{3M},&
 \gamma_Q&=3Mb_Q-\frac{2\mu}{1+\Lambda_Q}.\nonumber
\end{align}
Both coefficients are finite at $Q=0$, with $\beta_Q\to1$ and $\gamma_Q\to6\sigma\omega p-\mu$. The operators $\partial_\theta\pm\epsilon t_Q$ have the form of Chandrasekhar's spin-raising and spin-lowering angular operators with a charge-dependent shift. Here $t$ contains $m/\sin\theta-a\omega\sin\theta$ together with a $\cot\theta$ spin-weight term.

Before rescaling the radial pair we extract the oscillatory phase and pass to the Teukolsky normalization. We fix the phase by
$H_Q'/H_Q=iK_Q/\Delta$, the radial analogue of $e^{i\omega r_*}$ built with the charge-shifted frequency function $K_Q$.
The transformation from \eqref{eq:radial-z} is
\begin{align}
 w&=H_Q\Delta^{3\sigma/4}
\begin{cases}z_2,&\sigma=+\,,\\z_1,&\sigma=-\,,\end{cases}&
 w_\sharp&=H_Q\Delta^{(-2+3\sigma)/4}
\begin{cases}z_1,&\sigma=+\,,\\z_2,&\sigma=-\,.\end{cases}
 \label{eq:radial-phase}
\end{align}
The powers of $\Delta$ convert the half-integer-power operator $E_r=\sqrt\Delta\,\partial_r$ of the chiral formalism into operators with polynomial coefficients in $r$. That is the form in which Frobenius expansions at the horizon and analytic continuation in $Q$ are natural. The physical curvature reconstruction uses $H_Q^{-1}$, so its radial phase is $\exp(-i\int K_Q/\Delta\,\dd r)$. The auxiliary transformation gives
\[
 w'=(R_1+i\sigma\lambda)w_\sharp,\qquad
 \Delta w_\sharp'+B_Q w_\sharp=(R_1-i\sigma\lambda)w,\qquad
 B_Q=\frac{1-3\sigma}{2}\Delta'-2iK_Q.
\]
As in the angular case, one component of this pair is small relative to the other on each branch, and we rescale it. We set $w_\flat=2i\eta_QMw_\sharp$ for $\tau=+$ and
$w_\flat=Mw_\sharp/(2i\eta_Q)$ for $\tau=-$. In retained-component order
$(W,V)=(w,w_\flat)$ or $(w_\flat,w)$, respectively, this is
\begin{align}  \mathcal D_\tau W&=F_QV,&\mathcal D_{-\tau}V&=\widetilde G_QW,   \label{eq:regular-rad}\\
\mathcal D_+&=M\partial_r,&  \mathcal D_-&=M^{-1}(\Delta\partial_r+B_Q),\nonumber\\  F_Q&=\frac{1+\Lambda_Q}{2}+\frac{i\sigma d_Q}{2\eta_Q},&  \widetilde G_Q&=\frac{2\mu}{1+\Lambda_Q}-2i\sigma \eta_Q d_Q.\nonumber
\end{align}

The coefficients are again finite at $Q=0$: $F_Q\to1$ and $\widetilde G_Q\to\mu-6i\sigma\omega r$, where the frequency term survives through $\eta_Qd_Q\to3\omega r$, the product of a pole and a zero.
These are precisely the charge-regular variables and ODEs of Motohashi~\cite{Motohashi}. The derivation above retains the first-order
branch constraint in \eqref{eq:spectral}; it is not inferred merely from
the equality of squared principal symbols. This matters because the squared problem depends on $\lambda$ only through $\mu$, and has therefore lost the sign $\epsilon$ that identifies the gravitational and electromagnetic branches.

Next, consider the products
\[
 \beta_Q\gamma_Q=-\mu+3Mb_Q+Q^2b_Q^2,\qquad
 F_Q\widetilde G_Q=\mu+d_Q^2-2i\sigma \eta_Q d_Q.
\]
They act as effective potentials of the scalar equations below, and both are manifestly regular at $Q=0$, since the only potentially singular term, $\eta_Qd_Q$, is finite. Eliminating a component gives
\begin{align}
 &(\partial_\theta-\epsilon t_Q)
 [\beta_Q^{-1}(\partial_\theta+\epsilon t_Q)\chi]-\gamma_Q\chi=0,      \label{eq:ang2}\\
 &\mathcal D_{-\tau}[F_Q^{-1}\mathcal D_\tau W]-\widetilde G_QW=0.\label{eq:rad2}
\end{align}
The inverses are $\zeta=\beta_Q^{-1}(\partial_\theta+\epsilon t_Q)\chi$
and $V=F_Q^{-1}\mathcal D_\tau W$. These scalar reductions apply only where the displayed denominators are nonzero. At isolated zeros of $\beta_Q$ or $F_Q$, which can occur for $Q\neq0$, the second-order equations acquire singularities created by the elimination itself. Equations
\eqref{eq:regular-ang}, \eqref{eq:regular-rad} apply through their zeros, so the first-order systems are the fundamental objects.

At fixed $r,\omega,\mu$, the coefficients of \eqref{eq:regular-ang} and \eqref{eq:regular-rad} have finite $Q\to0$ limits, and the equations reduce to Teukolsky's for the appropriate spin.
The Kerr spin is $s_{\rm K}=\sigma(3+\epsilon)/2$, i.e.\ $2\sigma$ on the gravitational and $\sigma$ on the electromagnetic branch, and
$\bar\lambda_{s_{\rm K}}=\mu-s_{\rm K}(1+\tau)$, with
$\bar\lambda_s=A_s+a^2\omega^2-2am\omega$. For both spin signs this gives $\bar\lambda_{s_{\rm K}}+s_{\rm K}=\mu-2$ on the gravitational branch and $\mu+1$ on the electromagnetic branch. A single regular parameter $\mu$ and the sign $\epsilon$ thus interpolate continuously between the coupled Kerr--Newman modes and the decoupled spin-2 and spin-1 Teukolsky modes of Kerr.

\section{A first-order operator on the physical fields}
\label{lift}

In this section we lift the hidden symmetry to the physical fields by constructing an explicit first-order differential operator $\mathbb K$ on $(H,b)=(\delta g,\delta A)$, with coefficients built only from background data. We prove that $\mathbb K$ is a symmetry of the linearized Einstein--Maxwell equations that maps pure gauge to pure gauge ($L\mathbb K=\mathbb K^\dagger L$, $\mathbb KG=G\mathbb R$), that $\widehat{\mathbb K}=2Q\mathbb K/(3M)$ tends to $(H,-b)$ at $Q=0$, and that a shifted square of $\mathbb K$ has the Carter symbol.

The first-order symmetry $\cK_y$ of Sec.~\ref{sec:sepD} acts on spin data: radiative curvature and connection scalars, in phantom gauge and chiral combinations, defined only for $Q\neq0$. Physically, one wants the symmetry to act on the fields themselves, as a local differential operator on $(\delta g,\delta A)$ that maps solutions to solutions and gauge to gauge, with no frequency, inverse derivative or separation constant. For the Dirac field this role is played by the Carter--McLenaghan operator~\cite{CarterMcLenaghan1979}, built from the hidden-symmetry two-form contracted with a derivative, plus algebraic terms. Gray and Kubiz{\v n}{\'a}k~\cite{GrayKubiznak} constructed symmetry operators from the principal tensor for scalar, vector and tensor fields on Kerr--NUT--AdS.
We now construct a first-order symmetry operator for coupled Einstein--Maxwell perturbations. Section~\ref{sec:compare} shows that on the radiative data the symmetry reduces to $\cK_y$.

On a charged background the two sectors are coupled already in the first-order spin equations~\eqref{eq:GEeom1}--\eqref{eq:GEeom2}, through the Bianchi couplings $\mathfrak F_\pm$ of Appendix~\ref{app:spin}. This suggests looking for a symmetry reproducing $\cK_y$ that mixes $H$ and $b$ at that order. Recall that $H=\delta g$, $b=\delta A$. We use the gauge generator of Sec.~\ref{sec:operator},
\[
 G(v,\chi)=\Big(2\nabla_{(a}v_{b)},\mathsf Fv+\mathrm d\chi \Big),\qquad
 \mathsf Fv=\iota_{v^\sharp}F=-Fv .
\]
In products we use the metric between successive tensors. Thus $Fv$
contracts the second index of $F$. Put $\operatorname{tf}_s A
=A_{(ab)}-g_{ab}\operatorname{tr}A/4$. All frame components below
are in the oriented orthonormal Carter coframe \eqref{eq:coframe} of Sec.~\ref{sec:operator}.

We first take $Q\ne0$. Besides the constant $\eta=3M/(2Q)$, which produced the pole of the separation constant in Sec.~\ref{sec:sep}, define
\begin{align}
 \varphi&=Qr/\Sigma,\qquad \alpha=\frac{2Q}{D}\mathrm d[p(Mr-q)],
 \qquad \beta=-\alpha/2,\qquad u=-2T^\flat,\nonumber\\
 B_1&=\frac12 h+\frac{q}{D\Sigma}\Big[
 -(Mp^2+rv^2)e^{01}+p(\Sigma-Mr+v^2)e^{23}
 +sv(pe^{02}-re^{13})\Big].
 \label{liftB}
\end{align}
Here $s=\sqrt\Delta$ and $v=\sqrt{a^2-p^2}$ in scalar expressions only.
In this section write $B=B_1$ for this two-form (the matrix $B$ in \eqref{coeff} will no longer be needed). Each of these objects has a direct meaning:
\begin{itemize}\setlength{\itemsep}{0pt}\setlength{\parskip}{0pt}\setlength{\topsep}{2pt}
\item $\varphi$ is the Coulomb potential, $\iota_TF=\dd\varphi$, and $u=-2T^\flat$ is (minus twice) the stationary Killing one-form.
\item The exact one-form $\alpha=\frac{2Q}{D}[Mp\,\dd r+(Mr-q)\,\dd p]$ has as its two components precisely the coefficients of the charge-induced frequency couplings of Sec.~\ref{sec:sepD}: $(2Q/D)(Mr-q)$ appears in $R_1$ and $(2Q/D)Mp$ in $u_Q$. The operators built from $\alpha$ and $\beta$ below are thus the field-level origin of those terms. The relative factor in $\beta=-\alpha/2$ will be explained later, in Sec.~\ref{liftC}.
\item $B$ is the hidden-symmetry two-form. On Kerr it is exactly half the principal tensor. At $Q\neq0$ it is corrected by $q/(D\Sigma)$ terms, because the Maxwell stress deforms the purely geometric principal-tensor structure.
\end{itemize}

The symmetry operator $\mathbb K$ combines dualities weighted by a one-form, the hidden-symmetry two-form contracted with a derivative, and algebraic terms. Set
\begin{align}
 \big(w_\zeta(k)b\big)_a&=\epsilon_{abcd}k^b b^c\zeta^d,\qquad
 W_\zeta=w_\zeta(\nabla),\qquad
 (\mathcal W_\zeta H)_{ab}=2\epsilon_{(a|cde}\nabla^c H^d{}_{|b)}\zeta^e,
 \nonumber\\
 U(k)&=\mathsf Fw_\beta(k)-w_\alpha(k)\mathsf F,\qquad
 (U(k)v)_a=U_a{}^{bc}k_b v_c,\nonumber\\
 \gamma&=-T^\flat+(*F)\alpha,\qquad
(C_1H)_a=\tfrac12(U_a{}^{bc}+\delta_a^b\gamma^c)H_{bc},
 \qquad (P_B H)_a=B^{bc}\nabla_b H_{ac},\nonumber\\
 Y_1&=\big(\eta-\varphi-\operatorname{tr}(FB)\big)\id+2(FB+BF),\qquad
 c_1=-\eta+2\varphi,\nonumber\\
 X_1 H&= \tfrac12(Y_1H+HY_1)-4\operatorname{tf}_s[B(HF+FH)] .
 \label{liftcoef}
\end{align}
In particular $Y_1$ is metric symmetric. $(W_\zeta b)_a=\epsilon_{abcd}\nabla^bb^c\zeta^d=({*\dd b})_{ad}\,\zeta^d$ is the dual (``magnetic'') field strength contracted with $\zeta$; it depends only on $\dd b$ and is therefore $U(1)$-gauge invariant. $\mathcal W_\zeta$ is the analogous curl on symmetric tensors, a linearized gravito-magnetic dual. $P_B$ contracts the hidden-symmetry form with a derivative, as in the Carter--McLenaghan operator. Finally, $X_1$, $C_1$ and $c_1$ collect the algebraic couplings to the background fields.

The field operator is then
\begin{align}
 \big(\mathbb K(H,b)\big)_g
  &=\mathcal W_\beta H+X_1H
     +8\operatorname{tf}_s(B\,\mathrm db)+u\otimes b+b\otimes u,
 \nonumber\\
 \big(\mathbb K(H,b)\big)_A
  &=P_B H+C_1H+W_\alpha b+c_1 b .
 \label{liftformula}
\end{align}
The diagonal blocks act within each sector. The off-diagonal blocks ($8\operatorname{tf}_s(B\,\dd b)+u\otimes b+b\otimes u$ and $P_BH+C_1H$) couple the two sectors. Every coefficient is fixed by background data. No inverse derivative,
frequency or separation constant occurs. Thus $\mathbb K$, unlike the reconstruction of Sec.~\ref{sec:reconstruction}, acts on all perturbations, stationary ones included, and does not presuppose separation. Note also that $\eta$ enters the two diagonal blocks with opposite signs, through $Y_1\supset+\eta\,\id$ (hence $X_1\supset+\eta$) and $c_1\supset-\eta$. This structure underlies the regular normalization in the following proposition.

\begin{proposition}[Field and gauge identities]
For the Einstein--Maxwell Hessian $L$ and infinitesimal gauge generator $G$ of Sec.~\ref{sec:operator}, with Maxwell row
$-4\delta(\nabla^a F_{ab})$, the first-order maps obey
\begin{equation}
 L\mathbb K=\mathbb K^\dagger L,\qquad
 \mathbb K G=G\mathbb R ,
 \qquad
 \mathbb R(v,\chi)=
 \binom{W_\beta v+Y_1v+u\chi}
       {B^{bc}\nabla_bv_c+\gamma^cv_c+c_1\chi}.
 \label{liftident}
\end{equation}
In particular $\widehat{\mathbb K}=(2Q/3M)\mathbb K$ is a symmetry
on the gauge quotient and is smooth through $Q=0$. On arbitrary
perturbations,
\begin{equation}
 \left.\widehat{\mathbb K}(H,b)\right|_{Q=0}=(H,-b).
 \label{straight}
\end{equation}
\end{proposition}

The two identities~\eqref{liftident} have direct meanings. If $L\psi=0$, then $L(\mathbb K\psi)=\mathbb K^\dagger L\psi=0$, so $\mathbb K$ maps solutions to solutions and is therefore a symmetry operator in the sense of Andersson, B\"ackdahl and Blue~\cite{AnderssonBackdahlBlue}. The identity $L\mathbb K=\mathbb K^\dagger L$ also shows that $\mathbb K$ is symmetric with respect to the bilinear form $\langle\psi_1,L\psi_2\rangle$ of the second variation. 

The identity $\mathbb KG=G\mathbb R$ says that pure gauge is mapped to pure gauge, so $\mathbb K$ acts on physical (gauge-equivalence) classes. The map $\mathbb R$ mixes the two gauge symmetries. A pure $U(1)$ transformation $\dd\chi$ is sent to a diffeomorphism along $u\chi\propto T\chi$ together with the $U(1)$ parameter $c_1\chi$, because dragging along $T$ shifts the background potential by $\iota_TF=\dd\varphi$, and indeed $\dd c_1=2\dd\varphi=-\mathsf Fu$.

Because the pole $\eta$ appears with opposite signs in the two diagonal blocks, $\mathbb K=\eta\,\operatorname{diag}(\id,-\id)+O(1)$ near $Q=0$. Dividing by $\eta$ gives the regular operator $\widehat{\mathbb K}$, whose limit \eqref{straight} simply counts which sector a perturbation belongs to: $+1$ on gravitational and $-1$ on electromagnetic perturbations. This is the field-level counterpart of the branch sign $\epsilon$ of Sec.~\ref{sec:sepE}.

We prove the gauge and field identities \eqref{liftident} in turn, using the explicit form \eqref{liftformula} of $\mathbb K$.

\subsection{Gauge calculation}\label{liftA}

To prove the gauge identity $\mathbb KG=G\mathbb R$ in \eqref{liftident}, we check that $\mathbb K$ maps a pure-gauge perturbation to the one generated by $\mathbb R(v,\chi)$.

All three operators are first order. We can therefore compare the coefficients of the second derivatives, the first derivatives and the undifferentiated gauge parameters separately.

\begin{equation*}
 \mathbb KG(v,\chi)-G\mathbb R(v,\chi)=\sum_{n=0}^{2}\mathcal C_n\cdot\nabla^{(n)}(v,\chi)=0
 \quad\Longleftrightarrow\quad \mathcal C_2=\mathcal C_1=\mathcal C_0=0,
\end{equation*}
Here $\nabla^{(n)}$ denotes the symmetrized $n$th covariant derivative. Commutators of derivatives contribute curvature to $\mathcal C_0$. The symmetrized jets at a point may be specified independently.
The calculation reduces to algebraic identities once we express the derivatives of $B$ and $\alpha$ in terms of background tensors.

The required identities are
\begin{subequations}
\begin{align}
 \nabla_a B^{bc}&=-U_a{}^{[bc]}-\delta_a^{[b}\gamma^{c]},\label{Brow}\\
 \nabla\alpha&=-\frac{Qp}{\Sigma}g+
 2\big((*F)B+B(*F)-\tfrac12\operatorname{tr}((*F)B)g\big).
 \label{arow}
\end{align}
\end{subequations}
These identities express $\nabla B$ and $\nabla\alpha$ in terms of the background data $\{g,F,{*F},B,\alpha,T\}$. Equation~\eqref{Brow} is the charged deformation of the hidden-symmetry equation. At $Q=0$ one has $U\to0$, $\gamma\to-T^\flat$ and $B=\tfrac12h$, and \eqref{Brow} reduces to the closed CKY equation $\nabla_ah_{bc}=g_{ab}T_c-g_{ac}T_b$ of the principal tensor. At $Q\neq0$, the Maxwell field sources corrections through $U\propto F$ and $\gamma\supset({*F})\alpha$. Likewise, \eqref{arow} states that the Hessian of the potential of $\alpha$ is a pure-trace term plus a product of the dual Maxwell field with the hidden-symmetry form.

To verify these equations, we exploit the two commuting Killing directions. In Carter coordinates we use
\begin{equation}
 \frac{D\Sigma}{q}\left(B-\frac{h}{2}\right)
  =-(Mp^2+rv^2)\vartheta_r\wedge\mathrm dr
   +p(\Sigma-Mr+v^2)\mathrm dp\wedge\vartheta_p +p\Delta\vartheta_r\wedge\mathrm dp
               -rv^2\mathrm dr\wedge\vartheta_p .
 \label{Bcoord}
\end{equation}
Split the metric into its orbit block $g_{AB}$ and base block $g_{ij}$,
with $A,B=\tau_{\rm C},\sigma_{\rm C}$ and $i,j=r,p$. The only Christoffel symbols
besides those of the diagonal base metric are
\[
 \Gamma^A{}_{Bi}=\tfrac12g^{AC}\partial_i g_{CB},\qquad
 \Gamma^i{}_{AB}=-\tfrac12g^{ij}\partial_j g_{AB}.
\]
In particular, for any mixed two-form $Z$ the independent derivative
blocks are
\begin{equation}
 \nabla_i Z_{Aj}=\partial_i Z_{Aj}-\Gamma^C{}_{iA}Z_{Cj}  -\Gamma^k{}_{ij}Z_{Ak}, \qquad
 \nabla_A Z_{ij}=-2\Gamma^C{}_{A[i}Z_{|C|j]}, \qquad
 \nabla_A Z_{BC}=2\Gamma^i{}_{A[B}Z_{C]i}.
 \label{blocks}
\end{equation}
Inserting \eqref{Bcoord} gives \eqref{Brow} with
$F_{01}=-Q(r^2-p^2)/\Sigma^2$, $F_{23}=2Qrp/\Sigma^2$ in the
orthonormal frame.
To verify~\eqref{arow}, we first note that its two Hessian blocks are
$\partial_i\alpha_j-\Gamma^k{}_{ij}\alpha_k$ and
$-\Gamma^i{}_{AB}\alpha_i$. In particular, the trace is
\[
\frac{\partial_r(\Delta\alpha_r)+\partial_p(v^2\alpha_p)}{\Sigma}
 =-\frac{4Qp}{\Sigma} .
\]
The trace identity fixes the term $-qp$ in the primitive $p(Mr-q)$.

Consider first the $U(1)$ gauge parameter. For $G(0,\chi)=(0,\dd\chi)$ most terms of $\mathbb K$ vanish identically, because $\dd\dd\chi=0$ and $W_\alpha\dd\chi=0$ (a curl of a gradient). What remains matches $G(u\chi,c_1\chi)$ provided $T$ is Killing and $\dd c_1+\mathsf Fu=0$. Here $u=-2T^\flat$ is indeed Killing and
$\mathrm dc_1=-\mathsf Fu$ since the Coulomb potential satisfies $\iota_TF=\dd\varphi$, with $c_1=-\eta+2\varphi$.
This accounts for the algebraic term $u\otimes b+b\otimes u$. A pure electromagnetic gauge transformation is thus mapped to a diffeomorphism along $T$ with parameter $-2\chi$, because dragging along $T$ shifts the background potential by the gradient $\iota_TF=\dd\varphi$.

For a diffeomorphism write $j_{ab}=\nabla_a v_b$. We match the coefficients of the highest derivatives first. The second derivatives in the potential row agree because $B$ is skew: the antisymmetrized second derivatives reduce to curvature, i.e.\ to lower order. Comparing the first derivatives gives precisely
\[
 2(C_1)_a{}^{bc}-\nabla_aB^{bc}-\delta_a^b\gamma^c=U_a{}^{bc}.
\]
Its symmetric part defines $C_1$ and its skew part is \eqref{Brow}. The deformed hidden-symmetry equation \eqref{Brow} is therefore not an extra assumption: it is precisely the condition for gauge covariance at this order.
In the metric row the second derivatives cancel by $w_\beta(k)k=0$, i.e.\ the curl of a gradient vanishes at the level of symbols.
For the first derivatives set
\[
 D(j)_{ab}=(\nabla_a w_\beta)_b{}^{cd}j_{cd},\qquad
 Z(j)_{ab}=j_{ac}\mathsf F_b{}^c-j_{bc}\mathsf F_a{}^c,\qquad
 \operatorname{sym}_2 A=A+A^t .
\]
Here $(w_\beta)_b{}^{cd}k_cv_d=\big(w_\beta(k)v\big)_b$. The term $D(j)$ arises when the derivative in $\mathcal W_\beta$ acts on its coefficient $\beta$, and $Z(j)$ when the gauge variation of the potential, $\mathsf Fv$, enters the mixing term $8\operatorname{tf}_s(B\,\dd b)$.
The required equality is
\begin{equation}
 X_1(j+j^t)=\operatorname{sym}_2\Big(jY_1^t+D(j)\Big)
 -8\operatorname{tf}_s\Big(B Z(j)\Big).
 \label{jrow}
\end{equation}
It is natural to check it separately for the symmetric part of $j$ (the strain, which vanishes for Killing $v$) and for its skew part (local rotations).
For symmetric $j$, $D(j)=0$ and $Z(j)=jF+Fj$.
For skew $j$, substituting \eqref{arow} in $D(j)$ eliminates its
pure trace Hessian contribution after symmetrization. Contracting the
two volume forms in the remaining term gives
\[
 \operatorname{sym}_2 D(j)=
  8\operatorname{tf}_s\Big(B(jF-Fj)\Big)
       -2\operatorname{sym}_2\Big(j(FB+BF)\Big).
\]
This cancels the other terms of \eqref{jrow}.

The terms proportional to $v$ itself include the curvature terms from commutators of covariant derivatives. To collect them, use
$[\nabla_i,\nabla_j]v_a=R_{ij a}{}^d v_d$ and write
$R_{ij}v$ for this covector. Set $w^i=w_\beta(\mathrm dx^i)$,
$D_i=(\nabla_i\mathsf F)v$ and $D_{ij}=(D_i)_j$ in the following
two equations only. The remaining contractions are
\begin{subequations}
\begin{align}
 B^{bc}(R_{ba c}{}^d+\tfrac12R_{bc a}{}^d)v_d
 -(\nabla_a\gamma^d)v_d-2(w^i D_i)_a
 &=\big[\mathsf F(Y_1-c_1\id)v\big]_a ,
 \label{zeroA}\\
 \operatorname{sym}_2\!\left[
  \sum_i w^i\,\operatorname{sym}_2 K_i
   -V-(\nabla Y_1)v\right]
 &=-8\operatorname{tf}_s[B(D-D^t)]
 -u\otimes\mathsf Fv-\mathsf Fv\otimes u,
 \label{zeroG}
\end{align}
\end{subequations}
where $(K_i)_{ab}=(R_{ia}v)_b/2$, $V_{ab}=(w^i R_{ai}v)_b/2$ and
$\big((\nabla Y_1)v\big)_{ab}=\big((\nabla_aY_1)v\big)_b$.
These follow by taking $\nabla v=0$ and
$\nabla_i\nabla_jv=R_{ij}v/2$ at the point, which isolates the zeroth-order terms.
For the contractions use \eqref{blocks} for $F,B$ and
$2\nabla T^\flat=U_T$ from \eqref{mass}. In \eqref{zeroA} the
result after collecting curvature and derivative terms is
\[
 \Big(3M/Q-3\varphi-\operatorname{tr}(FB)\Big)\mathsf Fv +2\mathsf F(FB+BF)v .
\]
With $Y_1=\big(\eta-\varphi-\operatorname{tr}(FB)\big)\id+2(FB+BF)$ and $c_1=-\eta+2\varphi$, the right side of \eqref{zeroA} equals this expression if and only if $2\eta=3M/Q$. Thus gauge covariance fixes the pole within this ansatz. The opposite signs of $\eta$ in $Y_1$ and $c_1$ give the two signs in the limit of the normalized field symmetry.
In \eqref{zeroG} the orbit components of $v$ contribute only to the
mixed block, and the base components only to the two diagonal blocks.
The terms with $\nabla\varphi$ come from the scalar part of $Y_1$.
The resulting coefficients of $D-D^t$ and $\mathsf Fv$ are the two
terms displayed on the right. This finishes the gauge calculation.

The coefficients vanish at all three orders, so $\mathbb KG=G\mathbb R$ with the explicit $\mathbb R$ of \eqref{liftident}: $\mathbb K$ maps pure gauge to pure gauge and therefore acts on physical perturbations. The calculation also explains the structure of $\mathbb K$. $C_1$ is fixed by first-order gauge covariance, \eqref{Brow} is the corresponding integrability condition, and $\eta$ is fixed at zeroth order by the background curvature.

\subsection{Field calculation}\label{sec:liftB}

In this subsection, we prove the field identity $L\mathbb K=\mathbb K^\dagger L$ in \eqref{liftident} by showing that the residual $\mathcal N=L\mathbb K-\mathbb K^\dagger L$ vanishes. After the cubic symbols cancel, we check the degree-two Maxwell block directly, the mixed block on a rank-one input and the metric block by a polynomial symmetry argument. Gauge invariance and formal skew-adjointness then eliminate the lower-order terms. The same argument gives the $Q\to0$ limit \eqref{straight}.

Since $L$ is second order and $\mathbb K$ first order, $\mathcal N$ has order at most three. Heuristically, these three levels are those of a geometric-optics (WKB) expansion in powers of the momentum $k$ (with $\nabla\mapsto k$). The principal symbol (degree three) tests compatibility of $\mathbb K$ with the characteristics of the field equations. The subprincipal symbol (degree two) tests compatibility with the transport of polarizations along rays, where the background derivatives $\nabla B$, $\nabla\alpha$ first enter. This parallels the classical fact that a Killing--Yano tensor contracted with the momentum is parallel transported along null geodesics, which yields Carter's constant.

Put $\mathcal N=L\mathbb K-\mathbb K^\dagger L$. From $L=L^\dagger$, $LG=0$ (and hence the Noether identity $G^\dagger L=0$) and the gauge identity of Sec.~\ref{liftA}, $\mathcal N$ is formally skew-adjoint, $\mathcal N^\dagger=-\mathcal N$, and annihilates pure gauge on both sides, $\mathcal NG=0=G^\dagger\mathcal N$. Its symbols are therefore transverse. Since $LG=0$,
$\mathcal N$ is unchanged by adding a pure gauge to $\mathbb K$; indeed, $ \mathbb K\to\mathbb K+G\mathcal A\Rightarrow
 \mathcal N\to\mathcal N+LG\mathcal A-\mathcal A^\dagger G^\dagger L=\mathcal N$. We use this freedom to simplify the symbol algebra.
Add $G(4Bb,0)$ for the following calculation only. With
$JH=H-\tfrac12g\operatorname{tr}H$, the principal
symbol of the upper-right block of $\mathbb K$, mapping $b$ to a metric perturbation in \eqref{liftformula}, becomes $-8J P_B(k)^t$, essentially the transpose of the lower mixed symbol $P_B(k)$, which makes the symmetric structure of $\mathbb K$ manifest. Its algebraic coefficient is
\[
 U_0(b)_{ac}=u_ab_c+u_cb_a+8\nabla_{(a}B_{c)}{}^d b_d .
\]
The potential diagonal gains $Z=4\mathsf F B$. Here and below a
symbol transpose uses metric contractions.

We begin with the cubic terms.
The principal symbol of the residual is $\sigma_3(\mathcal N)(k)=\sigma_2(L)(k)\,\sigma_1(\mathbb K)(k)-\sigma_1(\mathbb K^\dagger)(k)\,\sigma_2(L)(k)$, with $\sigma_1(\mathbb K^\dagger)(k)=-\sigma_1(\mathbb K)(k)^{t}$ for a first-order operator. We therefore need the symbols of the field equations.
We use the Maxwell symbol $M_2(k)$, the Ricci symbol $R_2(k)$, and the metric derivative $\ell(k)$ in the Maxwell equation (prior to the Hessian factors), i.e.\ the coupling of the two sectors through the background field $F$:
\begin{align*}
 M_2(k)b&=k^2 b-k(k\cdot b),\\
 R_2(k)H&=\tfrac12[k\otimes Hk+Hk\otimes k-k^2 H-k\otimes k\operatorname{tr}H],\\
 \ell(k)H&=-\tfrac12(\operatorname{tr}H) Fk+F Hk+H Fk .
\end{align*}
The diagonal cubic terms cancel since $w_\zeta(k)$ is skew and annihilates $k$.
In the mixed row use $M_2(k)P_B(k)=-2P_B(k)R_2(k)$. This intertwining identity states that the hidden-symmetry symbol $P_B$, which maps metric to potential, carries the gravitational wave symbol into the electromagnetic one.

We next consider transport along rays at degree two. At this order the derivatives of $L$ act on the coefficients of $\mathbb K$. The background derivatives $\nabla B$ and $\nabla\alpha$ then appear, and they are known algebraically from \eqref{Brow}--\eqref{arow}. Three blocks must be checked.
The Maxwell row on a potential reduces to
\begin{align}
 2 w_{\nabla_{k^\sharp}\alpha}(k)
 &=4(Fw)\wedge k+8 w\wedge Fk-M_2(k)Z+Z^tM_2(k),\qquad w=-Bk .
 \label{maxdeg}
\end{align}
On the left, the subscript of $w_\zeta(k)$ is not an index but the one-form $\zeta=\nabla_{k^\sharp}\alpha$, the derivative of $\alpha$ along $k$. This term arises when one of the two derivatives of the Maxwell operator acts on the coefficient $\alpha$ of $W_\alpha$, and the factor $2$ counts the two ways this can happen.
The wedge on the right acts as an endomorphism. Inserting \eqref{arow},
the metric term drops out. The remaining two volume forms contract
by $\epsilon_{abcd}\epsilon^{efgh}=-4!\delta^e_{[a}\delta^f_b
\delta^g_c\delta^h_{d]}$, yielding \eqref{maxdeg}.

For the mixed block, define
\begin{equation*}
 D_1 H=-2H(\operatorname{div}B)-\tfrac14 U_0^t JH,\qquad
 (\operatorname{div}B)_a=\nabla^iB_{ia}, \qquad
 N_{ia}=H_{ac}k_b\nabla_i B^{bc}.
\end{equation*}
The first term of $D_1$ comes from integrating $P_B$ by parts, as is needed to form the adjoint $\mathbb K^\dagger$.
The degree-two equation is
\begin{align}
 2k^i N_{ia}-k^iN_{ai}-k_a N^i{}_i
 +(M_2 C_1 H-D_1R_2H)_a
 =\big[w_\alpha(k)\ell(k)H-\ell(k)\mathcal W_\beta(k)H\big]_a .
 \label{mixdeg}
\end{align}
A single rank-one input suffices to check this contraction.
By $\mathcal N G=0$ and $\mathcal N^\dagger=-\mathcal N$ its
degree-two symbol is transverse on both sides. Take a complex
orthonormal basis with non-null $k=e^0$ after rescaling, and
$H=e^1\otimes e^1$. This spans the test by rotations in the
orthogonal complement and polarization. Put $W=w_\beta(k)$,
$f=Fk$, $b_{ijl}=\nabla_i B_{jl}$. In this basis the transverse
left side of \eqref{mixdeg} is
\[
 \delta_{i1}\big(2 b_{001}-(\operatorname{div}B)_1\big)
 +\tfrac12(U_i{}^{11}+\delta_{i1}\gamma_1)
 +(1-\delta_{i1})u_i/4+b_{22i}+b_{33i}.
\]
Using \eqref{Brow} and $u=2\big(\gamma-(*F)\alpha\big)$ the three entries are
\[
 2(W f)_1,\qquad -2W_{21}f_1+W_{23}f_3,\qquad
 -2W_{31}f_1+W_{32}f_2 .
\]
These are exactly the components of
$(-3WH+HW+W)f$. The volume form in the complex orthonormal basis
has component $\pm i$. Polynomial continuation includes null $k$.

For the metric block, symmetry alone suffices. The degree-two symbol is skew on its two metric arguments and transverse. Contract it with $x\otimes x$ and $y\otimes y$. The resulting polynomial has degree two in each of $k,x,y$ and is unchanged by $x\mapsto x+tk$ and $y\mapsto y+tk$.
For example $E=k\cdot\partial_x$ annihilates it. Since
$[E,x\cdot\partial_k]$ vanishes on equal degrees and
$x\cdot\partial_k$ is adjoint to $E$ in the factorial monomial norm, $x\cdot\partial_k$ annihilates it too. The two shears give interchange of $k,x$ up to sign, immaterial at even degree. Interchange of $k,y$ follows as well, giving symmetry in $x,y$. Skewness then forces zero.

The residual now has order at most one. Formal skew-adjointness and the gauge identities force it to vanish. Its Maxwell diagonal annihilates gradients, so the derivative coefficient is antisymmetric in the derivative and input slots and symmetric in the two field slots by formal skew-adjointness. It vanishes, as does the algebraic part. The potential row on the metric now annihilates all symmetrized gradients. Symmetry in the metric slots and antisymmetry in the
derivative and first metric slot force its first coefficient to
vanish, and the zeroth follows. The adjoint removes the reverse block
and the same argument removes the metric diagonal.

We have thus proved $\mathcal N=0$, i.e.\ $L\mathbb K=\mathbb K^\dagger L$, using the symbol calculation, gauge invariance, formal skew-adjointness and invariance under pure-gauge additions. Together with Sec.~\ref{liftA} this proves
\eqref{liftident}. Only $\eta$ has a charge pole, with opposite
signs in the two diagonal blocks, giving \eqref{straight} directly.

\subsection{The square on the physical characteristic space}\label{liftC}

In this subsection we compute the principal symbol of $\mathbb K$ on physical (null, screen) polarizations and show that, once $\eta^2$ and fixed Killing-derivative terms $\mathcal P_Q$ are subtracted, $\mathbb K^2$ has the symbol of the Carter tensor. This defines the second-order symmetry $S=S_{\rm sq}$, regular at $Q=0$ even off shell, whose eigenvalue plays the role of the Carter separation constant.

For a geodesic, $K^{ab}k_ak_b=-|\mathfrak f k|^2$, where $\mathfrak f={*h}$. We now seek the corresponding quadratic symbol on the physical polarizations of the coupled system.

Recall that the characteristic covectors of the gauge-reduced equations are null. At high frequency a solution is locally a plane wave with null $k$, and only transverse (screen) polarizations are physical: the helicities $\pm2$ of a trace-free symmetric tensor on the two-dimensional screen and the helicities $\pm1$ of a screen covector. It is therefore enough to compute the principal symbol of $\mathbb K$ on this four-dimensional space.
Use the convention $\nabla\mapsto k$ with no factor of $i$, which keeps the symbols real. For a
null covector, let $w$ denote the screen projection of $-Bk$. Since $B$ is a two-form, $Bk\perp k$, so $Bk$ differs from $-w$ only by a multiple of the null $k$, and $|Bk|^2=|w|^2$.

Since $\mathbb K$ acts on pairs $(H,b)$, it is a $2\times2$ block operator, and so is its principal symbol $\sigma_1(\mathbb K)(k)$, obtained from \eqref{liftformula} by $\nabla\to k$ and keeping only the first-derivative terms. The algebraic terms $X_1$, $C_1$, $c_1$ and $u\otimes b+b\otimes u$ do not contribute. Restricted to the screen (trace-free symmetric screen tensors $H$, helicities $\pm2$, and screen covectors $b$, helicities $\pm1$), it reads 
\begin{equation}
\sigma_1(\mathbb K)(k)\Big|_{\rm screen}=
\begin{pmatrix}
\mathcal W_\beta(k)\big|_{\rm screen} & -4T_w\\[2pt]
R_w & w_\alpha(k)\big|_{\rm screen}
\end{pmatrix},
\label{eq:blocks-sigma1}
\end{equation}
where $\mathcal W_\beta(k)$ acts by $w_\beta(k)$ on each tensor index and the two contributions are added. The off-diagonal blocks are the screen symbols of $8\operatorname{tf}_s(B\,\dd b)$ and $P_B$, respectively.

Consider the off-diagonal blocks of $\sigma_1(\mathbb K)(k)$. On trace-free two-tensors and covectors of the two-dimensional screen
put $T_wb=w\otimes b+b\otimes w-(w\cdot b)\id$ and $R_wH=Hw$.
The off-diagonal symbols in \eqref{liftformula} are $-4T_w$ and $R_w$.
Indeed the term containing $k$ in a free slot drops out of the screen,
and the trace subtraction supplies $4(w\cdot b)\id$.
The two compositions $T_wR_w,R_wT_w$ both equal $|w|^2\id$: $R_wT_wb=|w|^2b, T_wR_wH=|w|^2H$. Geometrically, $R_w$ lowers the absolute helicity by one unit ($\pm2\to\pm1$) and $T_w$ raises it back, so the gravito-electromagnetic mixing is a helicity-changing map of strength $|w|$.

The diagonal blocks of $\sigma_1(\mathbb K)(k)$ justify the choice $\beta=-\alpha/2$ in \eqref{liftB}. For null $k$ one has ${*}(k\wedge b)=k\wedge(\mathsf Jb)$, with $\mathsf J$ the rotation by $\pi/2$ in the screen. Hence the screen action of $w_\alpha(k)$ is rotation with coefficient
$\alpha\cdot k$ up to the orientation sign, with eigenvalues $\pm i(\alpha\cdot k)$ on helicity $\pm1$. On trace-free metric
amplitudes the rotation acts twice, so $\beta=-\alpha/2$ makes the two
diagonal entries opposite in each helicity. Since the off-diagonal blocks connect equal helicity signs, the diagonal part of the matrix $\sigma_1(\mathbb K)(k)$ then anticommutes with its off-diagonal part, as the mass and kinetic terms of a Dirac operator do. The square has no cross terms and is independent of helicity. This is the reason for the relative factor in $\beta=-\alpha/2$ in \eqref{liftB}. Therefore
\begin{equation}
 \sigma_1(\mathbb K)(k)^2
 =-\big(4|w|^2+(\alpha\cdot k)^2\big)\id .
 \label{screensq}
\end{equation}

We now identify the scalar in \eqref{screensq}. Products of Lie derivatives along background Killing fields intertwine the field and gauge equations. Subtracting such products fixes the representative of the Carter symmetry. On the null cone a multiple of the metric drops out of the quadratic symbol.
Let $\Phi=\partial_\phi$ and set
\[
 \mathcal P_Q=-4M^2qa^2D^{-2}\Lie_T^2-4qa D^{-1}\Lie_T\Lie_\Phi,\qquad
 P^{ab}=-4M^2qa^2D^{-2}T^aT^b-4qa D^{-1}T^{(a}\Phi^{b)} .
\]
Both are proportional to $q=Q^2$ and vanish in Kerr; $P^{ab}$ is the symbol of $\mathcal P_Q$.
The tensor identity required to evaluate \eqref{screensq} is
\begin{equation}
 \operatorname{tf}\big[-4 B^2+\alpha\otimes\alpha+K+P^\flat\big]=0.
 \label{tfBsq}
\end{equation}
Here both indices of $P$ are lowered and $B^2=Bg^{-1}B$. Contracted with $k\otimes k$, and using $B^2(k,k)=-|Bk|^2=-|w|^2$, it gives $\sigma_1(\mathbb K)(k)^2=(K^{ab}+P^{ab})k_ak_b$.
The identity is purely algebraic, and we check it in the orthonormal Carter frame, where $B$ has only four components.
For a short verification let $(x,y,z,t)=(B_{01},B_{02},B_{13},B_{23})$.
The two nontrivial off-diagonal entries of $B^2$ are
$xz+yt$ and $xy-zt$, in slots $03$ and $12$.
Its diagonal is $(-x^2-y^2,x^2-z^2,y^2-t^2,-z^2-t^2)$.
Insert \eqref{liftB} and use
$T^{\hat a}=(s,0,0,v)/\sqrt\Sigma$,
$a\Phi^{\hat a}=(-sv^2,0,0,-v(r^2+a^2))/\sqrt\Sigma$.
The two off-diagonal entries of the bracket in \eqref{tfBsq} vanish
and the four mixed diagonal components coincide, which is exactly the statement that the bracket is pure trace.

It follows that the regular operator
\begin{equation}
 S_{\rm sq}=\mathbb K^2-\eta^2\id-\mathcal P_Q+2\id
 \label{Ssquare}
\end{equation}
has the Carter symbol on physical null polarizations; the terms $\eta^2\id$ and $2\id$ are of order zero and do not affect the symbol. It is again a symmetry: both identities in \eqref{liftident} pass to the square with the corresponding operations on gauge parameters, $L\mathbb K^2=(\mathbb K^2)^\dagger L$ and $\mathbb K^2G=G\mathbb R^2$, while constants and Killing operators commute with $L$ and $G$. Regularity of $S_{\rm sq}$ holds even off shell, because it uses only the block structure of $\mathbb K$:
write $\mathbb K=\eta\Pi+K_0+O(Q)$ with
$\Pi=\operatorname{diag}(\id,-\id)$. The finite $K_0$ is off diagonal,
so $\{\Pi,K_0\}=0$ and the simple pole cancels, while the double pole is the constant $\eta^2\id$ that is subtracted: $\mathbb K^2=\eta^2\id+\eta\{\Pi,K_0\}+K_0^2+\eta\,O(Q)+O(1)
=\eta^2\id+O(1)$. This is the field-level analogue of the regular separation constant $\mu=\lambda^2-\eta_Q^2$ of Sec.~\ref{sec:sepE}.
We use $S=S_{\rm sq}$ below. The shift by $2$ fixes the origin of the Carter eigenvalue.

Thus the shifted square \eqref{Ssquare} has the Carter symbol on physical null polarizations and extends regularly through $Q=0$ off shell.

\section{Action on the radiative data}
\label{sec:compare}

In this section, we relate the field-level symmetries $\mathbb K$ and $S$ to the chiral symmetry $\cK_y$ of Sec.~\ref{sec:sep} through the reconstruction map. This shows that the extraction intertwines them, \eqref{firstdesc}, and gives the relation \eqref{eq:mu} between the $S$ eigenvalue $\kappa_S$ and the separation constants $\mu,\lambda^2$. The intertwining is then extended to an identity that needs no reconstruction and holds through $Q=0$.

The chiral symmetry $\cK_y=UG_{\rm ch}\cA U^{-1}$ of Sec.~\ref{sec:sep} acts on curvature (spin) data, and its eigenvalue $\lambda$ is the first-order separation constant. The field operator $\mathbb K$ of Sec.~\ref{lift} acts on the metric and potential $(H,b)$. Its normalized form $\widehat{\mathbb K}$ is regular through $Q=0$. To see how the two descriptions of the symmetry agree, we use reconstruction.
The following calculation uses Theorem~\ref{thm:charged} in Sec.~\ref{sec:reconstructionB}.
It is logically separate from the field and gauge identities of Sec.~\ref{lift}.
Let $\mathscr F_Q$ map physical classes to the two complete chiral
systems $y$, as defined in~\eqref{eq:chiralfields}, and let $\mathscr R_Q$ denote its inverse. Since the two maps are mutually inverse, the intertwining $\mathscr F_Q\mathbb K=\cK_y\mathscr F_Q$ is equivalent to
\begin{equation}
\mathscr F_Q\mathbb K\mathscr R_Q y=\cK_y y
\label{eq:FieldTarget}
\end{equation}
for all chiral data $y$. We therefore reconstruct the fields from arbitrary chiral data, act with $\mathbb K$, extract the curvature again, and compare with the target $\cK_y y$.

The components of a chiral system are tied together by the Bianchi equations (Appendix~\ref{app:spin}), so not all of them need to be compared. It suffices to
compare two curvature rows per spin sign on arbitrary chiral input, namely one gravitational and one electromagnetic.
The other rows follow by the first two Bianchi equations on each
patch where both couplings are nonzero, then by continuity.

It is useful to distinguish the two signs in $y^{(\sigma)}_\pm$ of \eqref{eq:chiralfields}. The superscript $(\sigma)$ is the spin sign: the positive sign labels the chiral system $y^{(+)}_\pm$ built from the positive spin-weight data $\psi_2,\psi_1,k_{\rm NP},s_{\rm NP}$, and the negative sign the system $y^{(-)}_\pm$ built from $\psi_{-2},\psi_{-1},n_1,\ell_1$. The subscript $\pm$ is the chirality within one system. In this section the subscript $+$ on $t_+$, $C_+$, $Z_+$, $E_+$, $I_+$ and the superscript on $B^+_{0,1}$ refer to the spin sign $\sigma=+$; for instance $C_+t_+$ produces both chiralities $y^{(+)}_+$ (rows 1--2) and $y^{(+)}_-$ (rows 3--4), up to the common prefactor, and $Z_+$ then applies the inverse integrating factors $X^{-1}$ and $Y^{-1}$ to the two chiralities. The powers of $v=\sqrt{a^2-p^2}=a\sin\theta$ supply the usual polar weights for regular spin data.
We treat first the positive spin sign $\sigma=+$, i.e.\ the chiral system $y^{(+)}_\pm$ of \eqref{eq:chiralfields}, whose data are collected in $t_+$. Since the test is made on arbitrary input of both systems, we also collect the negative spin-weight data in $t_-$:
\[
 t_+=(v^2\psi_2,v\psi_1,v k_{\rm NP},v^2s_{\rm NP})^t,\qquad
 t_-=(v^2\psi_{-2},v\psi_{-1},v n_1,v^2\ell_1)^t.
\]
Write $t=(t_+,t_-)^t$. The following matrices fix the normalizations,
\begin{align}
 C_+&=\begin{pmatrix}
 v^{-2}&i/(sv)&0&0\\
 0&0&-2Q/v&-2iQ/(sv^2)\\
 v^{-2}&-i/(sv)&0&0\\
 0&0&-2Q/v&2iQ/(sv^2)
 \end{pmatrix},\qquad
 Z_+=\operatorname{diag}(X^{-1},Y^{-1}) C_+,\nonumber\\
 E_+&=\begin{pmatrix}v^{-2}&0&0&0\\0&Q/(3M)&0&0\end{pmatrix},\qquad
 I_+(H,b)=(\mathcal G_+,\sqrt2 v\mathcal E_+)^t .
\end{align}
Here $C_+$ gives the chiral combinations of \eqref{eq:chiralfields}, while $Z_+$ incorporates the change of frame from Sec.~\ref{sec:sepB}. The matrix $E_+$ selects the two rows that $I_+$ extracts from the fields.
In particular $I_+\mathscr R_Q y=E_+ t_+$: reconstruction followed by extraction returns the data.

Next we write the target $\cK_y y$, i.e. the right-hand side of \eqref{eq:FieldTarget}, in the same variables.
Let $A_1=-v\operatorname{diag}(J,J)$,
$A_0=\left(\begin{smallmatrix}0&J\Theta\\J\Theta&0\end{smallmatrix}\right)$
so $G_{\rm ch}\cA=A_1\partial_p+A_0$ is first order in the angle.
Putting $h_+=\Delta^{5/4}\sqrt{\sin\theta}$, we have $z=h_+Z_+t_+$ in the positive-spin system. The two projected rows are therefore
\[
 E_+Z_+^{-1}h_+^{-1}(G_{\rm ch}\cA)(h_+Z_+t_+)
 =B_1^+\partial_p t_++B_0^+t_+ .
\]
The two angular coefficients to be
compared with the field action are
\begin{align}
 B_1^+&=E_+ Z_+^{-1}A_1 Z_+,\nonumber\\
 B_0^+&=E_+ Z_+^{-1}
 \left[A_0Z_++A_1\left(\partial_p Z_+-\frac{p}{2v^2}Z_+\right)\right].
 \label{twoB}
\end{align}
$B_1^+$ comes from $A_1$ alone, while $B_0^+$ also contains $A_1$ acting on the angular dependence of $Z_+$.
The term $-p/(2v^2)=\partial_p\log\sqrt v$ differentiates $\sqrt{\sin\theta}$, the half-density factor of the chiral variables.
For example, the first diagonal entries of $X(-J)X^{-1}$ and
$Y(-J)Y^{-1}$ are $2Q[\pm Mps+i(Mr-q)v]/(D\Sigma)$.
Taking their sum and difference with the factors in $C_+$ gives
\[
 (B_1^+)_{1,1:2}=\frac{2iQ}{D\Sigma}\big(Mr-q,\,Mp\big),\qquad
 (B_1^+)_{2,1:2}=\frac{2iq}{3MD\Sigma}
 \big(-Mp\Delta,\,(Mr-q)v^2\big).
\]
Here the two entries in each row multiply the derivatives of the two
rescaled curvature scalars. The first row consists of the two components of $\alpha=\frac{2Q}{D}[Mp\,\dd r+(Mr-q)\,\dd p]$, in swapped order and multiplied by $i/\Sigma$: the charge-induced couplings of $\cK_y$ are matched by the one-form $\alpha$ that enters $\mathbb K$.

The left side of~\eqref{eq:FieldTarget}, $I_+\mathbb K\mathscr R_Qy$, contains many derivatives: those of the reconstruction, one from $\mathbb K$ and those of the curvature extraction. To compare it with the target $\cK_y y$ we express everything through data that can be chosen freely. The spin equations are evolution equations in $r$, so every radial derivative can be traded for angular ones; the free data at a point are then $t$ and its angular derivatives $\partial_p^jt$, which are independent.
To reduce the field side $I_+\mathbb K\mathscr R_Qy$, write the complete spin equations as
$t_r=P t_p+Vt$ by solving for the radial derivatives. In this
paragraph $P,V$ denote the resulting eight-by-eight matrices. In
particular, $P=\operatorname{diag}(P_+,P_-)$ with
\[
 P_+=\begin{pmatrix}
 0&v^2/\Delta&0&0\\-1&0&0&0\\0&0&0&1/\Delta\\0&0&-v^2&0
 \end{pmatrix},\qquad
 P_-=\begin{pmatrix}
 0&-v^2&0&0\\1/\Delta&0&0&0\\0&0&0&-1\\0&0&v^2/\Delta&0
 \end{pmatrix}.
\]
Both blocks square to $-v^2/\Delta$ times the identity, which reflects the Cauchy--Riemann-like (elliptic) character of the base operators $P_\pm$ in the coordinates $\dd x=\dd r/s$, $\dd y=\dd p/v$. To obtain $V$,
apply the same equations to constant $t$ in the angular direction,
retaining the derivatives of the rescaling factors.
We then need to know how a row changes when a further derivative is applied to it.
If
$C=\sum C_j\partial_p^j$ is a row on these eight components, the rules
for appending a derivative on the left are
\begin{align}
 (\mathcal D_p C)_j&=\partial_p C_j+C_{j-1},\nonumber\\
 (\mathcal D_r C)_j&=\partial_r C_j+
 \sum_{l\ge j}\binom lj C_l\partial_p^{l-j}V+
 \sum_{l\ge j-1}\binom l{j-1}C_l\partial_p^{l-j+1}P .
 \label{recur}
\end{align}
The last sum is absent for $j=0$. These formulas follow from the Leibniz rule, with $\partial_r$ replaced by $P\partial_p+V$.

We can lower the order bound before comparing coefficients.
Take a base covector $\ell_*=\dd p+\zeta\,\dd r$, where $\zeta$ is an
eigenvalue of $P$. Since $P^2=-v^2\id/\Delta$, the two eigenspaces
span the space of amplitudes and $\ell_*$ is null. Write $U_+,U_-$ for
the two one-forms multiplying the wedges inside the brackets
in~\eqref{eq:defect4}. From the tetrad and~\eqref{eq:NPvars} we obtain
\[
 \ell_*\cdot U_+=\frac{\bar\rho^2}{\sqrt2\Sigma}
 (\Delta\zeta k_{\rm NP}-v s_{\rm NP}),\qquad
 \ell_*\cdot U_-=-\frac{\sqrt2}{\Sigma}(\zeta n_1+v\ell_1).
\]
On the $\zeta$-eigenspace the last equations of~\eqref{eq:GEeom1}
and~\eqref{eq:GEeom2} make both expressions vanish at principal order.
Contracting each wedge with $\ell_*^\sharp$ gives another transverse
one-form in the same totally null plane as the corresponding $U_\pm$.
Their symmetrized product in~\eqref{eq:Hrec} is therefore transverse
and trace free. The Ricci symbol of Sec.~\ref{sec:liftB} annihilates it,
so $s_{ab}$ and $f^0$ have polar order at most two.

The covector $v$ of~\eqref{eq:brec} consequently has order at most
three. Since $\partial_p c=v_p$ and the polar derivatives of $t$ are
free, $c$ has order at most two. The same holds for $f^{\rm rec}$ and
$b^{\rm rec}$. In~\eqref{liftformula} the derivatives of the potential
enter only through $\dd b^{\rm rec}=f^{\rm rec}$. Both field outputs
thus have order at most two, leaving at most four after extraction.

The field side is now built step by step, following the reconstruction of Sec.~\ref{sec:reconstruction}.
Start with the eight constant coordinate rows, form the CKY defect
and its symmetrized divergence as in \eqref{eq:Hrec}, and append the
stress inverse and Maxwell completion. For a covariant derivative
add the frame connection on each free index after \eqref{recur}.
Apply \eqref{liftformula} once and then project
$\delta R^a{}_{bcd}=2\nabla_{[c}\delta\Gamma^a{}_{d]b}$ and
$\delta F=\mathrm db$ with the varied tetrad.

For example, write $H'$ for the metric output of~\eqref{liftformula}
on the reconstructed pair and put
$C_{adb}=\tfrac12(\nabla_dH'_{ab}+\nabla_bH'_{ad}-\nabla_aH'_{db})$.
Let $[\,\cdot\,]_j$ denote the row multiplying $\partial_p^jt$ after
reduction by~\eqref{recur}. For the first gravitational row one obtains
\[
 [\delta\Psi_0]_0=\ell^a m^b\ell^c m^d
 \left([H'_{ae}]_0 R^e{}_{bcd}
 +[\nabla_c C_{adb}]_0-[\nabla_d C_{acb}]_0\right).
\]
The Ricci traces and the terms from varying a single tetrad leg in this
projection vanish by the background alignment. In particular, for any
component row $A$ the derivative terms at this order are
\[
 (\mathcal D_p A)_0=\partial_p A_0,\qquad
 (\mathcal D_r A)_0=\partial_r A_0+\sum_{l\ge0} A_l\partial_p^l V .
\]
Thus even the coefficient of undifferentiated $t$ receives contributions
from higher rows. Applying these rules first to $H'$ and then to $C$
gives the first row of $B_0^+$ on $t_+$ and zero on $t_-$.

After this reduction both sides of~\eqref{eq:FieldTarget} are polynomials in the independent $\partial_p^jt$, so the intertwining holds if and only if their coefficients agree order by order. Orders $j\ge2$ must vanish, since $\cK_y$ is first order; orders $j=1,0$ must reproduce $B_1^+,B_0^+$; and the $t_-$ part must vanish altogether, since $\cK_y$ preserves the spin sign. The coefficient test is
\begin{equation}
 \begin{array}{c|ccc}
 &j\ge2&j=1&j=0\\ \hline
 {}[I_+\mathbb K\mathscr R_Q]_{t_+}&0&B_1^+&B_0^+\\
 {}[I_+\mathbb K\mathscr R_Q]_{t_-}&0&0&0
 \end{array}
 \label{targettable}
\end{equation}
It therefore suffices to check $j=0,\ldots,4$ in~\eqref{targettable}.

For the negative-spin system $y^{(-)}_\pm$ of \eqref{eq:chiralfields}, with data $t_-$, we use a discrete symmetry that exchanges the two spin signs.
It consists of simultaneous reversal of both Killing
coordinates and reversal of the potential perturbation. The background
$F,h,B,T$ reverse under the coordinate map, while $\alpha,\beta$
and the orientation are preserved. Thus \eqref{liftformula} commutes
with this operation on pairs. The spin-data transformation is
$\operatorname{diag}(4/\Delta^2,-4/\Delta,-4/\Delta^2,4/\Delta)$
from negative to positive sign with reversed Killing labels. The
prefactors in the chiral variables turn it into $4\id$, a scalar matrix, so the negative-sign identity follows from the positive one.

The curvature rows in \eqref{targettable} and the first two Bianchi equations now give, on the local nonstationary solution space for $Q\ne0$,
\begin{equation}
 \mathscr F_Q\mathbb K=\cK_y\mathscr F_Q,\qquad
 \mathscr F_Q S=(\cK_y^2-\eta_Q^2-\mathcal P_Q+2)\mathscr F_Q.
 \label{firstdesc}
\end{equation}
The first relation says that extraction intertwines $\mathbb K$ with $\cK_y$.
The second relation follows from the first by squaring and using the definition \eqref{Ssquare} of $S$; the Killing operator $\mathcal P_Q$ commutes with $\mathscr F_Q$ and passes through unchanged.

On a mode $e^{-i\omega t+im\phi}$, $\Lie_T\to-i\omega$ and $\Lie_\Phi\to im$, so $\mathcal P_Q$ becomes a number: 
\begin{equation}
\mathcal P_Q=-\frac{4M^2qa^2}{D^2}\Lie_T^2-\frac{4qa}{D}\Lie_T\Lie_\Phi
 \quad  \longrightarrow \quad D_Q=\frac{4M^2Q^2a^2\omega^2}{D^2}
-\frac{4Q^2am\omega}{D}.
 \label{eq:shift}
\end{equation}
Since $\cK_y$ acts as $\lambda$ on an eigenmode, \eqref{firstdesc} gives $\kappa_S=\lambda^2-\eta_Q^2-D_Q+2$.
It follows that a physical $S$ eigenclass with eigenvalue $\kappa_S$ has
\begin{equation}
 \mu=\kappa_S+D_Q-2,\qquad \lambda^2=\eta_Q^2+\mu.
 \label{eq:mu}
\end{equation}
Thus the charge-regular separation constant $\mu$, which Sec.~\ref{sec:sepE} obtained by removing the pole of $\lambda$ in the separated equations, is, up to the explicit frequency shift $D_Q$ and the constant $2$, the eigenvalue of the regular field-level symmetry $S$.

Thus extraction intertwines the field symmetry $\mathbb K$ with the chiral symmetry $\cK_y$, and $S$ with $\cK_y^2$ up to explicit constants and Killing terms, so that the eigenvalue of $S$ determines $\mu$ and $\lambda^2$, leaving the sign of $\lambda$ undetermined. This was shown on the nonstationary solution space for $Q\neq0$, where the reconstruction theorem applies. The next subsection extends the comparison to arbitrary fields, including at zero charge and zero frequency.

\subsection{A differential identity on the regular curvature fields}\label{sec:compareA}

In this subsection, we establish, on arbitrary (off-shell) perturbations, the identities \eqref{offinter}. They relate $\widehat{\mathbb K}$ and $S$ acting on $(H,b)$ to explicit operators $K_{\rm rad},S_{\rm rad}$ of order at most two acting on the four invariants $\mathcal G_\pm,\mathcal E_\pm$, modulo the field equations. Since these operators are regular at $Q=0$, the correspondence needs neither a reconstruction nor a frequency inverse and justifies the neutral limit.

The argument leading to \eqref{firstdesc} applies only to solutions. Reconstruction divides by $\omega$, and the chiral normalization divides by $Q$. To include the stationary sector and recover the neutral limit \eqref{straight}, we work directly with the gauge-invariant scalars.
Let $\mathcal I$ extract the four fields $\mathcal G_\pm$ and $\mathcal E_\pm$ in \eqref{eq:invariants}.

Since $\cK_y$ acts on full chiral data $y$, the four invariants must first be completed to $y$, using the Bianchi equations; this requires dividing by the Bianchi couplings.
Work on a patch where
$\mathfrak F_+\mathfrak F_-\ne0$ in Appendix~\ref{app:spin}.
This includes a neighborhood of $Q=0$ about any fixed exterior point.
Define $\mathcal D_Q^{\rm curv}$ from four arbitrary scalar inputs to
$y$ as follows. Identify the two $\mathcal G$ entries with
$\psi_{\pm2}$ and solve \eqref{eq:curvinverse} for $\psi_{\pm1}$; since $\mathcal E_\pm\propto Q\psi_{\pm1}$, this step divides by $Q$.
Use the first two equations of each spin sign to supply the connection
entries and form $y$; this step takes one derivative and divides by $\mathfrak F_\pm$. For example
\[
 2\mathfrak F_+ k_{\rm NP}
 =(D_0+3/\bar\rho)\psi_1-L_2\psi_2,\qquad
 2\mathfrak F_- s_{\rm NP}
 =\Delta(D_2^\dagger-3/\bar\rho)\psi_2+L_{-1}^\dagger\psi_1 .
\]
Let $\mathcal T_Q$ be the algebraic reverse map, reading only the
upper component of each $y_\pm$ and using \eqref{eq:curvinverse}.
We can now restore the Killing derivatives without introducing any inverse frequency.
In these formulas replace $\omega,m$ by $i\Lie_T,-i\Lie_\Phi$.

To obtain operators on the four scalars we complete the data, apply the chiral symmetry and extract the invariants. The factor $\eta^{-1}$ matches the normalization $\widehat{\mathbb K}=(2Q/3M)\mathbb K=\eta^{-1}\mathbb K$, and the second operator mirrors the definition \eqref{Ssquare} of $S$, as in \eqref{firstdesc}.
For $Q\ne0$ set
\begin{align}
 K_{\rm rad}&=\mathcal T_Q\,\eta^{-1}\cK_y\,\mathcal D_Q^{\rm curv},
 \nonumber\\
 S_{\rm rad}&=\mathcal T_Q
 (\cK_y^2-\eta^2\id-\mathcal P_Q+2\id)\mathcal D_Q^{\rm curv}.
 \label{raddef}
\end{align}
We expect them to reproduce $\widehat{\mathbb K}$ and $S$ on the invariants. Off shell the two sides need not agree; the correct statement is that they agree up to a combination of the field equations and their derivatives, a symmetry ``up to the equations of motion'' as defined in the proposition below. As an identity between differential operators with regular coefficients, such a statement can be continued in $Q$ and in the frequency.

\begin{proposition}
On a patch where $\mathfrak F_+\mathfrak F_-\ne0$, both operators in~\eqref{raddef} have order at most two and extend
smoothly to zero charge. Locally there exist differential operators
$\mathcal B_K,\mathcal B_S$ of order at most two, regular at $Q=0$,
such that on arbitrary perturbations
\begin{align}
 \mathcal I\widehat{\mathbb K}&=K_{\rm rad}\mathcal I+\mathcal B_K L,
 \nonumber\\
 \mathcal I S&=S_{\rm rad}\mathcal I+\mathcal B_S L .
 \label{offinter}
\end{align}
\end{proposition}
\begin{proof}
The proof has three parts: the order bound, regularity at $Q=0$, and the division by the field equations.

Let us start with the order bound. $\mathcal D_Q^{\rm curv}$ has order one, $\eta^{-1}\cK_y$ order one and $\mathcal T_Q$ order zero, so $K_{\rm rad}$ has order at most two. For $S_{\rm rad}$ a naive count gives three, so we must look at the square more closely.
For the second operator take the square before eliminating connection
components. The angular square in the $z$ variables, with $b_Q=2\sigma Mp\Omega/D$, is  
\begin{equation}
 \cA^2-\eta^2\id=
 (-\partial_\theta^2+t_Q^2+3Mb_Q+q b_Q^2)\id
 -\begin{pmatrix}0&\partial_\theta\Theta\\
 \partial_\theta\Theta&0\end{pmatrix}.
 \label{eq:AngulaSquare}
\end{equation}
The scalar part is the Teukolsky-type angular operator $-\partial_\theta^2+t_Q^2$ with charge corrections, and $\eta^2$ cancels, which is the pole cancellation of $S$ at the level of the angular operator.
The second-order part is scalar and hence cannot differentiate a
connection entry twice in the curvature projection. This proves the
order bound since $\mathcal D_Q^{\rm curv}$ has order one.

We next check regularity at $Q=0$. The apparent singularities are the factors $1/Q$ in $\mathcal D_Q^{\rm curv}$ and in the normalized couplings. Their cancellation follows from parity in $Q$.
At $Q=0$ one has
$X_0=-Y_0=M\left(\begin{smallmatrix}0&-i\\i&0\end{smallmatrix}\right)$.
The upper-to-upper entries of both chiral operators in
\eqref{raddef} are even in $Q$, and the lower-to-upper entries are
odd. Indeed $X,Y$ have odd diagonal and even off-diagonal entries,
and $\eta^{-1}J\Theta$ has the opposite parities. For the square,
$\Theta'$ has even diagonal and odd off-diagonal entries.
The upper components of $y_\pm$ are $\psi_2\pm i\psi_1/s$ (for $\sigma=+$; analogously for $\sigma=-$), so their sum carries the gravitational datum and their difference the electromagnetic one.
At order zero in $Q$, $\eta^{-1}\cK_y$ simply interchanges the
two upper components, while the shifted square on those components
is a scalar diagonal plus a multiple of the interchange.
Thus the sum and difference never mix at order zero. Only the
difference has a possible $1/Q$ in $\mathcal D_Q^{\rm curv}$, and
$\mathcal T_Q$ multiplies the outgoing difference by $Q$, since $\mathcal E_\pm\propto Q\psi_{\pm1}$.
All lower inputs are bounded because they contain $Q$ times a
connection entry. This proves removability, including for arbitrary
curvature inputs. In particular $K_{\rm rad}(0)$ acts by opposite
signs on $\mathcal G$ and $\mathcal E$, the curvature-level image of \eqref{straight}: $K_{\rm rad}(0)\,(\mathcal G_\pm,\mathcal E_\pm)=(\mathcal G_\pm,-\mathcal E_\pm)$.

It remains to prove the local factorization. Equation~\eqref{firstdesc} first shows that the two
differences in \eqref{offinter} vanish on solutions with $Q\omega\ne0$. They annihilate pure gauges identically, by \eqref{liftident} and
$\mathcal I G=0$. It remains to turn ``vanishes on solutions'' into ``is a multiple of $L$''. The idea is to write every jet of the fields at a point either as a jet of $L$ or as a free datum, and to show that the difference cannot depend on the free data.

We slice along $r=r_0$, which keeps both Killing directions tangential, so that modes remain available.
Use Gaussian normal gauge
and radial gauge for the potential on a hypersurface $r=r_0$.
The normal is spacelike; the Cauchy problem is nevertheless noncharacteristic in the analytic setting.

The field equations split into evolution equations that determine normal derivatives and constraints that determine certain tangential ``pivot'' derivatives.
The equations tangent to this hypersurface
solve for the second normal derivatives of the induced metric and
tangential potential. The remaining equations on initial data are
the scalar and three momentum constraints and Gauss' law.
In a tangential orthonormal frame with one spacelike direction $x$
and complementary indices $A,B$, the scalar constraint solves for
the second $x$ derivative of the complementary metric trace. The
momentum constraints solve for the first $x$ derivatives of
$K_{xA}$ and the complementary trace of the second fundamental form,
and Gauss' law for the first $x$ derivative of the normal Maxwell
flux in direction $x$. Here $K_{ij}$ denotes the extrinsic curvature
only in this argument. The leading terms are those of the intrinsic
scalar curvature, $\nabla^j(K_{ij}-g_{ij}\operatorname{tr}K)$
and the divergence of the flux. Matter introduces no higher
derivatives. These pivots remain nonzero near $Q=0$.
To keep the dependence on the Killing derivatives polynomial, we must never divide by them.
Choose $x$ along the polar coordinate, so neither Killing derivative
is used as a pivot. At a point one may impose this gauge through the required jet
order by solving successively for normal derivatives of the gauge
parameters. This leaves each difference and $L$ unchanged, since both annihilate pure gauge.

We now eliminate from the two differences $\mathcal I\widehat{\mathbb K}-K_{\rm rad}\mathcal I$ and $\mathcal IS-S_{\rm rad}\mathcal I$ every derivative determined by the field equations.
In each difference first replace derivatives containing two or more
normal indices using the tangential equations and their derivatives,
starting with the highest normal order. Then eliminate the constraint
pivots and their polar derivatives on the initial hypersurface.
Every discarded term is a multiple of $L$ or a derivative of $L$ of
order at most two, since the differences have order at most four.
The coefficients use only the nonzero pivots just listed.

The remainder depends only on free Taylor data. We show that solutions realize all such data.
These data can be assigned arbitrarily for each
Killing mode. Choose analytic free functions with those Taylor
coefficients, solve the constraints in the polar direction, and
solve the evolution equations in the normal direction by the analytic
Cauchy theorem. The contracted Bianchi and Maxwell identities propagate
the constraints. The remainder must therefore vanish on all free data.
Its coefficients are polynomial in the two Killing derivatives since
neither was inverted. Vanishing for all nonzero frequencies $\omega$ and all
integer azimuthal numbers $m$ gives the polynomial identity, including
zero frequency. The coefficients of the discarded terms supply
$\mathcal B_K,\mathcal B_S$, and regularity gives the identities~\eqref{offinter} at
$Q=0$ as well.

The symmetries $\widehat{\mathbb K}$ and $S$ act on the gauge invariants $\mathcal G_\pm,\mathcal E_\pm$ through the explicit operators $K_{\rm rad},S_{\rm rad}$ of order at most two, up to multiples of the field equations, off shell, at zero frequency and through $Q=0$. In particular the neutral limit is genuine: at $Q=0$, $\widehat{\mathbb K}$ distinguishes the gravitational from the electromagnetic invariants by a sign.
\end{proof}

\subsection{Angular shifts and joint modes}\label{sec:compareB}

We take the zero-charge limit of the angular square, recovering the spin-weight $2\sigma$ (gravitational) and $\sigma$ (electromagnetic) Teukolsky equations for spin-weighted spheroidal harmonics with their separation constants. We then show that every local joint mode is a finite sum of separated sectors. In the degenerate case $\lambda=0$ we use angular Jordan chains. Finally, we relate our conventions to those of Gray and Ovcharenko~\cite{GrayOvcharenko}.

We start by taking the zero-charge limit of the angular square~\eqref{eq:AngulaSquare}.
At $Q=0$ the angular function $t_Q$ reduces to $t_0=\tfrac32\cot\theta+\sigma(m\csc\theta-a\omega\sin\theta)$. Its second term is $\sigma j$, where $j$ is Teukolsky's angular frequency function, and $\tfrac32\cot\theta$ is the spin-weight term. In the scalar part of~\eqref{eq:AngulaSquare}, $b_Q=2\sigma Mp\Omega/D$ with $D\to M^2$, $p=a\cos\theta$ and $\Omega\to\omega$, so $3Mb_Q|_{Q=0}=6\sigma a\omega\cos\theta$ and $qb_Q^2|_{Q=0}=0$. The former gives the $\cos\theta$ term in \eqref{eq:neutralangular}.
The off-diagonal part of the square couples the two chiralities. Since $X_0=-Y_0$, conjugation by $\operatorname{diag}(X,Y)$ at $Q=0$ turns each off-diagonal block into $-\operatorname{diag}(1,-1)t_0'$.
The sum and difference of the two curvature entries carry the gravitational and electromagnetic data (as in Sec.~\ref{sec:compareA}), and they now decouple.
Adding and subtracting the two curvature entries and restoring
$f=\sqrt{\sin\theta}$, the half-density factor of the chiral variables, gives the two neutral operators
\begin{equation}
 f^{-1}\left[-\partial_\theta^2+t_0^2+6\sigma a\omega\cos\theta \mp t_0'\right] f .
 \label{eq:neutralangular}
\end{equation}
The upper sign is gravitational and the lower electromagnetic.

We can now recover the Teukolsky constants. Conjugation by $f$ turns $-\partial_\theta^2$ into the usual angular Laplacian plus the term $-f''/f$, a linear combination of $1$ and $\cot^2\theta$, so the operators can be compared directly with Teukolsky's.
Expanding gives the spin $s_{\rm K}=2\sigma,\sigma$ angular equations
with $\bar\lambda_{s_{\rm K}}+s_{\rm K}=\mu-2,\mu+1$, respectively.
Indeed $f''/f=-1/2-\tfrac14\cot^2\theta$, so the constant from
$-f''/f$ and $-\epsilon t_0'$ is $(1+3\epsilon)/2$ after writing
$\csc^2\theta=1+\cot^2\theta$. This recovers
$\bar\lambda_{s_{\rm K}}=\mu-s_{\rm K}(1+\sigma\epsilon)$ for both
spin signs. Thus a single Carter-like constant $\mu$ fixes both Teukolsky constants, and the branch sign $\epsilon$ (with $\epsilon=+1$ gravitational) tells which one applies.

The equatorial reflection $\theta\to\pi-\theta$ is the field-level counterpart of the familiar symmetry of spin-weighted harmonics that exchanges the signs of the spin weight.
This reflection preserves $B_1$ and reverses both the
volume form and $\alpha$. Since these two always occur together in $\mathbb K$ (for instance in $W_\alpha$), it commutes with $\mathbb K$ and gives
the opposite duality with the same shift.

Taking $Q\to0$ along a family of eigenmodes would require each joint eigenmode to depend continuously on $Q$, which can fail at degeneracies. However, the operator identity of Sec.~\ref{sec:compareA} avoids this.
Equation~\eqref{offinter} justifies the neutral limit on arbitrary
local solutions without assuming a continuation of a joint eigenmode.
It also distinguishes the frequency-independent symmetry statement
from the inverse theorem, which uses $\omega\ne0$.

Next, we need to establish completeness for $\lambda\neq0$. One direction is the reconstruction; the other is a projector argument.
For $Q\omega\ne0$ the charged reconstruction theorem turns every separated solution with the parameter in \eqref{eq:mu} into the corresponding physical eigenclass. Conversely, on a joint eigenspace with $\cA^2=\lambda^2\neq0$, $\cA$ is diagonalizable with eigenvalues $\pm\lambda$, since $x^2-\lambda^2$ has distinct roots. The projectors are
$P_\pm=\tfrac12\big(I\pm\cA/\lambda\big)$ with $P_\pm^2=P_\pm, P_++P_-=I, \cA P_\pm=\pm\lambda P_\pm$, exactly as a squared Dirac operator with eigenvalue $\lambda^2$ splits into the eigenspaces of the Dirac operator with eigenvalues $\pm\lambda$.
For $\lambda\ne0$, the projectors $P_\pm$ split the angular square into its two first-order eigenspaces. The constant $\cS$ projectors (recall $G_{\rm ch}=-i\cS$) select the two grading eigenspaces and then give the paired radial system. Thus every local joint mode is a finite sum of the displayed separated sectors.

We also need to analyze the degenerate case $\lambda=0$. The projectors $P_\pm$ divide by $\lambda$ and fail. Then $\cA^2=0$, but $\cA$ may be nilpotent rather than zero, as for a Jordan block, so generalized eigenvectors must be kept.
At $\lambda=0$ one retains angular chains $\cA U=UN$ in $\ker(\cS-i)$, with $N=\left(\begin{smallmatrix}0&I_2\\0&0\end{smallmatrix}\right)$. The columns $(U,\cI U)$ span the local zero-square space. Writing $z=Uf+\cI Ug$ gives
\begin{equation}
 \sqrt\Delta\frac{\dd}{\dd r}\binom fg
 =\begin{pmatrix}N&(R_0-iR_1)I\\(R_0+iR_1)I&-N\end{pmatrix}\binom fg.
\end{equation}
The chain construction is local. If the angular realization is self-adjoint in a positive definite inner product, $\|\cA u\|^2=(u,\cA^2u)=0$ on $\ker\cA^2$, so the generalized columns disappear. We do not assume such a realization at complex frequency.

For comparison with Gray and Ovcharenko~\cite{GrayOvcharenko}, the phase in Carter coordinates is
\[
 -\omega t+m\phi=-\omega\tau_{\rm C}-a(a\omega-m)\sigma_{\rm C}.
\]
Writing this as $\omega_{\rm GO}\tau_{\rm C}-m_{\rm GO}\sigma_{\rm C}$ gives $\omega_{\rm GO}=-\omega$ and $m_{\rm GO}=a(a\omega-m)$. The radial and angular representatives agree modulo the chiral equations. Comparison of their square with $S$ also requires the shift \eqref{eq:shift}.

\section{A geometric gauge through zero charge}
\label{sec:gauge}

The neutral limit requires a new gauge because the Maxwell-aligned principal form \eqref{eq:MaxY} degenerates at $Q=0$. In this section, we define a gauge from the two principal Weyl eigenforms $U_\pm$, with a normalization $Z_\pm$ that is regular through zero charge. This gives a projector $\Pi_Q$ onto a unique gauge representative, regular at $Q=0$, together with the corresponding geometric defect formula for the metric (which keeps the Ricci term).

The reconstruction in Sec.~\ref{sec:reconstruction} determines the principal planes from the Maxwell field.
The Maxwell-aligned form \eqref{eq:MaxY} cannot be used to normalize a perturbation when $Q=0$, since there is then no Maxwell field and $(\mathscr F^2)^{-3/4}\mathscr F$ is undefined. The Weyl tensor remains of Petrov type D on Kerr. We therefore use its two principal eigenlines.

To identify the principal Weyl eigenforms, first note that in type D the self-dual Weyl tensor, acting on self-dual two-forms, has eigenvalues $(w,w,-2w)$. The simple eigenvalue singles out a principal eigenform, and similarly in the anti-self-dual sector.
Write $z_+=r-ip$, $z_-=r+ip$, and $\Delta_0=\Delta|_{Q=0}$. Select normalized local eigenforms $U_\pm$ with
\begin{equation}
 *U_\pm=\pm iU_\pm,\quad U_{\pm ab}U_\pm^{ab}=-4,\quad
 \tfrac12C_{ab}{}^{cd}U_{\pm cd}=-2w_\pm U_{\pm ab},\qquad
 \varphi_\pm=\tfrac14U_\pm^{ab}F_{ab}.
\end{equation}
Signs and scalar branches are fixed to the background and continued locally. On the background, $w_\pm$ is the familiar $\Psi_2$ and its conjugate, and $\varphi_\pm$ is the Maxwell scalar along the principal planes. On Kerr--Newman,
\begin{equation}
 w_\pm=\frac{-M+Q^2/z_\mp}{z_\pm^3},\qquad
 \varphi_\pm=\frac{Q}{2z_\pm^2}.
\end{equation}
A simple eigenvalue and its normalized eigenform vary smoothly under perturbations.
The Weyl gap is $-3w_\pm\ne0$ in the exterior: $Q^2-Mr<0$. The simple eigenlines therefore vary regularly at $Q=0$.

The eigenline fixes a direction. To rebuild the principal tensor we need a scalar prefactor, built from local invariants, that equals $z_\pm$ on the background. In Kerr the classic choice is $Z\propto\Psi_2^{-1/3}$, i.e. the normalization of the principal Killing spinor; at finite charge it is corrected by the Maxwell term in \eqref{eq:normalization} chosen so that $z_\pm$ remains a root for every $Q$.
Define the normalizations $Z_\pm$ by
\begin{equation}
 w_\pm Z_\pm^3+M-\frac{2QZ_\pm^2\varphi_\pm}{Z_\mp}=0,
 \qquad Z_\pm\big|_0=z_\pm.\label{eq:normalization}
\end{equation}
Here $M,Q$ are held fixed as we vary the local tensor functional, so the variations of $Z_\pm$ come only from $\delta w_\pm$ and $\delta\varphi_\pm$. The two equations couple $Z_+$ and $Z_-$, so we must check the invertibility of their Jacobian
\begin{equation}
 J_Z=\begin{pmatrix}(-3M+Q^2/z_-)/z_+&Q^2/z_-^2\\Q^2/z_+^2&(-3M+Q^2/z_+)/z_-\end{pmatrix},\quad
 \det J_Z=\frac{3M(3M\Sigma-2Q^2r)}{\Sigma^2}>0.
\end{equation}
The last inequality follows from $r>M$ and $Q^2<M^2$ in the subextremal exterior. Thus the implicit-function theorem fixes regular branches. Their variations are explicitly
\begin{equation}
 \binom{\delta Z_+}{\delta Z_-}
 =-J_Z^{-1}\binom{z_+^3\delta w_+-2Qz_+^2\delta\varphi_+/z_-}
 {z_-^3\delta w_--2Qz_-^2\delta\varphi_-/z_+}.
\end{equation}
At $Q=0$, one has $Z_\pm^3=-M/w_\pm$, the usual principal Killing-spinor normalization \cite{AnderssonBackdahlBlue}.

Combining the two normalized eigenforms gives a two-form that reproduces the principal tensor $h$ on the background of Sec.~\ref{sec:operator}, and $\xi_0=\nabla\cdot h=3T$: with $U_\pm=e^{01}\pm ie^{23}$, one finds $\mathfrak h_0=re^{01}+pe^{23}=h$.
Set
\begin{equation}
 \mathfrak h=\tfrac12(Z_+U_++Z_-U_-),\qquad
 \xi^b=\nabla_a\mathfrak h^{ab},\qquad \xi_0=3T.
\end{equation}
On a perturbed spacetime, $\mathfrak h$ is a tensor built locally and covariantly from the curvature and the Maxwell field. It is a natural candidate for the principal form, although in general it need not satisfy the closed CKY equation.

We still need to fix the gauge. Because $\mathfrak h$ is built covariantly from the fields, a diffeomorphism generated by $v$ moves it by a Lie derivative, so $\delta\xi$ shifts by $\Lie_v(3T)=3[v,T]$. Thus $\delta\xi$ responds invertibly to the gauge vector when $\omega\neq0$, and can be removed by a suitable diffeomorphism: the gauge is the one in which the divergence of the perturbed principal form stays equal to the background Killing vector. For the potential we take the temporal gauge, built from the gauge-invariant field strength after correcting for the same diffeomorphism.
For a mode $u=(H,b)$ define
\begin{equation}
 X[u]=\frac{\delta\xi[u]}{3i\omega},\qquad
 \Pi_Qu=(\widehat H,\widehat b),\quad
 \widehat H=H-\Lie_Xg_Q,\quad
 \widehat b=\frac{i}{\omega}\iota_T(\dd b-\Lie_XF_Q).
 \label{eq:Pi}
\end{equation}
Naturality gives $\delta\xi[G_Q(v,\chi)]=3[v,T]=3i\omega v$. Cartan's identity, $\iota_T\dd b=\Lie_Tb-\dd\iota_Tb$, then proves\footnote{In Secs.~\ref{sec:gauge} and~\ref{sec:uniform}, $G_Q$ denotes the gauge generator \eqref{eq:G} of Sec.~\ref{sec:operator} at charge $Q$, with $G_0$ its Kerr limit. The radial coefficient in Sec.~\ref{sec:sepE} is $\widetilde G_Q$.}
\begin{equation} \label{eq:PiQ}
 \Pi_QG_Q=0,\qquad \Pi_Q^2=\Pi_Q,\qquad [\Pi_Qu]=[u],\qquad
 L_Q\Pi_Q=L_Q,\qquad \Pi_QS_Q=\Pi_QS_Q\Pi_Q.
\end{equation}
Thus the projector removes pure gauge, fixes data already in the gauge and leaves the physical class unchanged. The fourth identity follows from $L_QG_Q=0$, and the last from the fact that $S_Q$ maps pure gauge to pure gauge.
The gauge slice is $\delta\xi=0$, $\iota_T\widehat b=0$. A gauge transformation preserving it has $v=0$ and then $\chi=0$ at nonzero frequency, since $\Lie_T\chi=-i\omega\chi$. Thus the representative is unique and regular through $Q=0$, because all its ingredients, $U_\pm$, $Z_\pm$ and $T$, are regular there.

Finally the metric representative is expressed through the defect, as in \eqref{eq:Hrec}. The defect identity \eqref{eq:current} contains a Ricci contraction, which vanishes for the Maxwell-aligned form by algebraic alignment. The Weyl-selected form $\mathfrak h$ is aligned with the Maxwell field only on the background: under a general perturbation the principal Weyl planes and the Maxwell planes need not move together.
For this Weyl-selected form the Ricci-alignment term in \eqref{eq:current} must be retained at finite charge. The complete geometric defect is
\begin{equation}
 \mathcal W_{ab}=\nabla^c\delta\cT_{(a|c|b)}[\mathfrak h]
       +\delta\big(\Ric_{(a}{}^c\mathfrak h_{b)c}\big),\qquad
 \widehat H=\frac{i}{\omega}\mathcal W.
\end{equation}
Dropping its second term (the perturbed Ricci contraction) would incorrectly assume that the perturbed principal Weyl form remains Maxwell aligned.

The Weyl construction thus gives a principal form $\mathfrak h$, built from local invariants, equal to $h$ on the background and smooth through $Q=0$. Its divergence defines, by the projector $\Pi_Q$, a unique gauge representative regular at zero charge, at the price of keeping the Ricci term in the defect formula.

\subsection{Complete radiative data at zero charge}\label{sec:gaugeA}

On Kerr at $\omega\ne0$, vanishing of the eight radiative scalars of both dualities implies that the perturbation is pure gauge (Lemma~\ref{lem:neutral}). The original four scalars miss test Maxwell fields of the opposite duality. We recover the second set by equatorial reflection.

The neutral kernel is related to the nonradiating Kerr perturbations studied by Wald~\cite{Wald1973}. We give a local argument for complex modes at nonzero frequency, keeping track of the information lost upon restricting to one Maxwell duality.

For real fields the two dualities are complex conjugate. For complex modes we use an orientation-reversing isometry that preserves the mode labels.
Let $\cI_{4,Q}$ denote \eqref{eq:invariants}. Conjugating this extraction by the equatorial isometry $p\mapsto-p$ gives the opposite Weyl and Maxwell dualities, with fixed tetrad signs. Their direct sum is $\cI_{8,Q}$. Complex conjugation would instead send $(\omega,m)$ to $(-\bar\omega,-m)$. At zero charge,
$\mathcal E_+=\delta\Phi_0$ and $\mathcal E_-=z_+^2\delta\Phi_2$.

\begin{lemma}[Neutral extraction kernel]
\label{lem:neutral}
For $L_0u=0$ and $\omega\ne0$, $\cI_{8,0}u=0$ implies $[u]=0$. The kernel of $\cI_{4,0}$ consists precisely of opposite-duality test Maxwell fields modulo gauge.
\end{lemma}

\begin{proof}
The proof treats gravity and electromagnetism separately, since at $Q=0$ they decouple.

We begin with the gravitational sector.
Suppose that the two unprimed extreme Weyl perturbations vanish. In a complex principal frame the two infinitesimal null rotations set $\delta\Psi_1=\delta\Psi_3=0$ because $\Psi_2^{(0)}\ne0$. In this duality only the middle Weyl component $w$ remains through first order. In the vacuum Bianchi identities the four equations for the vanishing components imply that each of the four connection coefficients below vanishes when multiplied by $3w$. Division by $w$ is legitimate on the patch. This is the type-D Bianchi argument underlying the Goldberg--Sachs result~\cite{GoldbergSachs1962}. We use only the implication from algebraic speciality to the vanishing of the perturbed geodesic and shear coefficients, as in Araneda~\cite{Araneda2019}. The converse fails in general in linearized gravity~\cite{DainMoreschi2000}.
The eight equations read, through first order,
\begin{gather}
 \kappa_{\rm NP}=\sigma_{\rm NP}=\kappa'_{\rm NP}=\sigma'_{\rm NP}=0,\nonumber\\
 \thorn\log w=3\rho_{\rm NP},\qquad \thorn'\log w=3\rho'_{\rm NP},\nonumber\\
 \eth\log w=3\tau_{\rm NP},\qquad \eth'\log w=3\tau'_{\rm NP}.
\end{gather}
These statements may be read over first-order dual numbers, i.e.\ in the algebra $\mathbb C[\epsilon]/\epsilon^2$. They are precisely the Killing-spinor equations for the principal form $Y_+=Z_+U_+$ with $Z_+^3=-M/w_+$, the normalization of Sec.~\ref{sec:gauge}. Thus the linearized CKY defect of this form vanishes. No type-D assumption is imposed on the other Weyl spinor. Since $\Ric=\delta\Ric=0$ and $\nabla_aY_+^{ab}=3T^b$ on Kerr, \eqref{eq:current} gives
$-3i\omega H+\Lie_{\delta\xi_+}g=0$. The metric is then pure gauge, $H=\Lie_Xg$ with $X=\delta\xi_+/(3i\omega)$.

Consider now the electromagnetic sector where aligned test fields are Coulomb fields.
At zero charge the Maxwell equations decouple from the metric, so the linearized Maxwell field is a test field on Kerr. If both extremes of one Maxwell duality vanish, it is aligned with $U_\pm$. Its first-order Maxwell equations give the same logarithmic derivative equations with $3\rho,3\tau$ replaced by $2\rho,2\tau$, since a Maxwell spinor has two indices. Consequently
\begin{equation}
 \dd(z_\pm^2\varphi_\pm)=0.\label{eq:Coulomb}
\end{equation}
This is the form of the background Coulomb field, for which $z_\pm^2\varphi_\pm=Q/2$: the only aligned test fields are infinitesimal changes of charge, which are stationary. Nonzero frequency forces this constant to vanish. Applying this to both dualities removes the full field strength. The potential is then pure gauge by the Killing homotopy: on a mode, $-i\omega b=\Lie_Tb=\iota_T\dd b+\dd\iota_Tb=\dd(\iota_Tb)$; so $\dd b=0$ makes $b$ a gradient, $b=\dd\Big(\frac{i}{\omega}\iota_Tb\Big)$.

Retaining only $\cI_{4,0}$ leaves the other Maxwell duality unrestricted. A complex test Maxwell field of the opposite duality is invisible to the measured duality and, at $Q=0$, does not affect the metric, so it is a genuine non-gauge element of the kernel. No gravitational analogue arises, since one Weyl duality already controls the metric.

Thus at $Q=0$ and $\omega\neq0$, vanishing of the eight radiative scalars implies that the perturbation is pure gauge. Vanishing gravitational extremes preserve the hidden symmetry, which leaves only gauge, and vanishing electromagnetic extremes leave only a Coulomb field, which is excluded at nonzero frequency. Both dualities are needed for complex perturbations.
\end{proof}

\subsection{Neutral dimension bound without a Starobinsky denominator}\label{sec:gaugeB}

In this subsection, we prove (Lemma~\ref{lem:dimension}) that the neutral local joint-mode space at fixed $\kappa_S$ and $\omega\neq0$ has dimension at most sixteen ($8$ gravitational $+\,4+4$ electromagnetic). The electromagnetic count uses the Teukolsky--Starobinsky-type Maxwell identities \eqref{eq:TSI} and a nonvanishing determinant \eqref{eq:minor} that involves no Starobinsky constant.

The separated solutions constructed in Sec.~\ref{sec:uniform} will give the matching lower bound. A local joint mode is a local solution, without boundary conditions, at fixed $(\omega,m)$ and eigenvalue $\kappa_S$ of $S$, counted modulo gauge. The bound must hold uniformly in $\kappa_S$, so we must not divide by any Starobinsky constant, which depends on the separation constant and can vanish for special parameter values.

\begin{lemma}\label{lem:dimension}
At every finite $\kappa_S$ and nonzero $\omega$, the neutral local joint-mode quotient has dimension at most sixteen.
\end{lemma}

\begin{proof}
A scalar obeying a second-order radial and a second-order angular ODE belongs to the tensor product of two two-dimensional solution spaces, so its local solution space has dimension four, parametrized at a point by $(f,f_r,f_p,f_{rp})$.

Consider first the gravity sector.
Each unprimed gravitational extreme satisfies a scalar radial Teukolsky equation and a scalar angular Carter eigen-equation. Each pair of equations has a four-dimensional local product space. The one-duality gravitational argument in Lemma~\ref{lem:neutral} makes the pair injective modulo gauge, giving a bound of eight. The reflected Weyl fields do not add an independent gravitational sector. This count requires no inversion of the Teukolsky--Starobinsky identities and therefore remains valid at zeros of the Starobinsky constant.

We next count the Maxwell data before imposing the constraints.
For one duality the extreme Maxwell scalars $u=\mathcal E_+$, $v=\mathcal E_-$ are again separated scalars, giving $4+4=8$ Cauchy coordinates. Since they describe the same Maxwell field, their Cauchy data must satisfy compatibility conditions.
Their neutral Teukolsky parameters are $\bar\lambda_{+1}=\mu_0$ (for $\sigma=+$), $\bar\lambda_{-1}=\mu_0+2$ (for $\sigma=-$), with $\mu_0=\kappa_S-2$, in agreement with \eqref{eq:mu}, since $D_Q=0$ at $Q=0$, and with Sec.~\ref{sec:compareB}. Before Maxwell compatibility, the pair has eight product Cauchy coordinates $(u,u_r,u_p,u_{rp};v,v_r,v_p,v_{rp})$. In the Carter tetrad the corresponding scalars are
$\phi_0=\sqrt{\Delta_0}u/(\sqrt2 z_+)$ and
$\phi_2=\sqrt2 v/(z_+\sqrt{\Delta_0})$.

To obtain these constraints we use the differential form of the Teukolsky--Starobinsky identities, before inverting any separation constant.
The two scalars obey the differential Maxwell identities \cite{WardellKavanagh}
\begin{align}
\thorn^2(z_+^2\phi_2)&=\eth'^2(z_+^2\phi_0),\nonumber\\
 \thorn'^2(z_+^2\phi_0)&=\eth^2(z_+^2\phi_2),\nonumber\\
 (\thorn'\eth'+\bar\tau\thorn')(z_+^2\phi_0)
 &=(\thorn\eth+\bar\tau'\thorn)(z_+^2\phi_2).\label{eq:TSI}
\end{align}
The derivatives are GHP derivatives, acting on the weights of their arguments \cite{Geroch:1973am}. These identities follow by eliminating the middle Maxwell scalar from the first-order Maxwell equations; they do not involve inversion of a Starobinsky constant.
Evaluated at a point, each identity in~\eqref{eq:TSI} becomes a linear constraint on the eight Cauchy coordinates once the pure second derivatives have been removed with the separated ODEs. We count how many of these constraints are independent.
Reduce pure second derivatives in the three rows of \eqref{eq:TSI} and the radial derivative of its first row, using the separated scalar equations. This gives four constraints. In columns $(u_r,u_p,u_{rp},v_{rp})$ the resulting four-by-four matrix has the form
\[
 \begin{pmatrix}0&A&0&0\\B&0&0&0\\ *&*&*&C\\ *&*&A&0\end{pmatrix},\quad
 A=-\frac{i\sqrt{\Delta_0}(am-\omega d_p)}{\sqrt2(p-ir)},\quad
 B=\frac{\sqrt{\Delta_0}K_0}{\sqrt2(p-ir)},\quad
 C=-\frac{i\sqrt{d_p}}{\sqrt2(p-ir)}.
\]
Its block-triangular structure reduces the determinant to the product of the determinants of the two diagonal blocks, $(-AB)(-AC)$. Thus
\begin{equation}
 A^2BC=\frac{i\sqrt{d_p}\Delta_0^{3/2}}{4(p-ir)^4}
 K_0(r)(am-\omega d_p)^2.\label{eq:minor}
\end{equation}
Here $K_0(r)$ is Teukolsky's radial frequency function and $(am-\omega d_p)$ its angular counterpart, while the other factors come from the frame.
The determinant is independent of $\mu_0$, so there are no exceptional eigenvalues at which the constraints degenerate, in contrast with the Starobinsky constant. For $\omega\ne0$, neither polynomial factor vanishes identically on a patch. Thus there are four independent necessary constraints on an open subpatch, leaving at most four Maxwell amplitudes.

The rank argument alone does not cover points where the determinant vanishes or aligned fields, for which $u=v=0$.
The scalar ODEs give unique continuation through zeros of these pointwise factors. Equation~\eqref{eq:Coulomb} excludes a remaining aligned kernel, since an aligned field is a stationary Coulomb field. Reflection gives the same bound in the other duality. The full bound is $8+(4+4)=16$.

We conclude that at $Q=0$ and $\omega\neq0$ the neutral local joint-mode space has dimension at most sixteen: eight gravitational amplitudes, bounded without the Teukolsky--Starobinsky identities, and four for each Maxwell duality, bounded by the differential Maxwell identities through a determinant that involves no separation constant.
\end{proof}

\section{Separation through the neutral limit}
\label{sec:uniform}

In this section, we state and prove the main local separation theorem (Theorem~\ref{thm:uniform}). For a holomorphic branch $\kappa_S(Q)$, the physical joint-mode space has a basis of sixteen classes holomorphic in $Q$ through zero. At $Q\neq0$ they are linear combinations of reconstructed separated products, and their neutral limits span all Kerr joint modes. The amplitudes are fixed holomorphically by radiative Cauchy data, and charge poles are removed with the geometric gauge and Lemma~\ref{lem:poles}.

At $Q\neq0$ the separated solutions come from the chiral system of Sec.~\ref{sec:sep}, whose normalizations and first-order separation constant have poles at $Q=0$, while Teukolsky's separation on Kerr uses different variables. The issue is whether a basis built from the charged variables can remain regular and complete in the Kerr limit.

We allow the charge to vary in a small complex neighborhood of zero to study the Laurent expansions. We follow the eigenvalue $\kappa_S$ of the regular symmetry $S$, defined on physical classes by $[(S_Q-\kappa_S)u]=0$. Its relation to the singular first-order parameter $\lambda$ is given in \eqref{eq:mu}.
Fix $M>0$, $0<a<M$, an azimuthal number $m$, a nonzero frequency $\omega$, and a bounded holomorphic branch $\kappa_S(Q)$ near zero. Choose a fixed exterior patch that stays outside the horizon for all sufficiently small real charges and on which the coefficients extend holomorphically in $Q$. Set $\mu(Q)=\kappa_S(Q)+D_Q-2$, as in \eqref{eq:mu}.

\begin{theorem}[Local separation and regular reconstruction]
\label{thm:uniform}
For sufficiently small $|Q|$, the local gauge quotient of solutions of $L_Qu=0$ and $[(S_Q-\kappa_S(Q))u]=0$ has a basis of sixteen classes with representatives holomorphic in $Q$ through zero in the geometric gauge \eqref{eq:Pi}. At $Q\ne0$ these are constant linear combinations of reconstructed separated radial--angular products. Their neutral limits span all local Kerr joint modes, including algebraically special separation parameters. Sixteen independent combinations of the complete radiative Cauchy data determine their amplitudes by a matrix inverse holomorphic in $Q$.
\end{theorem}

The dimension is exactly the neutral upper bound of Lemma~\ref{lem:dimension}. Holomorphy is stated for representatives in the geometric gauge, since a change of representative could otherwise introduce a pure-gauge pole. Completeness includes the algebraically special parameters, where Starobinsky constants vanish, because no step divides by them.

Theorem~\ref{thm:uniform} is proved in the next four subsections by removing charge poles, constructing independent limiting fields, and applying the neutral upper bound. Sixteen holomorphic families with independent limits give a lower bound that matches the upper bound at $Q=0$, and linear independence persists for small $Q$. No analyticity assumption is imposed on an individual neutral solution: completeness follows from the dimension bound after the limiting basis has been constructed.

Families built from separated products at $Q\neq0$ may inherit poles from the $1/Q$ normalizations. The following lemma gives a criterion for removing them. For a meromorphic family in the geometric gauge, holomorphy of the complete radiative data suffices because the extraction is injective there at $Q=0$.

\begin{lemma}[Geometric removable-pole principle]
\label{lem:poles}
Let $u(Q)=\Pi_Qu(Q)$ be a meromorphic family of physical solutions with
a finite-order pole at zero. If $\cI_{8,Q}u(Q)$ is holomorphic, then
$u(Q)$ is holomorphic.
\end{lemma}

\begin{proof}
We show that a nonzero leading Laurent coefficient would be a gauge-fixed Kerr solution with vanishing radiative data, which is impossible.
Suppose its leading negative Laurent coefficient is $u_{-N}$,
$N>0$. Analyticity of the background equations, extraction and
projection implies, on taking the coefficient of $Q^{-N}$ in $L_Qu(Q)=0$, in the holomorphic $\cI_{8,Q}u(Q)$ and in $\Pi_Qu(Q)=u(Q)$,
\[
 L_0u_{-N}=0,\qquad \cI_{8,0}u_{-N}=0,\qquad
 \Pi_0u_{-N}=u_{-N}.
\]
By Lemma~\ref{lem:neutral}, the first two relations imply that $u_{-N}$ is pure gauge, $u_{-N}=G_0(v,\chi)$. The third relation and
$\Pi_0G_0=0$ then force $u_{-N}=\Pi_0G_0(v,\chi)=0$; see~\eqref{eq:PiQ}.\footnote{Here $\Pi_QG_Q=0$ from~\eqref{eq:PiQ}, with $G_Q$ the gauge generator of \eqref{eq:G} in Sec.~\ref{sec:operator}. As in \eqref{eq:Pi} of Sec.~\ref{sec:gauge}, the subscript denotes the background charge.}
This contradicts $u_{-N}\neq0$.
The two ingredients are thus the injectivity of the eight radiative scalars on Kerr modulo gauge, and the geometric gauge, which removes the gauge part regularly through $Q=0$; without it, a pole in a pure-gauge direction would be invisible to the invariants.
\end{proof}
In the following subsections, we prove Theorem~\ref{thm:uniform}.

\subsection{The physical branch projectors}\label{sec:uniformA}

In this subsection, we use the square identity $\widehat{\mathbb K}^2=\Lambda^2$ on the joint-mode space to define branch projectors $\Pi^{\rm br}_\epsilon$ that are holomorphic near $Q=0$ and tend to the gravitational and electromagnetic projections. We also specify the sixteen charged basis columns (two radial times two angular initial vectors for each $(\sigma,\epsilon)$).

At $Q=0$ the joint-mode space splits into gravitational and electromagnetic perturbations, while at $Q\neq0$ the separated solutions come in the two branches $\epsilon=\pm1$ of Sec.~\ref{sec:sepE}. The regular symmetry $\widehat{\mathbb K}$ relates these two decompositions.

On a joint mode, $S$ acts as $\kappa_S$ and $\mathcal P_Q$ as $D_Q$, so the definition \eqref{Ssquare} fixes $\mathbb K^2=\eta_Q^2+\mu$, i.e.\ $\widehat{\mathbb K}^2=1+\mu/\eta_Q^2=\Lambda_Q^2$: the operator version of $\lambda=\epsilon\eta_Q\Lambda_Q$.
Let $\Lambda=\Lambda_Q$ as in \eqref{eq:spectral}. On the joint-mode space the square identity gives
\begin{equation}\label{eq:hatK}
 \widehat{\mathbb K}^2=\Lambda^2\id,\qquad
 \Pi_\epsilon^{\rm br}=\frac12(\id+\epsilon\widehat{\mathbb K}/\Lambda).
\end{equation}
As for any operator whose square is a nonzero multiple of the identity, $\widehat{\mathbb K}$ is diagonalizable with eigenvalues $\pm\Lambda$, and $\Pi^{\rm br}_\epsilon$ are the corresponding complementary projectors with $(\Pi^{\rm br}_\epsilon)^2=\Pi^{\rm br}_\epsilon,
\Pi^{\rm br}_++\Pi^{\rm br}_-=\id,
\widehat{\mathbb K}\,\Pi^{\rm br}_\epsilon=\epsilon\Lambda\,\Pi^{\rm br}_\epsilon$.
These projectors are holomorphic near zero charge, since both $\widehat{\mathbb K}$ and $\Lambda$ are regular and $\Lambda\to1$, and they act on gauge classes by \eqref{liftident}. Their limits are exactly the gravitational and electromagnetic projections, because $\widehat{\mathbb K}_0(H,b)=(H,-b)$ by \eqref{straight} and thus $\Pi^{\rm br}_+\big|_{Q=0}(H,b)=(H,0), \Pi^{\rm br}_-\big|_{Q=0}(H,b)=(0,b)$, i.e.\ $\epsilon=+1$ is the gravitational branch and $\epsilon=-1$ the electromagnetic one, in agreement with Sec.~\ref{sec:compareB}. The projectors are only used near $Q=0$, where $\Lambda$ does not vanish. Near zero charge the expression $\tfrac12(\id\pm\mathbb K/\lambda)$ would instead involve a ratio of two quantities with poles. Charged zeros of $\lambda$ are treated separately in Sec.~\ref{sec:compareB}.

For each spin sign $\sigma$ and branch $\epsilon$ the separated system consists of a second-order radial and a second-order angular equation, each with a two-dimensional local solution space.
Choose two angular and two radial initial vectors per $(\sigma,\epsilon)$ at an ordinary point $(r_0,p_0)$ in the patch, where no coefficient is singular. Initially regard $\mu$ as independent of $Q$; this separates the construction at fixed parameters from the later dependence of $\mu$ on $Q$ through the holomorphic branch $\kappa_S(Q)$. The four products per sign pair give sixteen candidate basis columns for the charged joint-mode space; see Theorem~\ref{thm:uniform}. This matches the neutral upper bound of Lemma~\ref{lem:dimension}: the gravitational branch gives $4+4$ (both $\sigma$), as in the lemma, and the electromagnetic branch $4+4$ (both $\sigma$), equal in number to the $4+4$ of the two Maxwell dualities.

The regular symmetry $\widehat{\mathbb K}$ squares to $\Lambda^2$ on joint modes, its branch projectors $\Pi^{\rm br}_\epsilon$ are holomorphic near $Q=0$ and become the gravitational and electromagnetic projections in the Kerr limit, and products of initial vectors give the sixteen candidate basis columns of Theorem~\ref{thm:uniform}.

\subsection{Orders of the unprimed data}\label{sec:uniformB}

In this subsection, we determine the powers of $Q$ in the angular, radial and curvature data of each column on the two branches. The positive branch is gravitational at leading order, $(\mathcal G,\mathcal E)=(O(1),O(Q^3))$, and the negative branch electromagnetic, $(O(Q),O(1))$. The leading data give eight independent gravitational and eight independent electromagnetic amplitudes.

To show that the sixteen columns have independent limits at $Q=0$, we need the power of $Q$ in each piece of each column. The guiding picture is that gravity and electromagnetism are coupled with strength proportional to $Q$, so on the gravitational branch the electromagnetic content should vanish as $Q\to0$, and vice versa.

Consider first the angular data. As in Sec.~\ref{sec:sepE}, on each branch one chiral angular component is $O(1)$ and the other is suppressed by $1/(2\eta)\propto Q$.
Use the charge-regular radial and angular variables of Sec.~\ref{sec:sepE}.
Write $u=(if_1,f_1,-if_2,f_2)^t$,
$A=f_1+f_2$, $B_0=f_1-f_2$. The angular equations give
$(A,B_0)=\sqrt2(i\zeta/(2\eta),\chi)$ on the positive branch and
$\sqrt2(\chi,-i\zeta/(2\eta))$ on the negative branch.

Consider now the radial data. The radial pair behaves similarly, but the chiral variables of the two spin signs carry different prefactors in \eqref{eq:chiralfields}, so their natural $Q$-scalings differ. Rescaling a column by a nonzero constant does not change what it spans, and we use this freedom to normalize the leading curvature data.
To normalize the two signs, multiply the radial pair $(z_1,z_2)$
obtained from the regular data by the common factor
\[
 n_{\sigma\epsilon}=
 \begin{cases}
 1 &\sigma=+1,\\
 Q^\epsilon &\sigma=-1 .
 \end{cases}
\]
Use $z_1,z_2$ below for the resulting amplitudes.
Each entry of the table gives a power of $Q$ times a holomorphic
function of $q$ at fixed $\mu$.
\[
\begin{array}{c|cccc}
 \lambda & A & B_0 & z_1 & z_2\\ \hline
 +\eta\Lambda & Q & 1 & Q & 1\\
 -\eta\Lambda & 1 & Q & Q^{-1} & 1
\end{array}
\]
Indeed before normalization the negative-spin pair is
$H_Q^{-1}(\Delta^{3/4}w,\Delta^{5/4}w_\sharp)$ and the
positive-spin pair is $H_Q^{-1}(\Delta^{-1/4}w_\sharp,\Delta^{-3/4}w)$.
For $\tau=+$ one has $(w,w_\sharp)=\big(W,V/(2i\eta M)\big)$ and for
$\tau=-$ one has $(w,w_\sharp)=(V,2i\eta W/M)$.
This gives the two rows for either spin sign. In particular $z_2$
on the positive branch and $Qz_1$ on the negative branch each tend
to a nonzero background multiple of $W$. The $Q^{-1}$ behavior of $z_1$ on the negative branch requires separate treatment in Sec.~\ref{sec:uniformD}.

The physically relevant quantities are the radiative invariants, so we now translate these orders into orders of $\cG$ and $\cE$.
The two curvature entries follow by adding and subtracting the upper
components of $Xz_+$ and $Yz_-$. Explicitly,
\begin{align}
 \frac{y_{+,1}+y_{-,1}}2
 &=\frac{Q}{\rho}(is B_0z_1+v A z_2)-C B_0z_2,\nonumber\\
 \frac{y_{+,1}-y_{-,1}}2
 &=\frac{Q}{\rho}(iv B_0z_1+s A z_2)-iC A z_1 .
 \label{orders}
\end{align}
The sum is proportional to $\psi_{2\sigma}$ and the difference
to $\psi_\sigma$, with even, nonvanishing factors. The original
invariants are $\cG_\sigma=\psi_{2\sigma}$ and
$\cE_\sigma$ proportional to $Q\psi_\sigma$.
Inserting the orders of the table term by term, and using $C\to M\neq0$, we find
on the positive branch $(\cG,\cE)=(O(1),O(Q^3))$, while on the
negative branch $(\cG,\cE)=(O(Q),O(1))$: 
\begin{equation*}
\resizebox{\linewidth}{!}{$\displaystyle
\begin{array}{c|cc|cc}
 &\text{sum }(\psi_{2\sigma}) & & \text{difference }(\psi_\sigma)&\\ \hline
 \epsilon=+ & \tfrac Q\rho(Q+Q)-C\cdot1\cdot1 & =O(1) & \tfrac Q\rho(Q+Q)-iC\,Q\cdot Q & =O(Q^2)\\
 \epsilon=- & \tfrac Q\rho(1+1)-C\,Q\cdot1 & =O(Q) & \tfrac Q\rho(1+1)-iC\cdot1\cdot Q^{-1} & =O(Q^{-1})
\end{array}
\qquad
\begin{array}{c|c|c}
 & \cG_\sigma=\psi_{2\sigma} & \cE_\sigma\propto Q\psi_\sigma\\ \hline
 \epsilon=+ & O(1) & O(Q^3)\\
 \epsilon=- & O(Q) & O(1)
\end{array}
$}
\end{equation*}
These orders refer to local invariant combinations. In particular, $\cE_+=O(Q^3)$ on the gravitational branch is compatible with $\delta\Phi_0=O(Q)$ in a regular tetrad. Indeed, in \eqref{eq:invariants} the term $3\bar\rho^2\Psi_2^{(0)}\delta\Phi_0$ can cancel $Q\delta\Psi_1$ at first order. The table gives no estimate of the radiated flux. For a scattering calculation of gravitational-to-electromagnetic conversion near extremality, see Ref.~\cite{DestounisConversion}.

It remains to check that the surviving leading data are independent.
The leading gravitational and electromagnetic entries on their respective branches
are nonvanishing scalar multiples of the regular radial and angular
products $W\chi$. Write a leading entry as $c(r,p)W(r)\chi(p)$ and normalize both fundamental solution matrices to the identity at the base point. The determinant there for the values and $r,p,rp$ derivatives is $c^4 b_r^2 b_p^2$ up to sign, with $b_p=-1/v$ and $b_r=1/M$ or $M/\Delta_0$ for $\tau=+$ or $-$, respectively. It is $c^4$ times the squares of the radial and angular Wronskians, since the four products form a tensor product.
These determinants are nonzero at every admissible choice of base point. In particular, there are eight independent leading $\cG$ data
and eight independent leading $\cE$ data before Maxwell compatibility.

It remains to pass from these leading curvature data to the fields themselves. We treat the gravitational branch first, then return to the pole of $z_1$ on the electromagnetic branch.

\subsection{Removal of the charge poles}\label{sec:uniformC}

In this subsection, we show that, after reconstruction and the geometric projection $\Pi_Q$, the eight positive-branch (gravitational) columns have no charge pole. A $Q^{-1}$ residue in the potential would be a pure Maxwell mode in the positive eigenspace of $\widehat{\mathbb K}_0$, which \eqref{straight} excludes; the columns are therefore regular and independent at $Q=0$.

Section~\ref{sec:uniformB} controlled the curvature data of the sixteen columns, but the basis of the charged joint-mode space in Theorem~\ref{thm:uniform} consists of fields $u=(H,b)$, and the reconstruction contains normalizations with $1/Q$. 

The behavior under $Q\to-Q$ restricts the possible Laurent series, since an odd function of $Q$ contains only odd powers.
Apply the charged inverse and then $\Pi_Q$ to the products. At fixed $\mu$ the metric is even on the positive branch and the potential odd. On the negative branch these parities are reversed. The underlying charge conjugation sends $(Q,H,b)$ to $(-Q,H,-b)$. This follows from \eqref{orders}, the Bianchi couplings and the reconstruction formulas. The projection preserves the parities since the geometric normalization involves $Q\varphi_\pm$, which is even.

On the positive branch $\psi_{\pm1}=O(Q^2)$. As the connection data and metric are regular, the stress inversion allows at most a simple pole in the potential. At fixed $\mu$ we thus have $b(Q)=Q^{-1}b_{-1}+Qb_1+O(Q^3)$ and $H(Q)=H_0+O(Q^2)$. The bound on pole order holds locally uniformly in $\mu$. We use parity before substituting $\mu(Q)$, which need not be even.

The residue is the limit of $Q\,u(Q)$, a perturbation without metric part, i.e.\ a pure Maxwell test field on Kerr. To see why it vanishes, note that it would be a pure Maxwell perturbation in the positive eigenspace of $\widehat{\mathbb K}_0$ by \eqref{firstdesc}, since every column is an eigenvector of $\widehat{\mathbb K}_Q$ with eigenvalue $+\Lambda_Q$. Equation~\eqref{straight} excludes such a class, because $\widehat{\mathbb K}_0$ acts as $-1$ on the Maxwell potential,
and the geometric gauge removes any remaining pure-gauge term. Physically, at $Q=0$ the eigenvalue of $\widehat{\mathbb K}$ labels gravitational versus electromagnetic perturbations, so a gravitational-branch mode cannot have a purely electromagnetic singular part. The nonzero determinants $\pm c^4b_r^2b_p^2$ of the previous subsection then establish independence at $Q=0$.

After reconstruction and projection to the geometric gauge, the eight gravitational columns are holomorphic and independent at $Q=0$: parity confines a possible pole to the potential, and the gravitational eigenvalue of $\widehat{\mathbb K}_0$ forbids it.

\subsection{Both electromagnetic dualities on the negative branch}\label{sec:uniformD}

The eight columns on the electromagnetic branch can have genuine poles. We recombine and rescale them so that they have finite, independent limits; in doing so both Maxwell dualities of the Kerr limit appear, including the one invisible to the four original scalars. Combined with the dimension bound of Lemma~\ref{lem:dimension}, this will complete the proof of Theorem~\ref{thm:uniform}.

The parity rule under $Q \to -Q$ (discussed in the previous subsection) and the orders of Sec.~\ref{sec:uniformB} restrict the possible Laurent series.
For the eight negative columns the connection components are odd
with at most a simple pole. The metric is odd with at most a simple
pole and the potential even with at most a double pole. These orders
and parities survive projection by $\Pi_Q$ because the background
charge reversal acts by $(H,b)\mapsto(H,-b)$ and the defining Weyl
normalization contains $Q\varphi_\pm$. In the geometric gauge write
\[
 H=Q^{-1}H_{-1}+O(Q),\qquad
 b=Q^{-2}b_{-2}+b_0+O(q).
\]

The double pole is the main obstacle, so we study the linear map from amplitudes to its coefficient.
The leading-coefficient map $P$ from the eight negative amplitudes to $b_{-2}$
takes values in the invisible Maxwell duality. Indeed the leading
coefficient is a neutral physical joint mode with zero unprimed
extraction, since the four original scalars are regular and are sent to zero by the factor $Q^2$; by Lemma~\ref{lem:neutral} such a mode is a test Maxwell field of the opposite duality. The rank of $P$ is at most four by the neutral bound.

On the kernel of $P$, $\ker P$, the only possible pole is a metric pole. Its coefficient
is a vacuum mode with zero unprimed extremes (since $\cG=O(Q)$ on this branch), so is pure gauge and
vanishes in the geometric gauge. The remaining limit is pure Maxwell
and has the prescribed leading $\cE$ data. Since the leading $\cE$
map is injective and the visible Maxwell duality has dimension at most four,
$\dim\ker P\le4$. Rank and nullity add up to eight, $\operatorname{rank}P+\dim\ker P=8$. Hence
\[
 \operatorname{rank}P=\dim\ker P=4 .
\]

For each fixed $Q\ne0$, rescaling a column by $Q^2$ preserves its span. We use this freedom to cancel the double poles.
Keep four kernel columns and multiply four complementary columns by
$Q^2$. The former have independent visible Maxwell data and the latter
limit to a basis of the invisible duality. To check independence, first apply the visible extraction to a linear relation. This annihilates the four rescaled limits and forces the coefficients of the four kernel columns to vanish. The four remaining limits are independent because their $b_{-2}$ form a basis of the image of $P$. Thus the eight limits are independent
and span the neutral Maxwell quotient. No gravitational column has
been mixed into this operation. The kernel columns can also have invisible components. These can be removed at $Q=0$ by subtracting constant combinations of the four rescaled columns.

The choice of kernel and complement is locally holomorphic in $\mu$:
a nonzero four-row, four-column minor of $P$ stays nonzero in a
neighborhood. Here the residue may be represented by the reflected
Maxwell Cauchy data, which are injective on its image. One may thus
substitute any bounded holomorphic branch $\mu(Q)$ after the
fixed-parameter calculation.

The resulting lower bound now matches Lemma~\ref{lem:dimension}.
In the resulting regular basis
$\widehat{\mathbb K}$ is $\Lambda\operatorname{diag}(I_8,-I_8)$. The sixteen neutral columns exhaust the local solution space by Lemma~\ref{lem:dimension}, since sixteen is also the upper bound.  For the inverse map of Theorem~\ref{thm:uniform}, which recovers the amplitudes of a general joint mode from data, take the value and the $r,p,rp$ derivatives of the eight invariant fields at the base point: these are their product Cauchy coordinates. This gives $8\times4=32$ numbers, each a linear function of the sixteen amplitudes $c$ of the regular basis, i.e.\ a $32\times16$ matrix. Sixteen of these rows form an invertible matrix at zero charge by the preceding independence and the product Cauchy maps. Call $\mathcal M(Q)$ the corresponding $16\times16$ minor and $d$ the sixteen selected radiative Cauchy data. Then 
\begin{equation}
d=\mathcal M(Q)\,c\quad\Longrightarrow\quad c=\mathcal M(Q)^{-1}d .
\label{eq:ampT9}
\end{equation}
Since $\det\mathcal M(0)\neq0$ and $\mathcal M(Q)$ is holomorphic, the determinant stays nonzero near zero charge and $\mathcal M(Q)^{-1}$ is holomorphic there. Applying the inverse of that minor gives holomorphic amplitudes $c$ for holomorphic data. This completes the proof of Theorem~\ref{thm:uniform} without division by a Starobinsky constant.

Thus the rank of the map to the double-pole coefficient splits the eight electromagnetic columns into four regular ones, giving the visible Maxwell duality, and four that become regular after rescaling by $Q^2$, giving the invisible duality. Together with the gravitational columns they form sixteen regular, independent columns that span all neutral joint modes, and their amplitudes follow holomorphically from radiative Cauchy data.

\section{Discussion}\label{sec:discussion}

The first-order field operator $\mathbb K$ in~\eqref{liftformula} distinguishes two branches of the coupled Einstein--Maxwell perturbations. Its normalized limit, $\widehat{\mathbb K}|_{Q=0}$ in~\eqref{straight}, is the grading of the direct sum of vacuum gravitational and test electromagnetic perturbations. This accounts for the pole in the separation constant $\lambda$ and isolates the part of reconstruction where regularity of the unprimed curvature data alone is insufficient (Secs.~\ref{sec:uniformC}--~\ref{sec:uniformD}). The opposite Maxwell duality is recovered within the negative branch (Sec.~\ref{sec:uniformD}).

The geometric transport formula \eqref{tensor}--\eqref{obstruction} explains how the principal tensor enters the integrating factor on Kerr--Newman. Only the background transport equation was extended to arbitrary Carter profiles. The first-order symmetry $\mathbb K$ and reconstruction have been proved here for the Einstein--Maxwell background (Theorems~\ref{thm:charged} and~\ref{thm:uniform}). The field symmetry itself involves no division by a Killing frequency.
The reconstruction argument is local and excludes zero frequency: see the reconstruction \eqref{eq:Hrec}, the projector \eqref{eq:Pi}, and the exclusion of stationary Coulomb and parameter modes in Lemma~\ref{lem:neutral}. Stationary parameter variations ($\delta M,\delta a,\delta Q$), axis and horizon regularity, and angular spectral completeness at complex frequency (as needed e.g. for quasinormal-mode expansions) require additional analysis. In particular, imposing global boundary conditions can reduce the local sixteen-dimensional Cauchy space and can make the charge limit nonuniform in a far region. None of those questions is decided by the local reconstruction Theorem~\ref{thm:uniform}. For applications of the separated equations to the Kerr--Newman quasinormal spectrum, see Refs.~\cite{DestounisCardosoHintz,DiRussoBini}. Earlier numerical studies of this spectrum using the coupled PDEs can be found in Refs.~\cite{Dias:2015wqa,Dias:2021yju,Dias:2022oqm}.

We collect the main results below, with references to their derivations.
\begin{itemize}\setlength{\itemsep}{0pt}\setlength{\parskip}{0pt}\setlength{\topsep}{2pt}
\item \emph{Charge-regular radiative data and local reconstruction.} The four invariants $\cG_\pm,\cE_\pm$ of \eqref{eq:invariants} are gauge invariant and regular at $Q=0$. For $Q\omega\neq0$, Theorem~\ref{thm:charged} (Sec.~\ref{sec:reconstruction}) shows that every solution of the complete first-order spin systems reconstructs a unique physical perturbation modulo gauge. The metric comes from the CKY defect of the Maxwell-aligned principal form through the current identity \eqref{eq:current}, \eqref{eq:Hrec}, and the potential through the Maxwell completion \eqref{eq:brec}.
\item \emph{Geometric origin of Hintz's integrating factor~\cite{Hintz}.} In chiral variables \eqref{eq:chiralfields} the spin equations take the Gray--Ovcharenko form \eqref{orig}~\cite{GrayOvcharenko}, with couplings \eqref{coeff}. The matrix integrating factor that removes the same-chirality coupling $B$ is built from the principal gradients and the Komar two-form $\dd T^\flat$ (Sec.~\ref{sec:sepB}, \eqref{frame}). The background transport identity \eqref{tensor}--\eqref{obstruction} explains why it works: its obstruction is the Einstein--Maxwell equation contracted with $T$. This kinematic part holds for arbitrary Carter profiles.
\item \emph{Separation and the first-order symmetry.} After the change of frame the matrix potential separates into radial and angular terms (Sec.~\ref{sec:sepC}). The leftover Bianchi coupling is the triangular constant $-2i\eta$, with $\eta=3M/(2Q)$, \eqref{static}. A first-order chiral symmetry $\cK_y$ (Sec.~\ref{sec:sepD}) commutes with the system without Fourier decomposition. Its eigenvalue $\lambda$ is the first-order separation constant, and its eigenspaces give Hintz's radial equations \eqref{eq:radial-z}~\cite{Hintz}.
\item \emph{Charge-regular separated equations.} The pole of $\lambda$ is removed by $\mu=\lambda^2-\eta_Q^2$, $\lambda=\epsilon\eta_Q\Lambda_Q$ \eqref{eq:spectral}. The resulting angular and radial equations \eqref{eq:regular-ang}, \eqref{eq:regular-rad} reproduce Motohashi's charge-regular equations~\cite{Motohashi} and have finite limits at $Q=0$ (Sec.~\ref{sec:sepE}).
\item \emph{A first-order hidden symmetry on $(\delta g,\delta A)$.} The operator $\mathbb K$ of \eqref{liftformula} (Sec.~\ref{lift}) acts directly on metric and potential perturbations, has coefficients fixed by background data, and never divides by a frequency or separation constant. It satisfies $L\mathbb K=\mathbb K^\dagger L$ and $\mathbb KG=G\mathbb R$ \eqref{liftident}, proved in Sec.~\ref{liftA}--~\ref{sec:liftB}. Its normalization $\widehat{\mathbb K}=(2Q/3M)\mathbb K$ is regular, with $\widehat{\mathbb K}|_{Q=0}=(H,-b)$ \eqref{straight}.
\item \emph{The Carter-type second-order symmetry.} The square of $\mathbb K$, shifted as in \eqref{Ssquare}, defines $S$. On physical null polarizations $S$ has the Carter symbol (\eqref{screensq}, \eqref{tfBsq}), and it is regular at $Q=0$ even off shell (Sec.~\ref{liftC}).
\item \emph{Physical meaning of the separation constants.} Extraction intertwines $\mathbb K$ with $\cK_y$ and $S$ with $\cK_y^2$ up to explicit terms, \eqref{firstdesc} (Sec.~\ref{sec:compare}). Hence the eigenvalue $\kappa_S$ of $S$ fixes $\mu$ and $\lambda^2$ through \eqref{eq:mu}. The normalized eigenvalue $\pm\Lambda_Q$ of $\widehat{\mathbb K}$ labels the branch $\epsilon$, which in the Kerr limit distinguishes gravitational ($\epsilon=+1$) from electromagnetic ($\epsilon=-1$) perturbations. The $1/Q$ pole of $\lambda$ is the normalization $\eta_Q$ multiplying this finite label.
\item \emph{An off-shell identity through zero charge.} On arbitrary perturbations, $\widehat{\mathbb K}$ and $S$ act on the invariants through explicit operators of order at most two, up to multiples of the field equations, \eqref{offinter} (Sec.~\ref{sec:compareA}). This holds at zero frequency and through $Q=0$, and it reduces in the neutral limit to the gravitational and electromagnetic Teukolsky angular equations \eqref{eq:neutralangular} (Sec.~\ref{sec:compareB}).
The condition $\mathfrak F_+\mathfrak F_-\ne0$ in~\eqref{raddef} enters
only when eliminating the connection variables. At $p=0$ the coupling
$\mathfrak F_-=3M-4Q^2/r$ can vanish in the exterior. The full spin
reconstruction and the field symmetry remain regular there.
\item \emph{A gauge regular through $Q=0$.} Since the Maxwell-aligned form degenerates at $Q=0$, a geometric gauge is defined from the principal Weyl eigenforms with the normalization \eqref{eq:normalization}. The resulting projector $\Pi_Q$ \eqref{eq:Pi} gives a unique representative at nonzero frequency, regular at zero charge (Sec.~\ref{sec:gauge}).
\item \emph{Neutral injectivity and dimension bound.} At $Q=0$, $\omega\neq0$, vanishing of the eight radiative scalars implies pure gauge (Lemma~\ref{lem:neutral}). Both Maxwell dualities are needed, since the four original scalars miss test Maxwell fields of the opposite duality. The joint-mode space at fixed $\kappa_S$ has dimension at most sixteen, without division by a Starobinsky constant (Lemma~\ref{lem:dimension}, \eqref{eq:minor}).
\item \emph{Main theorem on separation through the neutral limit.} For a holomorphic branch $\kappa_S(Q)$, the physical joint-mode space has a basis of sixteen classes holomorphic in $Q$ through zero in the geometric gauge (Theorem~\ref{thm:uniform}, Sec.~\ref{sec:uniform}). These are linear combinations of reconstructed separated products at $Q\neq0$, and their neutral limits span all local Kerr joint modes, including algebraically special parameters. The amplitudes follow holomorphically from sixteen radiative Cauchy data. The proof removes charge poles with the removable-pole principle (Lemma~\ref{lem:poles}), the branch eigenvalue of $\widehat{\mathbb K}_0$ and a rank count on the electromagnetic branch, which recovers the opposite Maxwell duality. It then closes with the dimension bound.
\item \emph{Scope.} The local reconstruction and mode count require $\omega\ne0$. The field and gauge identities hold before frequency decomposition. Boundary conditions at the axis and the horizon, stationary perturbations, angular spectral completeness at complex frequency and the uniformity of the charge limit in a far region are outside the scope of this theorem.
\end{itemize}

{\it Acknowledgments.}
OJCD acknowledges financial support from the  STFC consolidated grant~ST/X000583/1. J.~E.~S. acknowledges partial support from STFC consolidated grant UKRI4224 and from Hughes Hall, Cambridge. The authors thank OpenAI for providing access to \mbox{ChatGPT} through the \mbox{ChatGPT} for Academic Researchers programme. \mbox{ChatGPT} (Astra~6.3) and Claude (Opus~5.5) were used to audit the manuscript, help check calculations and arguments, and revise the draft. The authors take responsibility for the results and arguments presented in this paper. This project was made possible through the support of Grant~63845 from the John \mbox{Templeton} Foundation. The opinions expressed in this publication are those of the authors and do not necessarily reflect the views of the John \mbox{Templeton} Foundation.

\appendix
\section{Complete first-order spin equations}\label{app:spin}

Equations \eqref{eq:GEeom1}--\eqref{eq:GEeom2} below give the complete first-order Newman--Penrose (NP) system for both spin signs of the gravito-electromagnetic perturbations~\cite{NewmanPenrose1962}. The equations are written in Chandrasekhar's phantom gauge ($\delta\Phi_0=\delta\Phi_2=0$)~\cite{Chandrasekhar1983} for the eight rescaled perturbation scalars of \eqref{eq:NPvars}. The curvature variables are $\psi_{\pm2}$ (from $\delta\Psi_0,\delta\Psi_4$) and $\psi_{\pm1}$ (from $\delta\Psi_1,\delta\Psi_3$). The connection variables are $k,s$ (from $\delta\kappa,\delta\sigma$) and $n_1,\ell_1$ (from $\delta\nu,\delta\lambda$). There are four equations per spin sign:
\begin{itemize}\setlength{\itemsep}{0pt}\setlength{\parskip}{0pt}\setlength{\topsep}{2pt}
\item The first two of each set are the linearized Newman--Penrose \emph{Bianchi identities}~\cite{NewmanPenrose1962,Teukolsky}, which relate derivatives of the perturbed Weyl scalars to the background curvature times the perturbed connection.
\item The last two are the linearized Newman--Penrose \emph{Ricci identities}~\cite{NewmanPenrose1962}, which express the curvature as derivatives of the connection, so that derivatives of $k,s$ produce $\psi_2,\psi_1$.
\end{itemize}
Together they form a closed first-order system. The label ``spin'' refers to the sign of the spin weight~\cite{Geroch:1973am}: all four variables of \eqref{eq:GEeom1} have positive spin weight, $(2,1,1,2)$, and all four of \eqref{eq:GEeom2} negative spin weight.

Write $v=\sqrt{a^2-p^2}$ and introduce Chandrasekhar's radial $D_n,D_n^\dagger$ and angular $L_n,L_n^\dagger$ operators~\cite{Chandrasekhar1983} and the Bianchi couplings $\mathfrak F_\pm$:
\begin{gather*}
 D_0=\partial_r-iK_0/\Delta,\qquad
 D_2^\dagger=\partial_r+iK_0/\Delta+2\Delta'/\Delta,\qquad
 D_{-1}^\dagger=\partial_r+iK_0/\Delta-\Delta'/\Delta,\\
 L_2=-v\partial_p+q_\theta+2p/v-3iv/\bar\rho,\qquad
 L_2^\dagger=-v\partial_p-q_\theta+2p/v-3iv/\bar\rho,\\
 L_{-1}=-v\partial_p+q_\theta-p/v+3iv/\bar\rho,\qquad
 L_{-1}^\dagger=-v\partial_p-q_\theta-p/v+3iv/\bar\rho,\\
 q_\theta=(am-(a^2-p^2)\omega)/v,\qquad
 \mathfrak F_\pm=3(M-Q^2/\rho)\pm Q^2\bar\rho/\rho^2.
\end{gather*}
The positive-spin equations are
\begin{subequations}\label{eq:GEeom1}
\begin{align}
 L_2\psi_2-(D_0+3/\bar\rho)\psi_1+2\mathfrak F_+k&=0,\\
 \Delta(D_2^\dagger-3/\bar\rho)\psi_2
       +L_{-1}^\dagger\psi_1-2\mathfrak F_-s&=0,\\
 (D_0+3/\bar\rho)s-L_{-1}^\dagger k-\rho\psi_2/\bar\rho^2&=0,\\
 \Delta(D_2^\dagger-3/\bar\rho)k+L_2s-2\rho\psi_1/\bar\rho^2&=0.
\end{align}
\end{subequations}
The negative-spin equations are
\begin{subequations}\label{eq:GEeom2}
\begin{align}
 L_2^\dagger\psi_{-2}
+\Delta(D_{-1}^\dagger+3/\bar\rho)\psi_{-1}-2\mathfrak F_+n_1&=0,\\
 (D_0-3/\bar\rho)\psi_{-2}-L_{-1}\psi_{-1}-2\mathfrak F_-\ell_1&=0,\\
 \Delta(D_{-1}^\dagger+3/\bar\rho)\ell_1+L_{-1}n_1
       -\rho\psi_{-2}/\bar\rho^2&=0,\\
 -(D_0-3/\bar\rho)n_1+L_2^\dagger\ell_1
       +2\rho\psi_{-1}/\bar\rho^2&=0.
\end{align}
\end{subequations}
All brackets denote operators acting on the immediately following
variable. The dagger labels are the conventional separated NP labels of Ref.~\cite{Chandrasekhar1983};
they do not mean Hilbert-space adjoints at complex frequency.

\section{GHP conventions for the Maxwell constraint}\label{app:GHP}

In this appendix, we collect the Carter tetrad, the GHP derivatives and spin coefficients at zero charge, and the separated neutral Teukolsky equations needed to reduce the Maxwell identities \eqref{eq:TSI} and evaluate the determinant \eqref{eq:minor} in Lemma~\ref{lem:dimension}.

The scalar minor \eqref{eq:minor} uses Carter's symmetric tetrad (see, e.g., Ref.~\cite{Frolov:2017kze}). In Boyer--Lindquist coordinates~\cite{BoyerLindquist1967} $(t,r,\theta,\phi)$ it is
\begin{align}
 \ell_C&=(r^2+a^2,\Delta,0,a)/\sqrt{2\Delta\Sigma},&
 n_C&=(r^2+a^2,-\Delta,0,a)/\sqrt{2\Delta\Sigma},\nonumber\\
 m_C&=(ia\sin\theta,0,1,i\csc\theta)/\sqrt{2\Sigma},&
 \bar m_C&=(-ia\sin\theta,0,1,-i\csc\theta)/\sqrt{2\Sigma}.
\end{align}
For an object of GHP type $(p_G,q_G)$,
\begin{align}
 \thorn&=\ell_C\cdot\partial-p_G\varepsilon-q_G\bar\varepsilon,&
 \thorn'&=n_C\cdot\partial-p_G\varepsilon-q_G\bar\varepsilon,\nonumber\\
 \eth&=m_C\cdot\partial-p_G\beta+q_G\bar\beta,&
 \eth'&=\bar m_C\cdot\partial+p_G\beta-q_G\bar\beta,
\end{align}
where, at zero charge,
\begin{equation}
 \varepsilon=\frac{Mr-a^2-i(r-M)p}{2z_+\sqrt{2\Sigma\Delta_0}},\qquad
 \beta=\frac{rp-ia^2}{2z_+\sqrt{d_p}\sqrt{2\Sigma}},\qquad
 \tau=\tau'=-\frac{i\sqrt{d_p}}{z_+\sqrt{2\Sigma}}.
\end{equation}
The Maxwell scalars $\phi_0,\phi_2$ have types $(2,0),(-2,0)$. The four derivatives change the type by $(1,1),(-1,-1),(1,-1),(-1,1)$ respectively. These changes are applied after each derivative in \eqref{eq:TSI}. A bar on a background coefficient changes $i\mapsto-i$; it does not conjugate $\omega$ in the fixed complex mode.

The separated neutral scalar equations used in reducing \eqref{eq:TSI} are
\begin{align}
 \Delta_0 R_s''+(s+1)\Delta_0'R_s'
 +\left[\frac{K_0^2-2is(r-M)K_0}{\Delta_0}+4is\omega r-\bar\lambda_s\right]R_s&=0,\nonumber\\
 d_p S_s''-2p S_s'
 +\left[\omega^2p^2-\frac{(am+sp)^2}{d_p}-2s\omega p+s+\bar\lambda_s-a^2\omega^2+2am\omega\right]S_s&=0.
\end{align}
Here primes act on the indicated argument. Substitution of these two pure-second-derivative rules in \eqref{eq:TSI} gives the four rows used in \eqref{eq:minor}; the three coefficients $A,B,C$ are already sufficient to fix the determinant.

\bibliography{references}

@article{Newman1965,
 author = {Newman, E. T. and Couch, E. and Chinnapared, K. and Exton, A. and Prakash, A. and Torrence, R.},
 title = {Metric of a Rotating, Charged Mass},
 journal = {J. Math. Phys.}, volume = {6}, pages = {918--919}, year = {1965},
 doi = {10.1063/1.1704351}
}

@article{Teukolsky:1972my,
    author = "Teukolsky, S. A.",
    title = "{Rotating black holes - separable wave equations for gravitational and electromagnetic perturbations}",
    reportNumber = "OAP-291",
    doi = "10.1103/PhysRevLett.29.1114",
    journal = "Phys. Rev. Lett.",
    volume = "29",
    pages = "1114--1118",
    year = "1972"
}

@article{Teukolsky,
 author = {Teukolsky, Saul A.},
 title = {Perturbations of a rotating black hole. {I}. Fundamental equations for gravitational, electromagnetic, and neutrino-field perturbations},
 journal = {Astrophys. J.}, volume = {185}, pages = {635--648}, year = {1973},
 doi = {10.1086/152444}
}

@misc{Hintz,
 author = {Hintz, Peter},
 title = {Perturbations of {Kerr--Newman} black holes: separation and mode stability},
 year = {2026}, eprint = {2609.33661}, archivePrefix = {arXiv}, primaryClass = {gr-qc}
}

@misc{Motohashi,
 author = {Motohashi, Hayato},
 title = {Charge-regular formulation and radiative amplitudes of {Kerr--Newman} perturbations},
 year = {2026}, eprint = {2610.10529}, archivePrefix = {arXiv}, primaryClass = {gr-qc}
}

@misc{GrayOvcharenko,
 author = {Gray, Finnian and Ovcharenko, Hryhorii},
 title = {Separability of coupled gravitational perturbations in {Pleba{\'n}ski--Demia{\'n}ski} spacetimes},
 year = {2026}, eprint = {2611.18200}, archivePrefix = {arXiv}, primaryClass = {gr-qc}
}

@article{GrayKubiznak,
 author = {Gray, Finnian and Kubiz{\v n}{\'a}k, David},
 title = {Homogeneous symmetry operators in {Kerr--NUT--AdS} spacetimes},
 journal = {Phys. Rev. D}, volume = {109}, pages = {084027}, year = {2024},
 doi = {10.1103/PhysRevD.109.084027},
 eprint = {2401.03553}, archivePrefix = {arXiv}, primaryClass = {gr-qc}
}

@article{Wald1973,
 author = {Wald, Robert M.},
 title = {On perturbations of a {Kerr} black hole},
 journal = {J. Math. Phys.}, volume = {14}, pages = {1453--1461}, year = {1973},
 doi = {10.1063/1.1666203}
}

@article{Wald1978,
 author = {Wald, Robert M.},
 title = {Construction of Solutions of Gravitational, Electromagnetic, or Other Perturbation Equations from Solutions of Decoupled Equations},
 journal = {Phys. Rev. Lett.}, volume = {41}, pages = {203--206}, year = {1978},
 doi = {10.1103/PhysRevLett.41.203}
}

@article{AnderssonBackdahlBlue,
 author = {Andersson, Lars and B{\"a}ckdahl, Thomas and Blue, Pieter},
 title = {Spin geometry and conservation laws in the {Kerr} spacetime},
 journal = {Surv. Differ. Geom.}, volume = {20}, pages = {183--226},
 doi = {10.4310/SDG.2015.v20.n1.a8},
 year = {2015}, eprint = {1504.02069}, archivePrefix = {arXiv}, primaryClass = {gr-qc}
}

@article{WardellKavanagh,
 author = {Wardell, Barry and Kavanagh, Chris},
 title = {Separable electromagnetic perturbations of rotating black holes},
 journal = {Phys. Rev. D}, volume = {103}, pages = {104049}, year = {2021},
 doi = {10.1103/PhysRevD.103.104049},
 eprint = {2011.03548}, archivePrefix = {arXiv}, primaryClass = {gr-qc}
}

@misc{XuSangDai,
 author = {Xu, Yuanda and Sang, Hejian and Dai, Baiyang},
 title = {Closed-Upper-Half-Plane Mode Stability for the Linearized {Einstein--Maxwell} Equations on Subextremal {Kerr--Newman} Black Holes},
 year = {2026}, eprint = {2612.14297}, archivePrefix = {arXiv}, primaryClass = {gr-qc}
}

@misc{Guo:2026uwr,
    author = "Guo, Rong-Zhen and Wang, Bao-Zong and Liu, Kai",
    title = "{Growing-mode rigidity for coupled Kerr-Newman perturbations}",
    eprint = "2612.18145",
    archivePrefix = "arXiv",
    primaryClass = "gr-qc",
    month = "12",
    year = "2026"
}

@article{Frolov:2017kze,
    author = "Frolov, Valeri P. and Krtou{\v s}, Pavel and Kubiz{\v n}{\'a}k, David",
    title = "{Black holes, hidden symmetries, and complete integrability}",
    eprint = "1705.05482",
    archivePrefix = "arXiv",
    primaryClass = "gr-qc",
    doi = "10.1007/s41114-017-0009-9",
    journal = "Living Rev. Rel.",
    volume = "20",
    number = "1",
    pages = "6",
    year = "2017"
}

@article{Dias:2019wof,
    author = "Dias, Oscar J. C. and Hartnett, Gavin S. and Santos, Jorge E.",
    title = "{Covariant Noether charges for type IIB and 11-dimensional supergravities}",
    eprint = "1912.01030",
    archivePrefix = "arXiv",
    primaryClass = "hep-th",
    doi = "10.1088/1361-6382/abc136",
    journal = "Class. Quant. Grav.",
    volume = "38",
    number = "1",
    pages = "015003",
    year = "2021"
}

@book{Chandrasekhar1983,
  author    = {Chandrasekhar, Subrahmanyan},
  title     = {The Mathematical Theory of Black Holes},
  publisher = {Clarendon Press},
  address   = {Oxford},
  year      = {1983},
  isbn      = {9780198512912}
}

@article{Dias:2015wqa,
    author = "Dias, Oscar J. C. and Godazgar, Mahdi and Santos, Jorge E.",
    title = "{Linear Mode Stability of the Kerr-Newman Black Hole and Its Quasinormal Modes}",
    eprint = "1501.04625",
    archivePrefix = "arXiv",
    primaryClass = "gr-qc",
    doi = "10.1103/PhysRevLett.114.151101",
    journal = "Phys. Rev. Lett.",
    volume = "114",
    number = "15",
    pages = "151101",
    year = "2015"
}

@article{Dias:2022oqm,
    author = "Dias, Oscar J. C. and Godazgar, Mahdi and Santos, Jorge E.",
    title = "{Eigenvalue repulsions and quasinormal mode spectra of Kerr-Newman: an extended study}",
    eprint = "2205.13072",
    archivePrefix = "arXiv",
    primaryClass = "gr-qc",
    doi = "10.1007/JHEP07(2022)076",
    journal = "JHEP",
    volume = "2022",
    number = "07",
    pages = "076",
    year = "2022"
}

@article{Geroch:1973am,
    author = "Geroch, Robert P. and Held, A. and Penrose, R.",
    title = "{A space-time calculus based on pairs of null directions}",
    doi = "10.1063/1.1666410",
    journal = "J. Math. Phys.",
    volume = "14",
    pages = "874--881",
    year = "1973"
}

@article{Chrzanowski1975,
  author  = {Chrzanowski, P. L.},
  title   = {Vector potential and metric perturbations of a rotating black hole},
  journal = {Phys. Rev. D},
  volume  = {11},
  pages   = {2042--2062},
  year    = {1975},
  doi     = {10.1103/PhysRevD.11.2042}
}

@article{KegelesCohen1979,
  author  = {Kegeles, L. S. and Cohen, J. M.},
  title   = {Constructive procedure for perturbations of spacetimes},
  journal = {Phys. Rev. D},
  volume  = {19},
  pages   = {1641--1664},
  year    = {1979},
  doi     = {10.1103/PhysRevD.19.1641}
}

@article{Rainich1925,
  author  = {Rainich, G. Y.},
  title   = {Electrodynamics in the general relativity theory},
  journal = {Trans. Amer. Math. Soc.},
  volume  = {27},
  pages   = {106--136},
  year    = {1925},
  doi     = {10.1090/S0002-9947-1925-1501302-6}
}

@article{MisnerWheeler1957,
  author  = {Misner, C. W. and Wheeler, J. A.},
  title   = {Classical physics as geometry},
  journal = {Ann. Phys. (N.Y.)},
  volume  = {2},
  pages   = {525--603},
  year    = {1957},
  doi     = {10.1016/0003-4916(57)90049-0}
}

@article{CarterMcLenaghan1979,
  author  = {Carter, B. and McLenaghan, R. G.},
  title   = {Generalized total angular momentum operator for the {D}irac equation in curved space-time},
  journal = {Phys. Rev. D},
  volume  = {19},
  pages   = {1093--1097},
  year    = {1979},
  doi     = {10.1103/PhysRevD.19.1093}
}

@article{Chandrasekhar1976,
  author  = {Chandrasekhar, S.},
  title   = {The solution of {D}irac's equation in {K}err geometry},
  journal = {Proc. R. Soc. Lond. A},
  volume  = {349},
  pages   = {571--575},
  year    = {1976},
  doi     = {10.1098/rspa.1976.0090}
}

@article{Page1976,
  author  = {Page, D. N.},
  title   = {Dirac equation around a charged, rotating black hole},
  journal = {Phys. Rev. D},
  volume  = {14},
  pages   = {1509--1510},
  year    = {1976},
  doi     = {10.1103/PhysRevD.14.1509}
}

@article{GoldbergSachs1962,
 author = {Goldberg, Joshua N. and Sachs, Rainer K.},
 title = {A theorem on {Petrov} types},
 journal = {Acta Phys. Polon.}, volume = {22}, number = {Suppl.}, pages = {13--23}, year = {1962},
 note = {Republished in Gen. Relativ. Gravit. \textbf{41}, 433--444 (2009), doi:10.1007/s10714-008-0722-5}
}

@article{DainMoreschi2000,
 author = {Dain, Sergio and Moreschi, Osvaldo M.},
 title = {The {Goldberg--Sachs} theorem in linearized gravity},
 journal = {J. Math. Phys.}, volume = {41}, pages = {6296--6299}, year = {2000},
 doi = {10.1063/1.1288249},
 eprint = {gr-qc/0203057}
}

@article{Araneda2019,
 author = {Araneda, Bernardo},
 title = {Two-dimensional twistor manifolds and {Teukolsky} operators},
 journal = {Lett. Math. Phys.}, volume = {110}, pages = {2603--2638},
 year = {2020},
 eprint = {1907.02507},
 archivePrefix = {arXiv},
 primaryClass = {gr-qc},
 doi = {10.1007/s11005-020-01307-8}
}

@article{BoyerLindquist1967,
 author = {Boyer, Robert H. and Lindquist, Richard W.},
 title = {Maximal analytic extension of the {Kerr} metric},
 journal = {J. Math. Phys.}, volume = {8}, pages = {265--281}, year = {1967},
 doi = {10.1063/1.1705193}
}

@article{NewmanPenrose1962,
 author = {Newman, Ezra and Penrose, Roger},
 title = {An approach to gravitational radiation by a method of spin coefficients},
 journal = {J. Math. Phys.}, volume = {3}, pages = {566--578}, year = {1962},
 doi = {10.1063/1.1724257}
}

@article{Kinnersley1969,
 author = {Kinnersley, William},
 title = {Type {D} vacuum metrics},
 journal = {J. Math. Phys.}, volume = {10}, pages = {1195--1203}, year = {1969},
 doi = {10.1063/1.1664958}
}

@article{RobinsonSchild1963,
 author = {Robinson, Ivor and Schild, Alfred},
 title = {Generalization of a theorem by {Goldberg} and {Sachs}},
 journal = {J. Math. Phys.}, volume = {4}, pages = {484--489}, year = {1963},
 doi = {10.1063/1.1703980}
}

@article{StewartWalker1974,
 author = {Stewart, J. M. and Walker, M.},
 title = {Perturbations of space-times in general relativity},
 journal = {Proc. R. Soc. Lond. A}, volume = {341}, pages = {49--74}, year = {1974},
 doi = {10.1098/rspa.1974.0172}
}

@misc{FurugoriYoshida,
 author = {Furugori, Hideo and Yoshida, Daisuke},
 title = {A separation criterion for chiral systems and its application to {Pleba\'nski--Demia\'nski} perturbations},
 year = {2026},
 eprint = {2611.21603},
 archivePrefix = {arXiv},
 primaryClass = {gr-qc}
}

@article{GiorgiEM,
 author = {Giorgi, Elena},
 title = {Electromagnetic-gravitational perturbations of {Kerr--Newman} spacetime: The {Teukolsky} and {Regge--Wheeler} equations},
 journal = {J. Hyperbolic Differ. Equ.}, volume = {19}, pages = {1--139}, year = {2022},
 doi = {10.1142/S0219891622500011},
 eprint = {2002.07228}, archivePrefix = {arXiv}, primaryClass = {gr-qc}
}

@article{GiorgiCarter,
 author = {Giorgi, Elena},
 title = {The {Carter} tensor and the physical-space analysis in perturbations of {Kerr--Newman} spacetime},
 journal = {J. Differential Geom.}, volume = {127}, pages = {277--371}, year = {2024},
 doi = {10.4310/jdg/1717356159},
 eprint = {2105.14379}, archivePrefix = {arXiv}, primaryClass = {gr-qc}
}

@misc{YoshidaKNdS,
 author = {Yoshida, Daisuke},
 title = {Separation of variables for coupled radiative perturbations of {Kerr--Newman--de Sitter} black holes},
 year = {2026}, eprint = {2610.20500}, archivePrefix = {arXiv}, primaryClass = {gr-qc}
}

@misc{ZhaoKNAdS,
 author = {Zhao, Jun-Kun},
 title = {Exact algebraic separation of the gravitoelectromagnetic perturbations of {Kerr--Newman--(anti-)de Sitter} black holes},
 year = {2026}, eprint = {2610.22274}, archivePrefix = {arXiv}, primaryClass = {gr-qc}
}

@misc{DestounisCardosoHintz,
 author = {Destounis, Kyriakos and Cardoso, Vitor and Hintz, Peter},
 title = {The quasinormal modes of {Kerr--Newman} black holes: a separated approach},
 year = {2026}, eprint = {2610.07142}, archivePrefix = {arXiv}, primaryClass = {gr-qc}
}

@misc{DiRussoBini,
 author = {Di Russo, Giorgio and Bini, Donato},
 title = {{Kerr--Newman} perturbations unlocked: quasinormal modes, renormalized angular momentum and near-extremal spectra from {Hintz}'s separation},
 year = {2026}, eprint = {2612.31062}, archivePrefix = {arXiv}, primaryClass = {gr-qc}
}

@misc{DestounisConversion,
 author = {Destounis, Kyriakos},
 title = {Gravitational-to-electromagnetic conversion by near-extremal {Kerr--Newman} black holes},
 year = {2026}, eprint = {2612.02618}, archivePrefix = {arXiv}, primaryClass = {gr-qc}
}

@article{Dias:2021yju,
    author = "Dias, Oscar J. C. and Godazgar, Mahdi and Santos, Jorge E. and Carullo, Gregorio and Del Pozzo, Walter and Laghi, Danny",
    title = "{Eigenvalue repulsions in the quasinormal spectra of the Kerr-Newman black hole}",
    eprint = "2109.13949",
    archivePrefix = "arXiv",
    primaryClass = "gr-qc",
    doi = "10.1103/PhysRevD.105.084044",
    journal = "Phys. Rev. D",
    volume = "105",
    number = "8",
    pages = "084044",
    year = "2022"
}
\end{document}